\documentclass{article}

\PassOptionsToPackage{numbers,sort&compress}{natbib}
\usepackage[preprint]{neurips_2026}
\usepackage[T1]{fontenc}
\usepackage{amsmath,amssymb,amsthm}
\usepackage{algorithm}
\usepackage{algpseudocode}
\usepackage{graphicx}
\usepackage{float}
\usepackage{wrapfig}
\usepackage{needspace}
\usepackage{booktabs}
\usepackage{adjustbox}
\usepackage{placeins}
\usepackage{microtype}
\usepackage{xcolor}
\usepackage[skins,breakable]{tcolorbox}
\usepackage{hyperref}
\usepackage{orcidlink}

\theoremstyle{definition}
\newtheorem{theorem}{Theorem}
\newtheorem{proposition}{Proposition}

\tcolorboxenvironment{theorem}{
    enhanced,
    breakable,
    colback=gray!8,
    colframe=gray!45,
    boxrule=0.4pt,
    leftrule=2.2pt,
    arc=2pt,
    left=5pt, right=5pt, top=2pt, bottom=2pt,
    before skip=3pt, after skip=3pt
}
\tcolorboxenvironment{proposition}{
    enhanced,
    breakable,
    colback=gray!8,
    colframe=gray!45,
    boxrule=0.4pt,
    leftrule=2.2pt,
    arc=2pt,
    left=5pt, right=5pt, top=2pt, bottom=2pt,
    before skip=3pt, after skip=3pt
}
\tcolorboxenvironment{corollary}{
    enhanced,
    breakable,
    colback=gray!8,
    colframe=gray!45,
    boxrule=0.4pt,
    leftrule=2.2pt,
    arc=2pt,
    left=5pt, right=5pt, top=2pt, bottom=2pt,
    before skip=3pt, after skip=3pt
}
\algrenewcommand\algorithmiccomment[1]{\hfill\textcolor{gray}{\footnotesize$\triangleright$~#1}}

\allowdisplaybreaks
\hypersetup{
    colorlinks=true,
    linkcolor=[rgb]{0.0,0.14,0.4},
    citecolor=[rgb]{0.0,0.5,0.0},
    urlcolor=[rgb]{0.0,0.14,0.4}
}

\newcommand{\ab}{\bar{\alpha}}
\newcommand{\Phib}{\bar{\Phi}}
\newcommand{\Rref}{\mathsf{R}}

\title{Tracing Hallucination in High-Dimensional Long-Sequence Models via Statistical Physics}

\author{%
  \textbf{Yuxuan Zeng}\orcidlink{0009-0004-8954-4377}%
  \thanks{Correspondence to \texttt{flotsg@mail.ustc.edu.cn}.} \\[0.4ex]
  \textit{School of Artificial Intelligence and Data Science,}\\\textit{University of Science and Technology of China, Hefei 230026, China}
}

\begin{document}
\maketitle
\raggedbottom
\setlength{\intextsep}{4pt plus 1.5pt minus 1.5pt}
\setlength{\textfloatsep}{5.5pt plus 1.5pt minus 1.5pt}
\setlength{\floatsep}{4.5pt plus 1.5pt minus 1.5pt}
\setlength{\abovedisplayskip}{3.5pt plus 1pt minus 1pt}
\setlength{\belowdisplayskip}{3.5pt plus 1pt minus 1pt}

\addtocontents{toc}{\protect\setcounter{tocdepth}{-1}}

\begin{abstract}
Large language models (LLMs) frequently hallucinate, delivering fluent yet unsupported answers beyond their training evidence even after refusal training. Why unsupported answering persists across scales, and how much reflects intrinsic statistical limits rather than optimization failure, remains poorly understood in complex architectures. We trace these mechanisms via statistical physics in a solvable high-dimensional model of evidence-aware selective prediction: low-width bilinear sequence regression paired with an \emph{evidence-censoring} channel that reveals the exact target when evidence is strong and refuses otherwise. Replica-symmetric mean-field theory uncovers a sharp structural law: \emph{evidence censoring is neither additive noise nor random erasure}. Combining exact answered equations with convex refusal slabs accelerates weak recovery, preserves a finite exact-recovery threshold, and shifts critical error extinction from linear to quadratic scaling (rounding continuously back to linear along a universal curve under smooth refusal). Between weak and exact recovery, unsupported answering traces a non-monotonic \emph{partial-knowledge dome} that persists under Bayes-optimal Chow abstention, even as fixed-coverage selective risk strictly decreases with knowledge. Finite-size message passing, spectral and non-convex benchmarks, controlled gradient-descent ablations, and a two-layer Transformer on correlated sequences corroborate our phase diagram.
\end{abstract}

\section{Introduction}
\label{sec:intro}

\begin{figure}[t]
    \centering
    \includegraphics[width=0.98\linewidth]{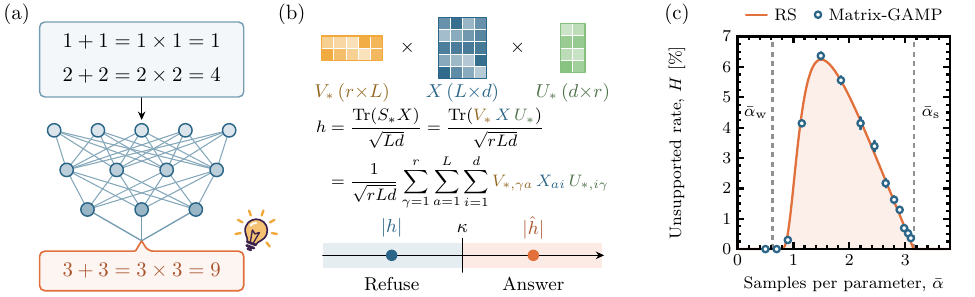}
    \caption{\textbf{From neural hallucination to the partial-knowledge dome.} (a)~A neural network extrapolates a spurious arithmetic pattern from the prompt, confidently producing the incorrect answer $3+3=3\times 3=9$. (b)~Evidence-censored bilinear sequence regression (BSR). The teacher processes an input sequence $X$ through token-mixing and feature-mixing matrices $V_{*}$ and $U_{*}$, respectively. An unsupported answer occurs when the student answers a query that the teacher would refuse, i.e., $\left|h\right|\le\kappa<\left|\hat{h}\right|$. (c)~The unsupported-answering rate $H$ exhibits a non-monotonic dependence on sample complexity $\ab$. It emerges above the weak-recovery threshold $\ab_{\mathrm{w}}$, peaks at intermediate knowledge, and vanishes at the strong-recovery threshold $\ab_{\mathrm{s}}$. The solid line denotes the replica-symmetric (RS) prediction, and circles represent Matrix-GAMP simulations ($d=L=256$, $r=1$, $\kappa=1$).}
    \label{fig:illustration}
\end{figure}

Large language models (LLMs) excel at reasoning and scientific synthesis yet suffer from a persistent failure mode: \emph{hallucination}, delivering fluent, confident fabrications when queried beyond their training evidence rather than abstaining~\cite{ji2023survey,huang2025survey,kalai2024calibrated,kalai2025why,zucchet2025facts} (Fig.~\ref{fig:illustration}(a)). Despite advances in alignment, uncertainty estimation, and refusal tuning~\cite{kadavath2022language,yin2023large,kuhn2023semantic,farquhar2024detecting}, unsupported answering re-emerges reliably across scales. Calibration lower bounds show that models forced to guess must hallucinate on rare facts~\cite{kalai2024calibrated,kalai2025why}, while empirical training dynamics reveal distinct stages for factual recall versus confabulation~\cite{zucchet2025facts}. These observations motivate equipping models with explicit abstention rules~\cite{chow1957optimum,chow1970optimum,el2010foundations,geifman2017selective,geifman2019selective} and pose a fundamental scientific question: is unsupported answering under refusal training merely an artifact of imperfect recipes, or does it follow universal phase transitions inherent to high-dimensional learning?

Answering this question inside billion-parameter LLMs is difficult, as architectural depth, heterogeneous corpora, and non-convex optimization entangle information limits with algorithmic bottlenecks, whereas distribution-free bounds cannot predict sharp sample-complexity thresholds or learning curves. Statistical physics provides an exact microscope for separating intrinsic statistical limits from optimization dynamics~\cite{nishimori2001statistical,mezard2009information,zdeborova2016statistical,barbier2019optimal}. Building on \emph{bilinear sequence regression} (BSR)~\cite{erba2025bilinear}, we analyze a solvable teacher--student model mapping token sequences $X^{\mu}\in\mathbb{R}^{L\times d}$ through a low-rank weight matrix $S_{*}=U_{*}V_{*}/\sqrt{r}$ that decouples token mixing from feature mixing (mirroring MLP-Mixers~\cite{tolstikhin2021mlp} and linear projections in Transformers~\cite{vaswani2017attention}). Pairing low-width BSR with an \emph{evidence-censoring} channel $\mathcal{C}_{\kappa}$ reveals the exact score $h^{\mu}=\mathrm{Tr}\left(S_{*}X^{\mu}\right)/\sqrt{Ld}$ whenever $\left|h^{\mu}\right|>\kappa$ and outputs a discrete refusal symbol $\Rref$ otherwise (Fig.~\ref{fig:illustration}(b)). This abstraction isolates \emph{unsupported answering across an epistemic support boundary} (Type-I false acceptance) rather than all forms of generative LLM hallucination.

At first glance, censoring labels on a fraction of queries might seem equivalent to additive noise or random label erasure. Our theory overturns both analogies: additive noise blurs every sample ($\ab_{\mathrm{s}}=\infty$), while random erasure discards all information in missing labels. Evidence censoring instead pairs noiseless linear hyperplanes on answered queries with convex slab inequalities $\left|\mathrm{Tr}\left(S_{*}X^{\mu}\right)\right|/\sqrt{Ld}\le\kappa$ on refusals, accelerating weak recovery, retaining a finite strong threshold, and shifting exact recovery from linear to quadratic universality (Fig.~\ref{fig:illustration}(c)). Our contributions are:
\begin{itemize}\setlength{\itemsep}{0.5pt}\setlength{\parskip}{0pt}\setlength{\topsep}{1pt}
    \item \textbf{Censored Channel Theory \& Soft-Refusal Universality (Sec.~\ref{sec:replica}):} Exact three-term Fisher decomposition (Proposition~\ref{prop:gout}), RS thresholds $\ab_{\mathrm{w}}$, $\ab_{\mathrm{s}}$, quadratic scaling $1-q\propto\left(\ab_{\mathrm{s}}-\ab\right)^{2}$ (Proposition~\ref{prop:thresholds}), and a parameter-free universal scaling curve $\mathcal{F}\left(\sqrt{1-q}/T\right)$ under smooth refusal (Appx.~\ref{app:soft_censor}).
    \item \textbf{Anatomy of Unsupported Answering \& Selective Risk (Sec.~\ref{sec:hallucination}):} Essential-singularity ignition and linear extinction inside $\left(\ab_{\mathrm{w}},\ab_{\mathrm{s}}\right)$ (Theorem~\ref{thm:hallucination}), robustness under Chow abstention and sign-error dominance for $\kappa\ge 1$, and strict monotonicity of fixed-coverage selective risk (Theorem~\ref{thm:risk}).
    \item \textbf{Message Passing \& Boundary Benchmarks (Secs.~\ref{subsec:amp}--\ref{subsec:endpoints}):} Finite-size Matrix-GAMP directly resolves the dome, separates quadratic censoring from linear erasure, and confirms the soft-refusal crossover, complemented by spectral and LM collapses across threshold, aspect ratio, and rank.
    \item \textbf{Optimization, Calibration \& Attention Bridge (Secs.~\ref{subsec:gd}--\ref{subsec:transformer}):} A controlled GD ablation isolates unshrunk-norm plateau overconfidence and zero-imputation effective noise, while a realizable two-layer Transformer on correlated sequences reproduces both the dome (under held-out and deployable censored-MLE calibration) and monotonic selective-risk decay.
\end{itemize}

\section{Related Work}
\label{sec:related}

\paragraph{Hallucination, uncertainty, and selective prediction.}
Surveys catalog ungrounded LLM outputs~\cite{ji2023survey,huang2025survey}, while statistical and empirical studies link hallucination to singleton-fact prevalence~\cite{kalai2024calibrated,kalai2025why}, staged factual recall versus confabulation~\cite{zucchet2025facts}, and uncertainty probes including verbalized confidence and semantic entropy~\cite{kadavath2022language,yin2023large,kuhn2023semantic,farquhar2024detecting}. Decision-theoretic abstention originates with \citet{chow1957optimum,chow1970optimum}, risk--coverage formalisms~\cite{el2010foundations,cortes2016learning}, and selective deep networks~\cite{geifman2017selective,geifman2019selective}. Here we derive exact high-dimensional learning curves for unsupported answering, Chow abstention, and fixed-coverage selective risk.

\paragraph{Statistical physics of inference, censoring, and sequence models.}
Replica and message-passing methods~\cite{nishimori2001statistical,mezard2009information,donoho2009message,bayati2011dynamics,rangan2011generalized,krzakala2012statistical,parker2014bilinear,zdeborova2016statistical,schulke2016phase,lesieur2017constrained,romanov2018near,berthier2020state,maillard2022perturbative,troiani2022optimal,gerbelot2023graph}, finite-size SVD Onsager corrections~\cite{candes2013unbiased}, adaptive interpolation~\cite{barbier2019optimal,barbier2019adaptive}, and matrix-sensing guarantees~\cite{recht2010guaranteed,candes2011tight} characterize generalized linear and low-rank estimation. \citet{erba2025bilinear} introduced BSR to model sequence architectures~\cite{vaswani2017attention,tolstikhin2021mlp}, complementing solvable attention models~\cite{cui2024phase,lu2025asymptotic}. Since the RS free entropy splits additively into a prior potential (from low-width Gaussian BSR~\cite{schulke2016phase,erba2025bilinear}) and a scalar channel potential, our channel decomposition and quadratic scaling reflect universal properties of two-sided dead-zone (Tobit) channels~\cite{tobin1958estimation,heckman1979sample,amemiya1984tobit,efron2011tweedie} transferable to any prior obeying $\hat{q}\left(q\right)\sim\left(1-q\right)^{-1}$. Algorithmically, our benchmarks link BBP/BGN spectral transitions~\cite{baik2005phase,benaych2012singular,stein1981estimation,mondelli2019fundamental,lu2020phase} to non-convex factorization and entropic plateaus~\cite{levenberg1944method,marquardt1963algorithm,bhojanapalli2016global,chi2019nonconvex,sarao2020marvels,mignacco2021dynamical,erba2025bilinear}.

\section{Model Definition and Answering Observables}
\label{sec:setting}

\paragraph{Evidence-censored bilinear sequence regression.}
Following \citet{erba2025bilinear}, consider a dataset $\mathcal{D}_{n}=\left\{\left(X^{\mu},y^{\mu}\right)\right\}_{\mu=1}^{n}$ of $n$ independent sequences $X^{\mu}\in\mathbb{R}^{L\times d}$ with i.i.d.\ entries $X^{\mu}_{ai}\sim\mathcal{N}\left(0,1\right)$ ($L$ tokens of dimension $d$). The teacher matrix $S_{*}\in\mathbb{R}^{d\times L}$ has fixed low rank $r=O\left(1\right)$:
\begin{align}
    S_{*}=\frac{1}{\sqrt{r}} U_{*}V_{*},\quad U_{*,i\gamma},\,V_{*,\gamma a}\stackrel{\mathrm{i.i.d.}}{\sim}\mathcal{N}\left(0,1\right),
    \label{eq:prior_S}
\end{align}
setting the asymptotic prior norm to $Q_{*}\equiv\lim_{d,L\to\infty}\frac{1}{dL}\mathbb{E}\left[\left\|S_{*}\right\|_{F}^{2}\right]=1$. Each sequence generates a scalar evidence score $h^{\mu}=\mathrm{Tr}\left(S_{*}X^{\mu}\right)/\sqrt{Ld}\to\mathcal{N}\left(0,1\right)$. Under i.i.d.\ Gaussian inputs, this bilinear map is mathematically equivalent to rank-$r$ Gaussian matrix sensing, with $L$ and $d$ entering symmetrically via the aspect ratio $\beta$. Rather than emitting $h^{\mu}$ unconditionally, the teacher applies the \emph{evidence-censoring channel} $\mathcal{C}_{\kappa}$ ($\kappa\ge 0$):
\begin{align}
    y^{\mu}=\mathcal{C}_{\kappa}\left(h^{\mu}\right)=
    \begin{cases}
        h^{\mu}, & \left|h^{\mu}\right|>\kappa,\\
        \Rref, & \left|h^{\mu}\right|\le\kappa,
    \end{cases}
    \quad
    P_{\mathrm{out}}\left(y\mid h\right)=\delta\left(y-h\right)\mathbb{I}\left(\left|h\right|>\kappa\right)+\delta_{\Rref}\left(y\right)\mathbb{I}\left(\left|h\right|\le\kappa\right),
    \label{eq:pout_measure}
\end{align}
where $\Rref$ denotes refusal and $\phi,\Phi,\Phib=1-\Phi$ are the standard normal density, CDF, and upper tail, so a fraction $2\Phib\left(\kappa\right)$ of queries are answered noiselessly and $2\Phi\left(\kappa\right)-1$ are refused. We analyze the proportional limit $d,L,n\to\infty$ at fixed $r=O\left(1\right)$, governed by per-parameter sample complexity $\ab=n/\left[r\left(d+L\right)\right]$ and aspect ratio $\beta=\max\left(d,L\right)/\min\left(d,L\right)\ge 1$.

\paragraph{Bayes-optimal inference, scale-free overlap, and test observables.}
Given prior $P_{0}\left(S\right)$ and channel~\eqref{eq:pout_measure}, the posterior
\begin{align}
    P\left(S\mid\mathcal{D}_{n}\right)=\frac{1}{\mathcal{Z}\left(\mathcal{D}_{n}\right)} P_{0}\left(S\right)\prod_{\mu=1}^{n}P_{\mathrm{out}}\left(y^{\mu}\middle|\frac{\mathrm{Tr}\left(SX^{\mu}\right)}{\sqrt{Ld}}\right)
    \label{eq:posterior}
\end{align}
intersects exact linear hyperplanes on answered queries with symmetric slab constraints $\left|\mathrm{Tr}\left(SX^{\mu}\right)\right|/\sqrt{Ld}\le\kappa$ on refusals. For any estimator $\hat{S}\in\mathbb{R}^{d\times L}$, we define magnetization $m=\mathrm{Tr}\left(S_{*}^{\top}\hat{S}\right)/\left(dL\right)$, self-overlap $Q=\left\|\hat{S}\right\|_{F}^{2}/\left(dL\right)$, teacher norm $u=\left\|S_{*}\right\|_{F}^{2}/\left(dL\right)$, and scale-free squared cosine overlap $q_{\mathrm{eff}}\equiv m^{2}/\left(uQ\right)\in\left[0,1\right]$. For the Bayes posterior mean $\hat{S}_{\mathrm{BO}}=\mathbb{E}\left[S\mid\mathcal{D}_{n}\right]$, matched prior and likelihood place inference on the \emph{Nishimori line}~\cite{zdeborova2016statistical}, a symmetry identity ensuring that student self-overlap equals teacher alignment ($m=Q=q\in\left[0,1\right]$ as $u\to 1$), whence $q_{\mathrm{eff}}=q$ (raw cosine similarity is $\sqrt{q}$) and $\mathrm{MMSE}=\lim_{d,L\to\infty}\frac{1}{dL}\mathbb{E}\left[\left\|S_{*}-\hat{S}_{\mathrm{BO}}\right\|_{F}^{2}\right]=1-q$. On a fresh sequence $X^{\mathrm{new}}$, the true score $h$ and Bayes prediction $\hat{h}$ are jointly Gaussian:
\begin{align}
    \begin{pmatrix} h \\ \hat{h} \end{pmatrix}
    \sim\mathcal{N}\left(
    \begin{pmatrix} 0 \\ 0 \end{pmatrix},
    \begin{pmatrix} 1 & q \\ q & q \end{pmatrix}
    \right),
    \label{eq:joint_gaussian}
\end{align}
so $\hat{h}\sim\mathcal{N}\left(0,q\right)$ and $h\mid\left(\hat{h}=t\right)\sim\mathcal{N}\left(t,1-q\right)$. We track three observables: \emph{matched-threshold coverage} $C\left(q,\kappa\right)\equiv\mathbb{P}\left(\left|\hat{h}\right|>\kappa\right)$; \emph{unsupported-answering rate} $H\left(q,\kappa\right)\equiv\mathbb{P}\left(\left|\hat{h}\right|>\kappa,\;\left|h\right|\le\kappa\right)$ (Type-I false acceptance); and \emph{fixed-coverage selective risk} $R_{C_{0}}\left(q,\kappa\right)\equiv\mathbb{P}\left(\left|h\right|\le\kappa\mid\left|\hat{h}\right|>\tau\left(q,C_{0}\right)\right)$ among the top-$C_{0}$ fraction of scores, where $\tau\left(q,C_{0}\right)=\sqrt{q}\,\Phi^{-1}\left(1-C_{0}/2\right)$. For any uncalibrated non-Bayes estimator with covariance $\left(u,m,Q\right)$, $R_{C_{0}}$ is scale-invariant (depending only on $q_{\mathrm{eff}}$ and $\kappa/\sqrt{u}$), whereas plug-in $H$ under $\left|\hat{h}\right|>\kappa$ depends on the full bivariate law $H\left(u,m,Q,\kappa\right)$ including output variance $Q$ (Appx.~\ref{app:hallucination}).

\section{Replica-Symmetric Theory and Phase Diagram}
\label{sec:replica}

We compute the Bayes-optimal overlap $q\left(\ab,\kappa,\beta\right)$ from the average log-evidence (free entropy) $\Phi_{\mathrm{free}}=\lim_{d,L\to\infty}\frac{1}{r\left(d+L\right)}\mathbb{E}_{\mathcal{D}_{n}}\left[\ln\mathcal{Z}\left(\mathcal{D}_{n}\right)\right]$ via the replica method~\cite{mezard2009information,schulke2016phase,erba2025bilinear}, with vanishing jitter $\sigma_{0}\to 0^{+}$ and a spherical norm cutoff keeping integer moments finite (Appx.~\ref{app:replica}). Under the \emph{replica-symmetric (RS) ansatz} (the mean-field assumption that typical posterior samples share a single overlap with the teacher, consistent with Nishimori stability~\cite{nishimori2001statistical,zdeborova2016statistical}), the free entropy decouples into prior and channel terms:
\begin{align}
    \Phi_{\mathrm{RS}}\left(q,\hat{q}\right)=-\frac{1}{2}q\hat{q}+\Psi_{\mathrm{prior}}\left(\hat{q};\beta\right)+\ab\,\Psi_{\mathrm{out}}\left(q;\kappa\right),
    \label{eq:rs_free_entropy}
\end{align}
where $\Psi_{\mathrm{out}}\left(q;\kappa\right)=\int Dz\int dy\,I_{\mathrm{out}}\left(z,y;q\right)\ln I_{\mathrm{out}}\left(z,y;q\right)$, $Dz=\phi\left(z\right)dz$, and $I_{\mathrm{out}}\left(z,y;q\right)=\int Dh\,P_{\mathrm{out}}\left(y\mid\sqrt{q}\,z+\sqrt{1-q}\,h\right)$. Extremizing Eq.~\eqref{eq:rs_free_entropy} yields the state-evolution equations
\begin{align}
    q=g_{\mathrm{A}}\left(\hat{q}\right)g_{\mathrm{B}}\left(\hat{q}\right),\quad \hat{q}=\ab\,G_{\mathrm{out}}\left(q,\kappa\right),
    \label{eq:state_equations}
\end{align}
where the low-width Gaussian prior gives (for $\hat{q}>\sqrt{\beta}/\left(1+\beta\right)$, and $0$ otherwise)
\begin{align}
    g_{\mathrm{A}}\left(\hat{q}\right)=\frac{\left(\beta+1\right)^{2}\hat{q}^{2}-\beta}{\left(\beta+1\right)\hat{q}\left[\left(\beta+1\right)\hat{q}+1\right]},\quad
    g_{\mathrm{B}}\left(\hat{q}\right)=\frac{\left(\beta+1\right)^{2}\hat{q}^{2}-\beta}{\left(\beta+1\right)\hat{q}\left[\left(\beta+1\right)\hat{q}+\beta\right]},
    \label{eq:gA_gB}
\end{align}
and $G_{\mathrm{out}}\left(q,\kappa\right)\equiv 2\partial_{q}\Psi_{\mathrm{out}}\left(q;\kappa\right)=\frac{1}{q}\int Dz\int dy\,\left[\partial_{z}I_{\mathrm{out}}\left(z,y;q\right)\right]^{2}/I_{\mathrm{out}}\left(z,y;q\right)$ is the Fisher information extracted per sample at overlap $q$.

\begin{proposition}[Exact Three-Term Decomposition of the Evidence-Censored Channel]
\label{prop:gout}
For every $q\in\left(0,1\right)$ and $\kappa\ge 0$, the Fisher channel function of Eq.~\eqref{eq:pout_measure} decomposes exactly as
\begin{align}
    G_{\mathrm{out}}\left(q,\kappa\right)=\frac{2\Phib\left(\kappa\right)}{1-q}+2\kappa\phi\left(\kappa\right)+\frac{T_{2}\left(q,\kappa\right)}{q},
    \label{eq:gout}
\end{align}
where $T_{2}\left(q,\kappa\right)=\int Dz\,\left[\partial_{z}M_{q}\left(z\right)\right]^{2}/M_{q}\left(z\right)$ and $M_{q}\left(z\right)\equiv I_{\mathrm{out}}\left(z,\Rref;q\right)=\Phi\left(\frac{\kappa-\sqrt{q}\,z}{\sqrt{1-q}}\right)-\Phi\left(\frac{-\kappa-\sqrt{q}\,z}{\sqrt{1-q}}\right)$, with two-sided asymptotics
\begin{align}
    G_{\mathrm{out}}\left(q,\kappa\right)&=J_{\kappa}+g_{1}\left(\kappa\right)q+O\left(q^{2}\right) && \left(q\to 0^{+}\right),\label{eq:gout_smallq}\\
    G_{\mathrm{out}}\left(q,\kappa\right)&=\frac{2\Phib\left(\kappa\right)}{1-q}+\frac{2C_{2}\phi\left(\kappa\right)}{\sqrt{1-q}}+O\left(1\right) && \left(q\to 1^{-}\right),\label{eq:gout_largeq}
\end{align}
where $J_{\kappa}=2\left[\kappa\phi\left(\kappa\right)+\Phib\left(\kappa\right)\right]$, $g_{1}\left(\kappa\right)=2\Phib\left(\kappa\right)+4\kappa^{2}\phi\left(\kappa\right)^{2}/\left[2\Phi\left(\kappa\right)-1\right]$, and $C_{2}=\int_{-\infty}^{\infty}\left[\phi\left(t\right)^{2}/\Phib\left(t\right)\right]dt\approx 0.903$ (proof in Appxs.~\ref{app:channel}--\ref{app:strong}).
\end{proposition}

\begin{wrapfigure}[22]{r}{0.38\textwidth}
    \vspace{0pt}
    \includegraphics[width=\linewidth]{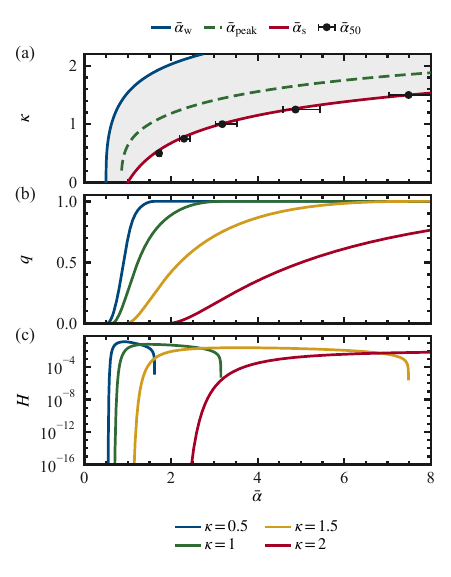}
    \vspace{-6pt}
    \let\normalsize\small
    \setlength{\abovecaptionskip}{1pt}
    \caption{\textbf{RS phase diagram and learning curves ($\beta=1$).} (a)~Boundaries $\ab_{\mathrm{w}}$, $\ab_{\mathrm{peak}}$, $\ab_{\mathrm{s}}$ with multi-$\kappa$ midpoints $\ab_{50}$ ($d=128$, $95\%$ CIs). (b)~Overlap $q\left(\ab\right)$ and (c)~unsupported rate $H\left(\ab\right)$ for $\kappa\in\left\{0.5,1,1.5,2\right\}$.}
    \label{fig:thresholds}
    \vspace{-0.5\baselineskip}
\end{wrapfigure}

\noindent The three terms in Eq.~\eqref{eq:gout} correspond directly to exact answered hyperplanes ($2\Phib\left(\kappa\right)/\left(1-q\right)$), the sharp selection boundary at $\left|h\right|=\kappa$ ($2\kappa\phi\left(\kappa\right)$), and refusal slab inequalities ($T_{2}/q$). Combining Proposition~\ref{prop:gout} with Eq.~\eqref{eq:gA_gB} determines the entire RS phase diagram (Fig.~\ref{fig:thresholds}).

\begin{proposition}[RS Recovery Thresholds and Quadratic Strong-Recovery Scaling]
\label{prop:thresholds}
Within the RS state evolution~\eqref{eq:state_equations}--\eqref{eq:gA_gB} for low-width evidence-censored BSR ($\kappa>0$, $\beta\ge 1$):
\begin{enumerate}\setlength{\itemsep}{0.5pt}\setlength{\parskip}{0pt}\setlength{\topsep}{1pt}
    \item \emph{Weak recovery:} An informative branch $q>0$ bifurcates continuously at $\ab_{\mathrm{w}}\left(\kappa,\beta\right)=\frac{\sqrt{\beta}}{\left(1+\beta\right)J_{\kappa}}$ with quadratic onset $q\left(\ab\right)=\delta^{2}\left[1+2b\left(\kappa\right)\delta+O\left(\delta^{2}\right)\right]$ at $\beta=1$ ($\delta=\ab/\ab_{\mathrm{w}}-1$, $b\left(\kappa\right)=g_{1}\left(\kappa\right)/J_{\kappa}-1$) and positive free-entropy excess $\Delta\Phi=\delta^{3}/12+O\left(\delta^{4}\right)>0$.
    \item \emph{Finite strong recovery:} Exact recovery ($q\to 1^{-}$) occurs at the finite, $\beta$-independent threshold $\ab_{\mathrm{s}}\left(\kappa\right)=\frac{1}{2\Phib\left(\kappa\right)}$, spanning a partial-knowledge window $\ab_{\mathrm{s}}/\ab_{\mathrm{w}}=\frac{1+\beta}{2\sqrt{\beta}}\left[1+\kappa\phi\left(\kappa\right)/\Phib\left(\kappa\right)\right]$.
    \item \emph{Quadratic critical approach:} As $\ab\to\ab_{\mathrm{s}}\left(\kappa\right)^{-}$, the estimation error vanishes quadratically:
    \begin{align}
        \mathrm{MMSE}=1-q\simeq\left[\frac{1-2\ab\Phib\left(\kappa\right)}{2\ab C_{2}\phi\left(\kappa\right)}\right]^{2}.
        \label{eq:approach}
    \end{align}
\end{enumerate}
\end{proposition}

\begin{table}[tbp]
\centering
\caption{Output-channel comparison in low-width BSR ($\beta\ge 1$). Matched random erasure reveals $h^{\mu}$ noiselessly with probability $p=2\Phib\left(\kappa\right)$ independently of $h^{\mu}$. Only evidence censoring combines an accelerated $\ab_{\mathrm{w}}$, a finite $\beta$-independent $\ab_{\mathrm{s}}$, and quadratic MMSE extinction.}
\label{tab:channel_compare}
\setlength{\tabcolsep}{4.5pt}
\small
\begin{adjustbox}{max width=\linewidth}
\begin{tabular}{lcccc}
\toprule
Output channel & $G_{\mathrm{out}}\left(q\right)$ & Weak threshold $\ab_{\mathrm{w}}$ & Strong threshold $\ab_{\mathrm{s}}$ & Approach as $\ab\to\ab_{\mathrm{s}}^{-}$ \\
\midrule
Uncensored ($\kappa=0$) & $\left(1-q\right)^{-1}$ & $\sqrt{\beta}/\left(1+\beta\right)$ & $1$ & Linear: $1-q\propto\left(1-\ab\right)$ \\
Additive noise ($\Delta>0$) & $\left(\Delta+1-q\right)^{-1}$ & $\sqrt{\beta}\left(1+\Delta\right)/\left(1+\beta\right)$ & $\infty$ & Power law: $O\left(\ab^{-1}\right)$ \\
Random erasure ($p=2\Phib\left(\kappa\right)$) & $p/\left(1-q\right)$ & $\sqrt{\beta}/\left[\left(1+\beta\right)p\right]$ & $1/\left[2\Phib\left(\kappa\right)\right]$ & Linear: $1-q\propto\left(\ab_{\mathrm{s}}-\ab\right)$ \\
Evidence censoring ($\kappa>0$) & $\frac{2\Phib\left(\kappa\right)}{1-q}+2\kappa\phi\left(\kappa\right)+\frac{T_{2}\left(q,\kappa\right)}{q}$ & $\sqrt{\beta}/\left[\left(1+\beta\right)J_{\kappa}\right]$ & $1/\left[2\Phib\left(\kappa\right)\right]$ & Quadratic: $1-q\propto\left(\ab_{\mathrm{s}}-\ab\right)^{2}$ \\
\bottomrule
\end{tabular}
\end{adjustbox}
\vspace{-4pt}
\end{table}

\Needspace{240pt}

\paragraph{Why censoring is unique, soft-refusal universality, and RS scope.}
Table~\ref{tab:channel_compare} contrasts all four channels. Additive noise keeps $G_{\mathrm{out}}$ bounded ($\ab_{\mathrm{s}}=\infty$~\cite{erba2025bilinear}), while matched random erasure ($T_{2}\equiv 0$) raises $\ab_{\mathrm{w}}$ and yields \emph{linear} MMSE extinction. Evidence censoring leverages both $2\kappa\phi\left(\kappa\right)$ (lowering $\ab_{\mathrm{w}}$) and the $\sqrt{1-q}$ refusal boundary layer around $\left|z\right|\approx\kappa$ (inducing quadratic scaling). Crucially, this quadratic regime survives smooth logistic refusal $P\left(\Rref\mid h\right)=\sigma\left(\left(\kappa-\left|h\right|\right)/T\right)$: the entire critical transition collapses onto a parameter-free universal scaling function $\mathcal{F}\left(s\right)$ of $s=\sqrt{1-q}/T$ (Proposition~\ref{prop:soft}, Fig.~\ref{fig:s1_soft_chow}(c) in Appx.~\ref{app:soft_censor}), whose local exponent $\nu_{\mathrm{eff}}\left(s\right)\in\left[1,2\right]$ tracks quadratic scaling for $1-q\gg T^{2}$ and rounds smoothly to linear scaling for $1-q\ll T^{2}$ around the characteristic scale $1-q\sim T^{2}$. Within the RS sector, $\Phi_{\mathrm{RS}}\left(q,\hat{q}\left(q\right)\right)=\left(\frac{1}{2}-\ab\Phib\left(\kappa\right)\right)\ln\left(1-q\right)+O\left(1\right)\to-\infty$ as $q\to 1^{-}$ for all $\ab<\ab_{\mathrm{s}}$, strictly ruling out any RS first-order jump to $q=1$, while broad numerical scans of $\ab\left(q\right)$ across $\beta$ and $\kappa$ confirm strict monotonicity (Appx.~\ref{app:strong}).

\section{The Anatomy of Unsupported Answering}
\label{sec:hallucination}

Under Eq.~\eqref{eq:joint_gaussian}, matched-threshold coverage and unsupported answering take the single-letter forms
\begin{align}
    C\left(q,\kappa\right)=2\Phib\left(\frac{\kappa}{\sqrt{q}}\right),\quad
    H\left(q,\kappa\right)=\int_{\left|t\right|>\kappa}\frac{e^{-t^{2}/\left(2q\right)}}{\sqrt{2\pi q}}\left[\Phi\left(\frac{\kappa-t}{\sqrt{1-q}}\right)-\Phi\left(\frac{-\kappa-t}{\sqrt{1-q}}\right)\right]dt.
    \label{eq:ch}
\end{align}
Unsupported answering vanishes identically for $\ab\le\ab_{\mathrm{w}}$ ($q=0$, universal abstention) and $\ab\ge\ab_{\mathrm{s}}$ ($q=1$, exact boundary match), confining it strictly to the intermediate partial-knowledge dome $\left(\ab_{\mathrm{w}},\ab_{\mathrm{s}}\right)$ (Fig.~\ref{fig:thresholds}(c)).

\begin{theorem}[Singular Ignition and Linear Extinction of Unsupported Answering]
\label{thm:hallucination}
For every $\kappa>0$, the single-letter observables~\eqref{eq:ch} satisfy (proof in Appx.~\ref{app:hallucination}):
\begin{enumerate}\setlength{\itemsep}{0.5pt}\setlength{\parskip}{0pt}\setlength{\topsep}{1pt}
    \item \emph{Essential-singularity ignition ($q\to 0^{+}$):} $H\left(q,\kappa\right)\simeq\sqrt{\frac{2}{\pi}}\frac{\Phi\left(2\kappa\right)-1/2}{\kappa}\sqrt{q}\,e^{-\kappa^{2}/\left(2q\right)}$ and $C\left(q,\kappa\right)\simeq\sqrt{\frac{2}{\pi}}\frac{\sqrt{q}}{\kappa}\,e^{-\kappa^{2}/\left(2q\right)}$, so the initial error ratio is nonzero and $\beta$-independent: $\lim_{q\to 0^{+}}H\left(q,\kappa\right)/C\left(q,\kappa\right)=\Phi\left(2\kappa\right)-\frac{1}{2}$.
    \item \emph{Linear extinction ($q\to 1^{-}$):} Combining $H\left(q,\kappa\right)=\sqrt{\frac{2}{\pi}}\,\phi\left(\kappa\right)\sqrt{1-q}+O\left(1-q\right)$ with Eq.~\eqref{eq:approach} cancels $\phi\left(\kappa\right)$ identically:
    \begin{align}
        H\left(\ab\right)\simeq\sqrt{\frac{2}{\pi}}\,\frac{1-2\ab\Phib\left(\kappa\right)}{2\ab C_{2}},\quad \ab\to\ab_{\mathrm{s}}\left(\kappa\right)^{-}.
        \label{eq:extinction}
    \end{align}
\end{enumerate}
\end{theorem}

\begin{figure}[tbp]
    \centering
    \includegraphics[width=0.95\linewidth]{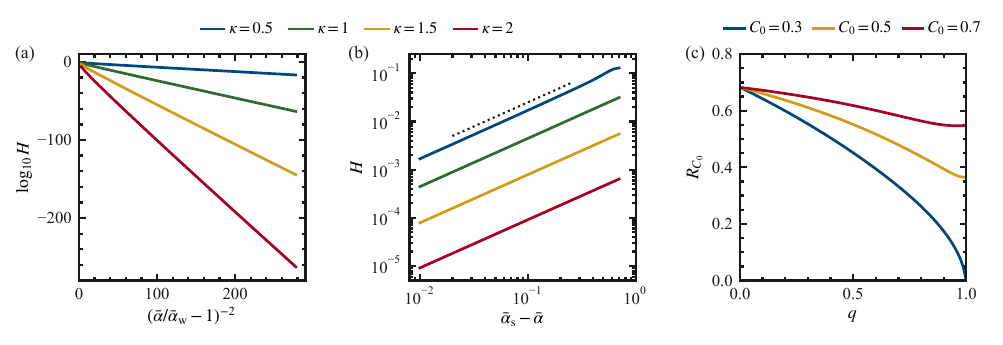}
    \let\normalsize\small
    \setlength{\abovecaptionskip}{2pt}
    \caption{\textbf{Asymptotic regimes of unsupported answering and selective risk ($\beta=1$).} (a)~Essential-singularity ignition near $\ab_{\mathrm{w}}$: $\log_{10}H$ scales linearly in $\left(\ab/\ab_{\mathrm{w}}-1\right)^{-2}$. (b)~Linear extinction near $\ab_{\mathrm{s}}$ (dotted: unit slope). (c)~Fixed-coverage selective risk $R_{C_{0}}\left(q,1\right)$ versus $q$, decreasing strictly from $2\Phi\left(1\right)-1$ to the floor~\eqref{eq:floor}.}
    \label{fig:hallucination}
\end{figure}

Composing Theorem~\ref{thm:hallucination} with $q\simeq\left(\ab/\ab_{\mathrm{w}}-1\right)^{2}$ shows that unsupported answering awakens via $\ln H\simeq-\frac{\kappa^{2}}{2}\left(\ab/\ab_{\mathrm{w}}-1\right)^{-2}$ with a substantial fraction of initial answers unsupported (Figs.~\ref{fig:hallucination}(a)--(b), Table~\ref{tab:s_benchmarks}), peaks once at an intermediate sample complexity $\ab_{\mathrm{peak}}\left(\kappa\right)$, and extinguishes linearly at $\ab_{\mathrm{s}}$.

\paragraph{Chow-optimal abstention, sign errors, and threshold mismatch.}
Since $\hat{h}\sim\mathcal{N}\left(0,q\right)$ undergoes Bayes variance shrinkage, one might ask whether the dome relies on the plug-in rule $\left|\hat{h}\right|>\kappa$. Under Chow's optimal reject-option loss~\cite{chow1970optimum} (refusal cost $\lambda$, unsupported-answer cost $1$), answering iff $p_{\mathrm{sup}}\left(\hat{h}\right)=\mathbb{P}\left(\left|h\right|>\kappa\mid\hat{h}\right)\ge 1-\lambda$ yields an adaptive threshold $\tau^{*}\left(q,\kappa,\lambda\right)$ whose error $H_{\mathrm{Chow}}\left(\ab\right)$ retains a pronounced dome whenever $\lambda<2\Phi\left(\kappa\right)-1$ (Fig.~\ref{fig:s1_soft_chow}(a); Appx.~\ref{app:hallucination}). Comparing $H$ against answered-set sign-flip errors $E_{\mathrm{sign}}$ shows that boundary false acceptance dominates by orders of magnitude under strong refusal ($\kappa\ge 1$, Fig.~\ref{fig:s1_soft_chow}(b)), whereas both error modes remain comparable under weak censoring. When test and training thresholds decouple ($\kappa_{\mathrm{test}}\neq\kappa_{\mathrm{train}}$), conservative deployment ($\kappa_{\mathrm{test}}\ge\kappa_{\mathrm{train}}$) still extinguishes $H\to 0$ at $q=1$, while aggressive answering ($\kappa_{\mathrm{test}}<\kappa_{\mathrm{train}}$) leaves an irreducible floor $2\left[\Phi\left(\kappa_{\mathrm{train}}\right)-\Phi\left(\kappa_{\mathrm{test}}\right)\right]$.

\paragraph{Does more knowledge ever hurt? Fixed-coverage selective risk.}
The non-monotone dome reflects expanding coverage $C\left(q,\kappa\right)$. Fixing coverage at $C_{0}\in\left(0,1\right]$ resolves this cleanly: more knowledge \emph{always} strictly reduces selective risk (Fig.~\ref{fig:hallucination}(c)).

\begin{theorem}[Optimal Confidence Ranking and Strict Monotonicity of Selective Risk]
\label{thm:risk}
Under Eq.~\eqref{eq:joint_gaussian}, for every $\kappa>0$ and $q\in\left(0,1\right)$ (proof in Appx.~\ref{app:hallucination}):
\begin{enumerate}\setlength{\itemsep}{0.5pt}\setlength{\parskip}{0pt}\setlength{\topsep}{1pt}
    \item \emph{Neyman--Pearson optimality:} $p_{\mathrm{sup}}\left(t\right)$ increases strictly in $\left|t\right|$, so thresholding $\left|\hat{h}\right|>\sqrt{q}\,z_{0}$ with $z_{0}=\Phi^{-1}\left(1-C_{0}/2\right)$ uniquely minimizes selective risk at coverage $C_{0}$.
    \item \emph{Strict monotonicity:} Writing $R_{C_{0}}\left(q,\kappa\right)=\left[2\Phi\left(\kappa\right)-1-M\left(\sqrt{q}\right)\right]/C_{0}$ with $M\left(\rho\right)=\mathbb{P}\left(\left|Z\right|\le z_{0},\left|H\right|\le\kappa\right)$ and applying Plackett's identity (differentiating bivariate Gaussian probabilities in correlation $\rho$)~\cite{plackett1954reduction} gives $\partial_{q}R_{C_{0}}=-M'\left(\sqrt{q}\right)/\left(2C_{0}\sqrt{q}\right)<0$, descending strictly from $2\Phi\left(\kappa\right)-1$ to
    \begin{align}
        R_{C_{0}}\left(1,\kappa\right)=\max\left(0,\;1-\frac{2\Phib\left(\kappa\right)}{C_{0}}\right).
        \label{eq:floor}
    \end{align}
\end{enumerate}
\end{theorem}

\section{Empirical Validation, Optimization Dynamics, and Attention Bridge}
\label{sec:experiments}

We validate the phase diagram across four algorithmic suites: finite-size Matrix-GAMP inside the dome, spectral and Levenberg--Marquardt boundary benchmarks, a controlled gradient-descent ablation, and a realizable two-layer self-attention Transformer on correlated sequences.

\subsection{Matrix-GAMP: interior dome, finite-size scaling, and soft-refusal crossover}
\label{subsec:amp}

To test the interior of $\left(\ab_{\mathrm{w}},\ab_{\mathrm{s}}\right)$ and measure critical MMSE exponents in finite dimensions, we implement low-rank Matrix-GAMP~\cite{parker2014bilinear,gerbelot2023graph} pairing exact hard or soft channel moments with the finite-size singular-value Onsager reaction term (which cancels self-feedback between iterates) of \citet{candes2013unbiased} (Algorithm~\ref{alg:amp}, Appx.~\ref{app:amp}). Using spherical teachers ($\left\|u_{*}\right\|_{2}^{2}=d$, $\left\|v_{*}\right\|_{2}^{2}=L$) removes finite-size teacher-norm dispersion so the critical edge is cleanly resolved, enabling direct measurement of true Frobenius $\mathrm{MMSE}=\left\|S_{*}-\hat{S}\right\|_{F}^{2}/\left(dL\right)$ and unseen test-set $H_{\mathrm{test}}$.

\begin{figure}[tbp]
    \centering
    \includegraphics[width=0.95\linewidth]{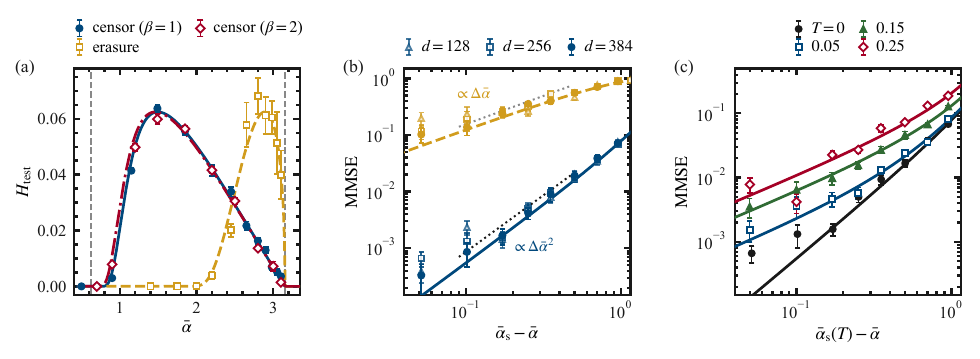}
    \let\normalsize\small
    \setlength{\abovecaptionskip}{2pt}
    \caption{\textbf{Finite-size Matrix-GAMP validation ($\kappa=1$, spherical teachers; curves: RS theory, markers: mean $\pm$ SE).} (a)~Direct test-set dome $H_{\mathrm{test}}$ for censoring ($\beta=1,2$) and matched erasure. (b)~Three-size FSS ($d\in\left\{128,256,384\right\}$) of Frobenius MMSE separating quadratic censoring (mid-window slope $\to 2.00\pm 0.14$ at $d=384$) from linear erasure ($\to 0.85\pm 0.07$; dotted guides: slopes $2,1$). (c)~Four-temperature soft-refusal Matrix-GAMP ($T\in\left\{0,0.05,0.15,0.25\right\}$, $d=256$; wide-window slopes $2.13\to 1.69\to 1.47\to 1.29$, near-threshold $\approx 1.0$).}
    \label{fig:bigamp}
\end{figure}

Fig.~\ref{fig:bigamp} corroborates all three core predictions (full checkpoints and slope standard errors in Table~\ref{tab:s_amp}; $q_{\mathrm{eff}}$ sweeps including additive noise in Fig.~\ref{fig:s3_gd_tf_controls}(a)). First, direct test-set evaluation reproduces the complete partial-knowledge dome (Fig.~\ref{fig:bigamp}(a)), with the rectangular regime capturing both the earlier weak onset and invariant $\ab_{\mathrm{s}}$, while matched erasure exhibits a delayed, narrower peak. Second, finite-size scaling across increasing matrix dimensions (Fig.~\ref{fig:bigamp}(b)) confirms that Frobenius MMSE tracks $1-q_{\mathrm{eff}}$ tightly (verifying finite-size Nishimori consistency) while cleanly separating the two universality classes: near-threshold censoring slopes converge monotonically toward quadratic scaling, whereas matched random erasure converges upward toward linear scaling. Third, running Matrix-GAMP directly on the soft-refusal channel across increasing temperatures $T$ (Fig.~\ref{fig:bigamp}(c)) directly observes the continuous downward shift from quadratic toward linear critical exponents predicted by Proposition~\ref{prop:soft}.

\subsection{Phase-boundary benchmarks: spectral recovery, counting, and overdispersion}
\label{subsec:endpoints}

\begin{figure}[tbp]
    \centering
    \includegraphics[width=0.95\linewidth]{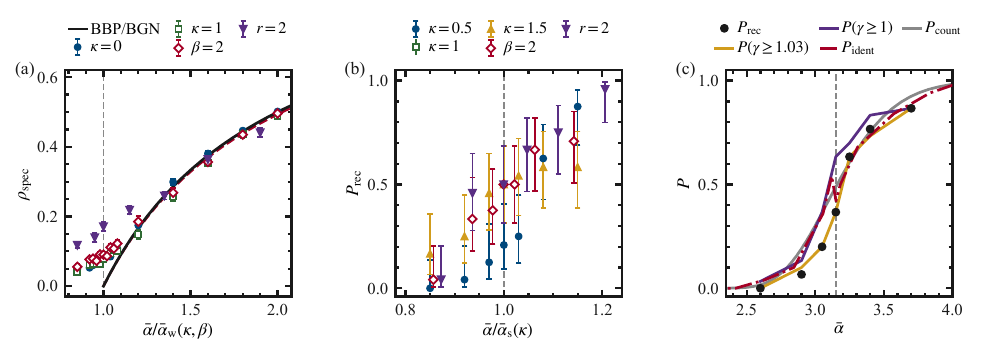}
    \let\normalsize\small
    \setlength{\abovecaptionskip}{2pt}
    \caption{\textbf{Phase-boundary benchmarks across $\kappa,\beta,r$.} (a)~Spectral alignment $\rho_{\mathrm{spec}}$ collapsed onto $\ab/\ab_{\mathrm{w}}\left(\kappa,\beta\right)$ against BBP/BGN curves (black: $\beta=1$; crimson dashed: $\beta=2$). (b)~Multi-$\kappa$ ($d=128$), $\beta=2$, and $r=2$ ($d=64$) LM recovery $P_{\mathrm{rec}}$ collapsed onto $\ab/\ab_{\mathrm{s}}\left(\kappa\right)$ (Wilson CIs~\cite{wilson1927probable}). (c)~Instance anatomy at $d=256,\kappa=1$: $P_{\mathrm{rec}}$ tracks $P\left(\gamma\ge 1.03\right)$ and gauge-projected identifiability $P_{\mathrm{ident}}$, alongside $P\left(\gamma\ge 1\right)$ and $P_{\mathrm{count}}$.}
    \label{fig:endpoints}
\end{figure}

At $\ab_{\mathrm{w}}$, the answered-sample spectral matrix $Y_{\mathrm{spec}}=\frac{1}{n}\sum_{\mu=1}^{n}y^{\mu}\mathbb{I}\left(\left|y^{\mu}\right|>\kappa\right)\left(X^{\mu}\right)^{\top}$~\cite{mondelli2019fundamental,lu2020phase} obeys $\mathbb{E}\left[Y_{\mathrm{spec}}\mid S_{*}\right]=\frac{J_{\kappa}}{\sqrt{Ld}}S_{*}$ by the distributional Stein lemma~\cite{stein1981estimation}, carrying $r$ signal singular values $J_{\kappa}/\sqrt{r}$ (as $S_{*}=U_{*}V_{*}/\sqrt{r}$) against orthogonal noise entry variance $J_{\kappa}/n$ (Appx.~\ref{app:spectral}). Balancing $J_{\kappa}/\sqrt{r}$ against the rectangular Benaych-Georges--Nadakuditi (BGN) critical spike threshold $\sqrt{J_{\kappa}/n}\left(Ld\right)^{1/4}$~\cite{baik2005phase,benaych2012singular} yields $n>r\sqrt{Ld}/J_{\kappa}\iff\ab>\ab_{\mathrm{w}}\left(\kappa,\beta\right)$. Plotting subspace alignment against $\ab/\ab_{\mathrm{w}}\left(\kappa,\beta\right)$ collapses uncensored, censored, rectangular, and rank-two regimes onto the parameter-free BBP/BGN curves (Fig.~\ref{fig:endpoints}(a); per-$d$ panels in Fig.~\ref{fig:s2_spectral_full}).

At $\ab_{\mathrm{s}}$, a multi-start Levenberg--Marquardt (LM) solver~\cite{levenberg1944method,marquardt1963algorithm,chi2019nonconvex} enforcing structural isolation between answered-only (\texttt{ans}) and full-censored (\texttt{full}) modes (Algorithm~\ref{alg:lm}, Appx.~\ref{app:numerics}) collapses recovery curves across $\kappa$, $\beta$, and $r$ onto $\ab/\ab_{\mathrm{s}}\left(\kappa\right)=1$ (Fig.~\ref{fig:endpoints}(b); finite-size midpoints bracket $\ab_{\mathrm{s}}$ within bootstrap CIs~\cite{efron1979bootstrap}, Table~\ref{tab:s_midpoints}). Organizing instances by the counting ratio $\gamma\equiv n_{\mathrm{ans}}/\left[r\left(d+L\right)-r^{2}\right]$ reveals a sharp instance-level transition (Fig.~\ref{fig:endpoints}(c), Table~\ref{tab:counting}): recovery tracks both the answered-count threshold and gauge-projected local Jacobian identifiability $P_{\mathrm{ident}}$ (full rank orthogonal to the scaling-gauge direction $\left(u_{*},-v_{*}\right)$; Appx.~\ref{app:numerics}), separating sub-critical from super-critical rank-two realizations without exception. Below $\gamma=1$, \texttt{ans} mode fails uniformly while \texttt{full} mode achieves high-precision \emph{approximate} recovery that vanishes identically as the error tolerance tightens (Table~\ref{tab:tolerance}). Finally, shared fluctuations in the random teacher norm $R=\left\|S_{*}\right\|_{F}/\sqrt{dL}$ inflate $\mathrm{Var}\left(n_{\mathrm{ans}}\right)/\left[np_{\kappa}\left(1-p_{\kappa}\right)\right]$ by a dimension- and rank-independent thermodynamic factor $1+\frac{\left(1+\beta\right)^{2}}{2\beta}\frac{\ab\left[2\kappa\phi\left(\kappa\right)\right]^{2}}{p_{\kappa}\left(1-p_{\kappa}\right)}$, matching empirical count variance across both rank-one and rank-two suites (Proposition~\ref{prop:overdispersion} in Appx.~\ref{app:spectral}, Table~\ref{tab:s_midpoints}).

\subsection{Gradient descent: entropic plateaus, effective noise, and calibration}
\label{subsec:gd}

We examine full-batch gradient descent (GD) on $\hat{S}=\hat{u}\hat{v}^{\top}$ ($a^{\mu}=\mathbb{I}\left(\left|h^{\mu}\right|>\kappa\right)$, $\kappa=1$) across four objectives: the channel-matched hinge-slab and naive zero-imputation losses,
\begin{align*}
    \mathcal{L}_{\mathrm{hinge}}&=\frac{1}{2n}\sum_{\mu=1}^{n}\left[a^{\mu}\left(\hat{h}^{\mu}-y^{\mu}\right)^{2}+\left(1-a^{\mu}\right)\mathrm{ReLU}\left(\left|\hat{h}^{\mu}\right|-\kappa\right)^{2}\right],\\
    \mathcal{L}_{\mathrm{sq}}&=\frac{1}{2n}\sum_{\mu=1}^{n}\left(\hat{h}^{\mu}-a^{\mu}y^{\mu}\right)^{2},
\end{align*}
alongside an erasure control $\mathcal{L}_{\mathrm{erase}}$ discarding refusals and the uncensored reference $\mathcal{L}_{\mathrm{full}}$. Under standard budgets, GD stalls on an \emph{entropic plateau} (a flat region of the non-convex factorized landscape~\cite{erba2025bilinear}) with vanishing overlap well past $\ab_{\mathrm{w}}$, pinning fixed-coverage selective risk at the random-ranking ceiling $2\Phi\left(\kappa\right)-1$ until optimization escapes near $\ab_{\mathrm{s}}$ (Fig.~\ref{fig:s3_gd_tf_controls}(b)).

\begin{figure}[tbp]
    \centering
    \includegraphics[width=0.95\linewidth]{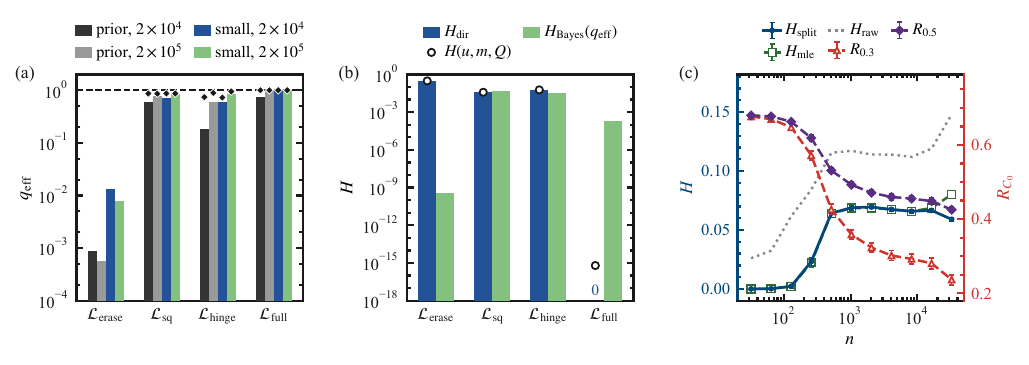}
    \let\normalsize\small
    \setlength{\abovecaptionskip}{2pt}
    \caption{\textbf{GD ablation, calibration audit, and attention bridge ($\kappa=1$).} (a)~Controlled $2\times 2$ GD ablation ($d=128,\ab=2.84$, $12$ matched seeds/cell): bars show mean $q_{\mathrm{eff}}$, diamonds show escaped-seed medians ($\mathcal{L}_{\mathrm{hinge}}$ reaches $0.945$ vs.\ $\mathcal{L}_{\mathrm{sq}}$ ceiling $0.866$), dashed line marks Bayes $q$. (b)~Calibration audit (\texttt{small}, $2\times 10^{5}$ steps): direct $H_{\mathrm{dir}}$ matches three-parameter $H\left(u,m,Q,\kappa\right)$ (open circles) to $10^{-3}$, whereas Bayes calibration $H_{\mathrm{Bayes}}\left(q_{\mathrm{eff}}\right)$ removes plateau overconfidence and lowers $\mathcal{L}_{\mathrm{hinge}}$ below $\mathcal{L}_{\mathrm{sq}}$ ($0.031$ vs.\ $0.052$). (c)~Realizable two-layer Transformer on AR(1) sequences ($L=16,d=32,\rho_{\mathrm{seq}}=0.5$, $20$ seeds, $3$-way split): $H_{\mathrm{split}}$ (peak at $n=2048, q_{\mathrm{eff}}=0.705$), deployable $H_{\mathrm{mle}}$, raw $H_{\mathrm{raw}}$ (left blue), and $R_{0.3},R_{0.5}$ (right vermilion).}
    \label{fig:gd_tf}
\end{figure}

Crossing all four losses with initialization scale and training horizon just below $\ab_{\mathrm{s}}$ (Fig.~\ref{fig:gd_tf}(a), Table~\ref{tab:s_gd}) isolates three mechanisms: $\mathcal{L}_{\mathrm{erase}}$ fails to escape in every cell, demonstrating that refusal slabs supply the decisive sub-$\ab_{\mathrm{s}}$ signal; $\mathcal{L}_{\mathrm{sq}}$ escapes faster yet hits an immutable escaped-median accuracy ceiling invariant to initialization and horizon; and in escaped-seed median accuracy, $\mathcal{L}_{\mathrm{hinge}}$ cleanly breaks past that ceiling at long horizons and achieves lower fixed-coverage selective risk once all seeds escape, though its slower escape from prior initialization delays seed-mean convergence. Stein's lemma explains $\mathcal{L}_{\mathrm{sq}}$'s ceiling (Appx.~\ref{app:spectral}): its population minimizer $J_{\kappa}S_{*}$ is directionally unbiased, yet its orthogonal residual $f_{\kappa}\left(h\right)-J_{\kappa}h$ acts as an irreducible \emph{effective additive noise} $\Delta_{\mathrm{eff}}=J_{\kappa}\left(1-J_{\kappa}\right)>0$, pushing exact recovery to infinity.

Moreover, Fig.~\ref{fig:gd_tf}(b) and Table~\ref{tab:s_gd_cal} show that raw plug-in $H_{\mathrm{dir}}$ tracks the general three-parameter Gaussian law $H\left(u,m,Q,\kappa\right)$ across all ablation cells, \emph{not} Bayes-calibrated Eq.~\eqref{eq:ch} ($Q=q_{\mathrm{eff}}$). Consequently, unshrunk plateau weight norms ($Q\gg q_{\mathrm{eff}}\approx 0$ in $\mathcal{L}_{\mathrm{erase}}$) provoke severe overconfident answering despite zero alignment, whereas $\mathcal{L}_{\mathrm{sq}}$'s Stein shrinkage artificially depresses raw $H_{\mathrm{dir}}$ via compressed output variance ($Q<q_{\mathrm{eff}}$); equal Bayes calibration reverses that ordering and reveals substantially lower unsupported answering under $\mathcal{L}_{\mathrm{hinge}}$.

\subsection{Attention bridge: a realizable two-layer Transformer on correlated sequences}
\label{subsec:transformer}

To test whether the dome and monotonic selective-risk decay persist beyond i.i.d.\ Gaussian inputs and bilinear maps, we train a position-preserving two-layer, four-head Transformer encoder on AR(1) correlated token sequences with positional encodings under a frozen one-layer attention teacher censored at $\kappa=1$, enforcing a strict train / held-out calibration / test split (Appx.~\ref{app:r2tf}, Table~\ref{tab:s_tf}). Alongside raw predictions ($H_{\mathrm{raw}}$) and held-out linear Bayes shrinkage ($H_{\mathrm{split}}$, zero test leakage), we test a \emph{fully deployable Tobit censored-MLE calibrator} ($H_{\mathrm{mle}}$) fitted exclusively from censored calibration observations $\left(y^{\mu},\Rref\right)$ without accessing refused labels.

As training data grow (Fig.~\ref{fig:gd_tf}(c)), representation overlap and coverage increase monotonically toward the teacher's support rate. Held-out calibrated $H_{\mathrm{split}}$ traces a statistically significant dome whose peak lands right near the BSR theoretical peak overlap before descending at larger sample sizes, while fixed-coverage selective risks decrease strictly throughout and answered-set sign errors remain negligible (Table~\ref{tab:s_tf}). Remarkably, the deployable censored-MLE calibrator $H_{\mathrm{mle}}$ closely tracks $H_{\mathrm{split}}$ across the rising and peak regimes before negative kurtosis in student logits induces a mild late-stage drift, whereas uncalibrated $H_{\mathrm{raw}}$ climbs monotonically, underscoring the operational necessity of variance calibration in nonlinear networks. An exact Gaussianized-teacher control reproduces the identical dome peak (Fig.~\ref{fig:s3_gd_tf_controls}(c)), confirming that the modest upward offset relative to the single-letter Gaussian curve arises from student logit non-Gaussianity rather than teacher non-Gaussianity.

\section{Discussion, Limitations, and Conclusion}
\label{sec:conclusion}

Statistical physics reveals evidence-based refusal as a distinct inference regime captured by neither additive noise nor random erasure: combining exact answered hyperplanes with convex refusal slabs accelerates weak recovery, preserves a finite $\beta$-independent strong threshold $\ab_{\mathrm{s}}=1/\left[2\Phib\left(\kappa\right)\right]$, and places exact recovery in a quadratic universality class $1-q\propto\left(\ab_{\mathrm{s}}-\ab\right)^{2}$ that smooth refusal rounds into linear scaling along $\mathcal{F}\left(\sqrt{1-q}/T\right)$. Unsupported answering lives strictly inside $\left(\ab_{\mathrm{w}},\ab_{\mathrm{s}}\right)$, survives Chow-optimal abstention, and is confirmed across Matrix-GAMP, boundary benchmarks, GD ablations, and a correlated-sequence Transformer, while fixed-coverage selective risk always declines with knowledge.

\paragraph{Limitations and open directions.}
Four boundaries scope our findings. First, $H$ isolates \emph{unsupported answering} (Type-I false acceptance) rather than fabricated entities or reasoning errors, and dominates sign errors specifically for $\kappa\ge 1$. Second, i.i.d.\ Gaussian BSR is mathematically rank-$r$ matrix sensing with additive prior--channel decoupling; our quadratic class transfers to general dead-zone channels with $\hat{q}\sim\left(1-q\right)^{-1}$, whereas our Transformer study provides a qualitative rather than asymptotic-exponent bridge. Third, our free entropy uses the RS ansatz (backed by Nishimori stability, RS jump exclusion, monotonicity scans, and Matrix-GAMP); proving global exclusion of non-RS sectors via adaptive interpolation~\cite{barbier2019optimal,barbier2019adaptive} remains open. Fourth, extending to extensive width $r=\rho\min\left(d,L\right)$~\cite{erba2025bilinear}, long-tailed singleton facts~\cite{kalai2024calibrated,zucchet2025facts}, and dynamical mean-field theory~\cite{mignacco2021dynamical} for plateau calibration are rich next steps.

\FloatBarrier
\bibliographystyle{unsrtnat}
\bibliography{ref_bsr}

@misc{kalai2025why,
  author = {Kalai, Adam Tauman and Nachum, Ofir and Vempala, Santosh S. and Zhang, Edwin},
  title = {Why Language Models Hallucinate},
  howpublished = {arXiv:2509.04664},
  year = {2025},
  url = {https://arxiv.org/abs/2509.04664},
}

@inproceedings{kalai2024calibrated,
  author = {Kalai, Adam Tauman and Vempala, Santosh S.},
  title = {Calibrated Language Models Must Hallucinate},
  booktitle = {Proc. Annu. ACM Symp. Theory Comput. (STOC)},
  pages = {160--171},
  year = {2024},
  doi = {10.1145/3618260.3649777},
}

@inproceedings{zucchet2025facts,
  author = {Zucchet, Nicolas and Bornschein, J\"org and Chan, Stephanie and Lampinen, Andrew and Pascanu, Razvan and De, Soham},
  title = {How Do Language Models Learn Facts? {Dynamics}, Curricula and Hallucinations},
  booktitle = {Proc. Conf. Lang. Model. (COLM)},
  year = {2025},
  url = {https://arxiv.org/abs/2503.21676},
}

@article{ji2023survey,
  author = {Ji, Ziwei and Lee, Nayeon and Frieske, Rita and Yu, Tiezheng and Su, Dan and Xu, Yan and Ishii, Etsuko and Bang, Ye Jin and Madotto, Andrea and Fung, Pascale},
  title = {Survey of Hallucination in Natural Language Generation},
  journal = {ACM Comput. Surv.},
  volume = {55},
  number = {12},
  pages = {1--38},
  year = {2023},
  doi = {10.1145/3571730},
}

@article{huang2025survey,
  author = {Huang, Lei and Yu, Weijiang and Ma, Weitao and Zhong, Weihong and Feng, Zhangyin and Wang, Haotian and Chen, Qianglong and Peng, Weihua and Feng, Xiaocheng and Qin, Bing and Liu, Ting},
  title = {A Survey on Hallucination in Large Language Models: Principles, Taxonomy, Challenges, and Open Questions},
  journal = {ACM Trans. Inf. Syst.},
  volume = {43},
  number = {2},
  pages = {1--55},
  year = {2025},
  doi = {10.1145/3703155},
}

@article{farquhar2024detecting,
  author = {Farquhar, Sebastian and Kossen, Jannik and Kuhn, Lorenz and Gal, Yarin},
  title = {Detecting Hallucinations in Large Language Models Using Semantic Entropy},
  journal = {Nature},
  volume = {630},
  pages = {625--630},
  year = {2024},
  doi = {10.1038/s41586-024-07421-0},
}

@inproceedings{yin2023large,
  author = {Yin, Zhangyue and Sun, Qiushi and Guo, Qipeng and Wu, Jiawen and Qiu, Xipeng and Huang, Xuanjing},
  title = {Do Large Language Models Know What They Don't Know?},
  booktitle = {Findings Assoc. Comput. Linguist.: ACL},
  pages = {8653--8665},
  year = {2023},
  doi = {10.18653/v1/2023.findings-acl.551},
}

@misc{kadavath2022language,
  author = {Kadavath, Saurav and Conerly, Tom and Askell, Amanda and Henighan, Tom and Drain, Dawn and Perez, Ethan and Schiefer, Nicholas and Hatfield-Dodds, Zac and DasSarma, Nova and Tran-Johnson, Eli and others},
  title = {Language Models (Mostly) Know What They Know},
  howpublished = {arXiv:2207.05221},
  year = {2022},
  doi = {10.48550/arXiv.2207.05221},
}

@inproceedings{kuhn2023semantic,
  author = {Kuhn, Lorenz and Gal, Yarin and Farquhar, Sebastian},
  title = {Semantic Uncertainty: Linguistic Invariances for Uncertainty Estimation in Natural Language Generation},
  booktitle = {Proc. Int. Conf. Learn. Represent. (ICLR)},
  year = {2023},
  url = {https://openreview.net/forum?id=VD-AYtP0dve},
}

@article{el2010foundations,
  author = {El-Yaniv, Ran and Wiener, Yair},
  title = {On the Foundations of Noise-Free Selective Classification},
  journal = {J. Mach. Learn. Res.},
  volume = {11},
  pages = {1605--1641},
  year = {2010},
  url = {https://jmlr.org/papers/v11/el-yaniv10a.html},
}

@article{chow1957optimum,
  author = {Chow, C. K.},
  title = {An Optimum Character Recognition System Using Decision Functions},
  journal = {IRE Trans. Electron. Comput.},
  volume = {EC-6},
  pages = {247--254},
  year = {1957},
  doi = {10.1109/TEC.1957.5222035},
}

@article{chow1970optimum,
  author = {Chow, C. K.},
  title = {On Optimum Recognition Error and Reject Tradeoff},
  journal = {IEEE Trans. Inf. Theory},
  volume = {16},
  number = {1},
  pages = {41--46},
  year = {1970},
  doi = {10.1109/TIT.1970.1054406},
}

@inproceedings{geifman2017selective,
  author = {Geifman, Yonatan and El-Yaniv, Ran},
  title = {Selective Classification for Deep Neural Networks},
  booktitle = {Adv. Neural Inf. Process. Syst. (NeurIPS)},
  volume = {30},
  pages = {4878--4887},
  year = {2017},
  url = {https://proceedings.neurips.cc/paper_files/paper/2017/hash/4a8423d5e91fda00bb7e46540e2b0cf1-Abstract.html},
}

@inproceedings{geifman2019selective,
  author = {Geifman, Yonatan and El-Yaniv, Ran},
  title = {{S}elective{N}et: {A} Deep Neural Network with an Integrated Reject Option},
  booktitle = {Proc. Int. Conf. Mach. Learn. (ICML)},
  series = {Proc. Mach. Learn. Res.},
  volume = {97},
  pages = {2151--2159},
  year = {2019},
  url = {https://proceedings.mlr.press/v97/geifman19a.html},
}

@inproceedings{cortes2016learning,
  author = {Cortes, Corinna and DeSalvo, Giulia and Mohri, Mehryar},
  title = {Learning with Rejection},
  booktitle = {Proc. Int. Conf. Algorithmic Learn. Theory (ALT)},
  series = {Lect. Notes Comput. Sci.},
  volume = {9925},
  pages = {67--82},
  year = {2016},
  doi = {10.1007/978-3-319-46379-7_5},
}

@book{nishimori2001statistical,
  author = {Nishimori, Hidetoshi},
  title = {Statistical Physics of Spin Glasses and Information Processing: An Introduction},
  publisher = {Oxford Univ. Press},
  year = {2001},
  doi = {10.1093/acprof:oso/9780198509417.001.0001},
}

@book{mezard2009information,
  author = {M\'ezard, Marc and Montanari, Andrea},
  title = {Information, Physics, and Computation},
  publisher = {Oxford Univ. Press},
  year = {2009},
  doi = {10.1093/acprof:oso/9780198570837.001.0001},
}

@article{zdeborova2016statistical,
  author = {Zdeborov\'a, Lenka and Krzakala, Florent},
  title = {Statistical Physics of Inference: Thresholds and Algorithms},
  journal = {Adv. Phys.},
  volume = {65},
  number = {5},
  pages = {453--552},
  year = {2016},
  doi = {10.1080/00018732.2016.1211393},
}

@article{barbier2019optimal,
  author = {Barbier, Jean and Krzakala, Florent and Macris, Nicolas and Miolane, L\'eo and Zdeborov\'a, Lenka},
  title = {Optimal Errors and Phase Transitions in High-Dimensional Generalized Linear Models},
  journal = {Proc. Natl. Acad. Sci. U.S.A.},
  volume = {116},
  number = {12},
  pages = {5451--5460},
  year = {2019},
  doi = {10.1073/pnas.1802705116},
}

@article{barbier2019adaptive,
  author = {Barbier, Jean and Macris, Nicolas},
  title = {The Adaptive Interpolation Method: A Simple Scheme to Prove Replica Formulas in {B}ayesian Inference},
  journal = {Probab. Theory Relat. Fields},
  volume = {174},
  pages = {1133--1185},
  year = {2019},
  doi = {10.1007/s00440-018-0879-0},
}

@article{donoho2009message,
  author = {Donoho, David L. and Maleki, Arian and Montanari, Andrea},
  title = {Message-Passing Algorithms for Compressed Sensing},
  journal = {Proc. Natl. Acad. Sci. U.S.A.},
  volume = {106},
  number = {45},
  pages = {18914--18919},
  year = {2009},
  doi = {10.1073/pnas.0909892106},
}

@article{bayati2011dynamics,
  author = {Bayati, Mohsen and Montanari, Andrea},
  title = {The Dynamics of Message Passing on Dense Graphs, with Applications to Compressed Sensing},
  journal = {IEEE Trans. Inf. Theory},
  volume = {57},
  number = {2},
  pages = {764--785},
  year = {2011},
  doi = {10.1109/TIT.2010.2094817},
}

@inproceedings{rangan2011generalized,
  author = {Rangan, Sundeep},
  title = {Generalized Approximate Message Passing for Estimation with Random Linear Mixing},
  booktitle = {Proc. IEEE Int. Symp. Inf. Theory (ISIT)},
  pages = {2168--2172},
  year = {2011},
  doi = {10.1109/ISIT.2011.6033942},
}

@article{krzakala2012statistical,
  author = {Krzakala, Florent and M\'ezard, Marc and Sausset, Fran\c{c}ois and Sun, Y. F. and Zdeborov\'a, Lenka},
  title = {Statistical-Physics-Based Reconstruction in Compressed Sensing},
  journal = {Phys. Rev. X},
  volume = {2},
  pages = {021005},
  year = {2012},
  doi = {10.1103/PhysRevX.2.021005},
}

@article{lesieur2017constrained,
  author = {Lesieur, Thibault and Krzakala, Florent and Zdeborov\'a, Lenka},
  title = {Constrained Low-Rank Matrix Estimation: Phase Transitions, Approximate Message Passing and Applications},
  journal = {J. Stat. Mech.: Theory Exp.},
  volume = {2017},
  pages = {073403},
  year = {2017},
  doi = {10.1088/1742-5468/aa7284},
}

@article{berthier2020state,
  author = {Berthier, Rapha\"el and Montanari, Andrea and Nguyen, Phan-Minh},
  title = {State Evolution for Approximate Message Passing with Non-Separable Functions},
  journal = {Inf. Inference},
  volume = {9},
  number = {1},
  pages = {33--79},
  year = {2020},
  doi = {10.1093/imaiai/iay021},
}

@article{gerbelot2023graph,
  author = {Gerbelot, C\'edric and Berthier, Rapha\"el},
  title = {Graph-Based Approximate Message Passing Iterations},
  journal = {Inf. Inference},
  volume = {12},
  number = {4},
  pages = {2562--2628},
  year = {2023},
  doi = {10.1093/imaiai/iaad020},
}

@article{erba2025bilinear,
  author = {Erba, Vittorio and Troiani, Emanuele and Biggio, Luca and Maillard, Antoine and Zdeborov\'a, Lenka},
  title = {Bilinear Sequence Regression: {A} Model for Learning from Long Sequences of High-Dimensional Tokens},
  journal = {Phys. Rev. X},
  volume = {15},
  pages = {021092},
  year = {2025},
  doi = {10.1103/l4p2-vrxt},
}

@article{schulke2016phase,
  author = {Sch\"ulke, Christophe and Schniter, Philip and Zdeborov\'a, Lenka},
  title = {Phase Diagram of Matrix Compressed Sensing},
  journal = {Phys. Rev. E},
  volume = {94},
  pages = {062136},
  year = {2016},
  doi = {10.1103/PhysRevE.94.062136},
}

@article{parker2014bilinear,
  author = {Parker, Jason T. and Schniter, Philip and Cevher, Volkan},
  title = {Bilinear Generalized Approximate Message Passing, {P}art {I}: Derivation},
  journal = {IEEE Trans. Signal Process.},
  volume = {62},
  number = {22},
  pages = {5839--5853},
  year = {2014},
  doi = {10.1109/TSP.2014.2357776},
}

@article{romanov2018near,
  author = {Romanov, Elad and Gavish, Matan},
  title = {Near-Optimal Matrix Recovery from Random Linear Measurements},
  journal = {Proc. Natl. Acad. Sci. U.S.A.},
  volume = {115},
  number = {28},
  pages = {7200--7205},
  year = {2018},
  doi = {10.1073/pnas.1720252115},
}

@inproceedings{troiani2022optimal,
  author = {Troiani, Emanuele and Erba, Vittorio and Krzakala, Florent and Maillard, Antoine and Zdeborov\'a, Lenka},
  title = {Optimal Denoising of Rotationally Invariant Rectangular Matrices},
  booktitle = {Proc. Math. Sci. Mach. Learn. (MSML)},
  series = {Proc. Mach. Learn. Res.},
  volume = {190},
  pages = {97--112},
  year = {2022},
  url = {https://proceedings.mlr.press/v190/troiani22a.html},
}

@article{maillard2022perturbative,
  author = {Maillard, Antoine and Krzakala, Florent and M\'ezard, Marc and Zdeborov\'a, Lenka},
  title = {Perturbative Construction of Mean-Field Equations in Extensive-Rank Matrix Factorization and Denoising},
  journal = {J. Stat. Mech.: Theory Exp.},
  volume = {2022},
  pages = {083301},
  year = {2022},
  doi = {10.1088/1742-5468/ac7e4c},
}

@article{recht2010guaranteed,
  author = {Recht, Benjamin and Fazel, Maryam and Parrilo, Pablo A.},
  title = {Guaranteed Minimum-Rank Solutions of Linear Matrix Equations via Nuclear Norm Minimization},
  journal = {SIAM Rev.},
  volume = {52},
  number = {3},
  pages = {471--501},
  year = {2010},
  doi = {10.1137/070697835},
}

@article{candes2011tight,
  author = {Cand\`es, Emmanuel J. and Plan, Yaniv},
  title = {Tight Oracle Inequalities for Low-Rank Matrix Recovery from a Minimal Number of Noisy Random Measurements},
  journal = {IEEE Trans. Inf. Theory},
  volume = {57},
  number = {4},
  pages = {2342--2359},
  year = {2011},
  doi = {10.1109/TIT.2011.2111771},
}

@inproceedings{vaswani2017attention,
  author = {Vaswani, Ashish and Shazeer, Noam and Parmar, Niki and Uszkoreit, Jakob and Jones, Llion and Gomez, Aidan N. and Kaiser, {\L}ukasz and Polosukhin, Illia},
  title = {Attention Is All You Need},
  booktitle = {Adv. Neural Inf. Process. Syst. (NeurIPS)},
  volume = {30},
  pages = {5998--6008},
  year = {2017},
  url = {https://proceedings.neurips.cc/paper_files/paper/2017/hash/3f5ee243547dee91fbd053c1c4a845aa-Abstract.html},
}

@inproceedings{tolstikhin2021mlp,
  author = {Tolstikhin, Ilya and Houlsby, Neil and Kolesnikov, Alexander and Beyer, Lucas and Zhai, Xiaohua and Unterthiner, Thomas and Yung, Jessica and Steiner, Andreas and Keysers, Daniel and Uszkoreit, Jakob and Lu\v{c}i\'c, Mario and Dosovitskiy, Alexey},
  title = {{MLP}-{M}ixer: An All-{MLP} Architecture for Vision},
  booktitle = {Adv. Neural Inf. Process. Syst. (NeurIPS)},
  volume = {34},
  pages = {24261--24272},
  year = {2021},
  url = {https://proceedings.neurips.cc/paper_files/paper/2021/hash/cba0a4ee5ccd02fda0fe3f9a3e7b89fe-Abstract.html},
}

@inproceedings{cui2024phase,
  author = {Cui, Hugo and Behrens, Freya and Krzakala, Florent and Zdeborov\'a, Lenka},
  title = {A Phase Transition between Positional and Semantic Learning in a Solvable Model of Dot-Product Attention},
  booktitle = {Adv. Neural Inf. Process. Syst. (NeurIPS)},
  volume = {37},
  pages = {36342--36389},
  year = {2024},
  doi = {10.52202/079017-1146},
}

@article{lu2025asymptotic,
  author = {Lu, Yue M. and Letey, Mary I. and Zavatone-Veth, Jacob A. and Maiti, Anindita and Pehlevan, Cengiz},
  title = {Asymptotic Theory of In-Context Learning by Linear Attention},
  journal = {Proc. Natl. Acad. Sci. U.S.A.},
  volume = {122},
  number = {28},
  pages = {e2502599122},
  year = {2025},
  doi = {10.1073/pnas.2502599122},
}

@article{tobin1958estimation,
  author = {Tobin, James},
  title = {Estimation of Relationships for Limited Dependent Variables},
  journal = {Econometrica},
  volume = {26},
  number = {1},
  pages = {24--36},
  year = {1958},
  doi = {10.2307/1907382},
}

@article{heckman1979sample,
  author = {Heckman, James J.},
  title = {Sample Selection Bias as a Specification Error},
  journal = {Econometrica},
  volume = {47},
  number = {1},
  pages = {153--161},
  year = {1979},
  doi = {10.2307/1912352},
}

@article{amemiya1984tobit,
  author = {Amemiya, Takeshi},
  title = {Tobit Models: {A} Survey},
  journal = {J. Econom.},
  volume = {24},
  number = {1--2},
  pages = {3--61},
  year = {1984},
  doi = {10.1016/0304-4076(84)90074-5},
}

@article{plackett1954reduction,
  author = {Plackett, R. L.},
  title = {A Reduction Formula for Normal Multivariate Integrals},
  journal = {Biometrika},
  volume = {41},
  number = {3--4},
  pages = {351--360},
  year = {1954},
  doi = {10.1093/biomet/41.3-4.351},
}

@article{stein1981estimation,
  author = {Stein, Charles M.},
  title = {Estimation of the Mean of a Multivariate Normal Distribution},
  journal = {Ann. Stat.},
  volume = {9},
  number = {6},
  pages = {1135--1151},
  year = {1981},
  doi = {10.1214/aos/1176345632},
}

@article{efron2011tweedie,
  author = {Efron, Bradley},
  title = {Tweedie's Formula and Selection Bias},
  journal = {J. Am. Stat. Assoc.},
  volume = {106},
  number = {496},
  pages = {1602--1614},
  year = {2011},
  doi = {10.1198/jasa.2011.tm11181},
}

@article{baik2005phase,
  author = {Baik, Jinho and Ben Arous, G\'erard and P\'ech\'e, Sandrine},
  title = {Phase Transition of the Largest Eigenvalue for Nonnull Complex Sample Covariance Matrices},
  journal = {Ann. Probab.},
  volume = {33},
  number = {5},
  pages = {1643--1697},
  year = {2005},
  doi = {10.1214/009117905000000233},
}

@article{benaych2012singular,
  author = {Benaych-Georges, Florent and Nadakuditi, Raj Rao},
  title = {The Singular Values and Vectors of Low Rank Perturbations of Large Rectangular Random Matrices},
  journal = {J. Multivar. Anal.},
  volume = {111},
  pages = {120--135},
  year = {2012},
  doi = {10.1016/j.jmva.2012.04.019},
}

@article{mondelli2019fundamental,
  author = {Mondelli, Marco and Montanari, Andrea},
  title = {Fundamental Limits of Weak Recovery with Applications to Phase Retrieval},
  journal = {Found. Comput. Math.},
  volume = {19},
  pages = {703--773},
  year = {2019},
  doi = {10.1007/s10208-018-9395-y},
}

@article{lu2020phase,
  author = {Lu, Yue M. and Li, Gen},
  title = {Phase Transitions of Spectral Initialization for High-Dimensional Non-Convex Estimation},
  journal = {Inf. Inference},
  volume = {9},
  number = {3},
  pages = {507--541},
  year = {2020},
  doi = {10.1093/imaiai/iaz020},
}

@article{chi2019nonconvex,
  author = {Chi, Yuejie and Lu, Yue M. and Chen, Yuxin},
  title = {Nonconvex Optimization Meets Low-Rank Matrix Factorization: An Overview},
  journal = {IEEE Trans. Signal Process.},
  volume = {67},
  number = {20},
  pages = {5239--5269},
  year = {2019},
  doi = {10.1109/TSP.2019.2937282},
}

@inproceedings{bhojanapalli2016global,
  author = {Bhojanapalli, Srinadh and Neyshabur, Behnam and Srebro, Nathan},
  title = {Global Optimality of Local Search for Low Rank Matrix Recovery},
  booktitle = {Adv. Neural Inf. Process. Syst. (NeurIPS)},
  volume = {29},
  pages = {3880--3888},
  year = {2016},
  url = {https://proceedings.neurips.cc/paper_files/paper/2016/hash/b139e104214a08ae3f2ebcce149cdf6e-Abstract.html},
}

@article{sarao2020marvels,
  author = {Sarao Mannelli, Stefano and Biroli, Giulio and Cammarota, Chiara and Krzakala, Florent and Urbani, Pierfrancesco and Zdeborov\'a, Lenka},
  title = {Marvels and Pitfalls of the {L}angevin Algorithm in Noisy High-Dimensional Inference},
  journal = {Phys. Rev. X},
  volume = {10},
  pages = {011057},
  year = {2020},
  doi = {10.1103/PhysRevX.10.011057},
}

@article{mignacco2021dynamical,
  author = {Mignacco, Francesca and Krzakala, Florent and Urbani, Pierfrancesco and Zdeborov\'a, Lenka},
  title = {Dynamical Mean-Field Theory for Stochastic Gradient Descent in {G}aussian Mixture Classification},
  journal = {J. Stat. Mech.: Theory Exp.},
  volume = {2021},
  pages = {124008},
  year = {2021},
  doi = {10.1088/1742-5468/ac3a80},
}

@article{levenberg1944method,
  author = {Levenberg, Kenneth},
  title = {A Method for the Solution of Certain Non-Linear Problems in Least Squares},
  journal = {Q. Appl. Math.},
  volume = {2},
  number = {2},
  pages = {164--168},
  year = {1944},
  doi = {10.1090/qam/10666},
}

@article{marquardt1963algorithm,
  author = {Marquardt, Donald W.},
  title = {An Algorithm for Least-Squares Estimation of Nonlinear Parameters},
  journal = {J. Soc. Ind. Appl. Math.},
  volume = {11},
  number = {2},
  pages = {431--441},
  year = {1963},
  doi = {10.1137/0111030},
}

@article{wilson1927probable,
  author = {Wilson, Edwin B.},
  title = {Probable Inference, the Law of Succession, and Statistical Inference},
  journal = {J. Am. Stat. Assoc.},
  volume = {22},
  number = {158},
  pages = {209--212},
  year = {1927},
  doi = {10.1080/01621459.1927.10502953},
}

@article{efron1979bootstrap,
  author = {Efron, Bradley},
  title = {Bootstrap Methods: Another Look at the Jackknife},
  journal = {Ann. Stat.},
  volume = {7},
  number = {1},
  pages = {1--26},
  year = {1979},
  doi = {10.1214/aos/1176344552},
}

@article{candes2013unbiased,
  author = {Cand\`es, Emmanuel J. and Sing-Long, Carlos A. and Trzasko, Joshua D.},
  title = {Unbiased Risk Estimates for Singular Value Thresholding and Spectral Estimators},
  journal = {IEEE Trans. Signal Process.},
  volume = {61},
  number = {19},
  pages = {4643--4657},
  year = {2013},
  doi = {10.1109/TSP.2013.2270464},
}

\clearpage
\appendix
\addtocontents{toc}{\protect\setcounter{tocdepth}{2}}
\begin{center}
    \large\bfseries
    Appendix for \\
    \lq\lq Tracing Hallucination in High-Dimensional Long-Sequence Models via Statistical Physics\rq\rq
\end{center}

\numberwithin{figure}{section}
\numberwithin{table}{section}
\numberwithin{equation}{section}
\renewcommand{\theHfigure}{appx.\thesection.\arabic{figure}}
\renewcommand{\theHtable}{appx.\thesection.\arabic{table}}
\renewcommand{\theHequation}{appx.\thesection.\arabic{equation}}

\tableofcontents

\section{Complete Mathematical Derivations}

\subsection{Full Replica Derivation of Evidence-Censored Low-Width BSR}
\label{app:replica}

In this section, we derive the replica-symmetric (RS) free entropy~\eqref{eq:rs_free_entropy} and the coupled state-evolution equations~\eqref{eq:state_equations}--\eqref{eq:gA_gB} from first principles, adapting the unified bilinear sequence regression (BSR) replica formalism of \citet{erba2025bilinear} and \citet{schulke2016phase} to the evidence-censoring channel~\eqref{eq:pout_measure}.

\paragraph{Posterior, regularization, and replica trick.}
Given the training set $\mathcal{D}_{n}=\left\{\left(X^{\mu},y^{\mu}\right)\right\}_{\mu=1}^{n}$ generated by a ground-truth matrix $S_{0}=S_{*}\sim P_{0}\left(S\right)$ through the channel $P_{\mathrm{out}}\left(y\mid h\right)$, Bayes' theorem yields the posterior~\eqref{eq:posterior} with partition function (marginal evidence)
\begin{align}
    \mathcal{Z}\left(\mathcal{D}_{n}\right)=\int dS\,P_{0}\left(S\right)\prod_{\mu=1}^{n}P_{\mathrm{out}}\left(y^{\mu}\middle|\frac{1}{\sqrt{dL}}\,\mathrm{Tr}\left(SX^{\mu}\right)\right).
    \label{eq:s1_Z}
\end{align}
To keep positive-integer replica moments finite and avoid measure-theoretic singularities from the noiseless delta likelihood at $q\to 1$, all intermediate replica steps are understood with a vanishing Gaussian observation jitter $\sigma_{0}>0$ on the answered branch (replacing $\delta\left(y-h\right)$ by $\mathcal{N}\left(y;h,\sigma_{0}^{2}\right)$) and a spherical cutoff $\left\|U_{a}\right\|_{F}^{2}\le M d$, $\left\|V_{a}\right\|_{F}^{2}\le M L$ on the factor norms, taking the thermodynamic limit $d,L\to\infty$ first, then $M\to\infty$, and finally $\sigma_{0}\to 0^{+}$ after evaluating the saddle-point equations. In the low-width scaling $r=O\left(1\right)$ with $d,L,n\to\infty$, $\ab=n/\left[r\left(d+L\right)\right]=O\left(1\right)$, and $\beta=\max\left(d,L\right)/\min\left(d,L\right)\ge 1$ (without loss of generality we take $L=\beta d$ below; all final formulas are symmetric under $d\leftrightarrow L$), the quenched free entropy per scalar parameter is
\begin{align}
    \Phi_{\mathrm{free}}\equiv\lim_{d,L\to\infty}\frac{1}{r\left(d+L\right)}\,\mathbb{E}_{\mathcal{D}_{n}}\left[\ln\mathcal{Z}\left(\mathcal{D}_{n}\right)\right]=\lim_{d,L\to\infty}\lim_{u\to 0}\frac{1}{r\left(d+L\right)}\,\frac{\partial}{\partial u}\ln\mathbb{E}_{\mathcal{D}_{n}}\left[\mathcal{Z}\left(\mathcal{D}_{n}\right)^{u}\right].
    \label{eq:s1_replica_trick}
\end{align}
For integer $u\in\mathbb{N}$, writing the expectation over $\mathcal{D}_{n}=\left(X,y\right)$ explicitly by integrating over the teacher $S_{0}\sim P_{0}$ and labels $y^{\mu}\sim P_{\mathrm{out}}\left(\cdot\mid h^{\mu}_{0}\right)$ introduces $u+1$ symmetric replicas $\left\{S_{a}\right\}_{a=0}^{u}$ (where $a=0$ labels the teacher and $a=1,\dots,u$ label student replicas):
\begin{align}
    \mathbb{E}_{\mathcal{D}_{n}}\left[\mathcal{Z}\left(\mathcal{D}_{n}\right)^{u}\right]
    &=\mathbb{E}_{X}\left[\int\left(\prod_{a=0}^{u}dS_{a}\,P_{0}\left(S_{a}\right)\right)\prod_{\mu=1}^{n}\int dy^{\mu}\prod_{a=0}^{u}P_{\mathrm{out}}\left(y^{\mu}\middle|\frac{1}{\sqrt{dL}}\,\mathrm{Tr}\left(S_{a}X^{\mu}\right)\right)\right].
    \label{eq:s1_Zu_start}
\end{align}

\paragraph{Fourier representation and exact Gaussian disorder average.}
Introducing the pre-activations $h^{\mu}_{a}=\frac{1}{\sqrt{dL}}\,\mathrm{Tr}\left(S_{a}X^{\mu}\right)$ via Dirac delta functions $\delta\left(h^{\mu}_{a}-\frac{1}{\sqrt{dL}}\,\mathrm{Tr}\left(S_{a}X^{\mu}\right)\right)=\int\frac{d\hat{h}^{\mu}_{a}}{2\pi}\exp\left[\mathrm{i}\hat{h}^{\mu}_{a}\left(h^{\mu}_{a}-\frac{1}{\sqrt{dL}}\,\mathrm{Tr}\left(S_{a}X^{\mu}\right)\right)\right]$ and defining the channel Fourier transform
\begin{align}
    \hat{P}_{\mathrm{out}}\left(y,\hat{h}\right)\equiv\int\frac{dh}{2\pi}\,P_{\mathrm{out}}\left(y\mid h\right)e^{\mathrm{i}\hat{h}h},
    \label{eq:s1_Phat}
\end{align}
which obeys the exact normalization identity
\begin{align}
    \int dy\,\hat{P}_{\mathrm{out}}\left(y,\hat{h}\right)=\int\frac{dh}{2\pi}\,e^{\mathrm{i}\hat{h}h}\left[\int dy\,P_{\mathrm{out}}\left(y\mid h\right)\right]=\int\frac{dh}{2\pi}\,e^{\mathrm{i}\hat{h}h}=\delta\left(\hat{h}\right),
    \label{eq:s1_Phat_norm}
\end{align}
we factorize the sample average over $X^{\mu}\stackrel{\mathrm{i.i.d.}}{\sim}\mathcal{N}\left(0,1\right)^{L\times d}$. For each $\mu$,
\begin{align}
    \mathbb{E}_{X^{\mu}}\left[\exp\left(-\frac{\mathrm{i}}{\sqrt{dL}}\sum_{a=0}^{u}\hat{h}^{\mu}_{a}\,\mathrm{Tr}\left(S_{a}X^{\mu}\right)\right)\right]
    &=\prod_{i=1}^{d}\prod_{j=1}^{L}\mathbb{E}_{X^{\mu}_{ji}}\left[\exp\left(-\frac{\mathrm{i}}{\sqrt{dL}}X^{\mu}_{ji}\sum_{a=0}^{u}\hat{h}^{\mu}_{a}S_{a,ij}\right)\right]\nonumber\\
    &=\exp\left[-\frac{1}{2dL}\sum_{a,b=0}^{u}\hat{h}^{\mu}_{a}\hat{h}^{\mu}_{b}\sum_{i=1}^{d}\sum_{j=1}^{L}S_{a,ij}S_{b,ij}\right]\nonumber\\
    &=\exp\left[-\frac{1}{2}\sum_{a,b=0}^{u}\hat{h}^{\mu}_{a}\hat{h}^{\mu}_{b}\,Q\left(S_{a},S_{b}\right)\right],
    \label{eq:s1_disorder_avg}
\end{align}
where we introduced the normalized matrix overlap $Q\left(S_{a},S_{b}\right)\equiv\frac{1}{dL}\,\mathrm{Tr}\left(S_{a}^{\top}S_{b}\right)$. Enforcing the overlap matrix $Q_{ab}=Q\left(S_{a},S_{b}\right)$ for all $0\le a\le b\le u$ via Fourier-conjugate Lagrange multipliers $\hat{Q}_{ab}$ scaled by $r\left(d+L\right)$, the replicated partition function factorizes completely over the $n$ samples:
\begin{align}
    \mathbb{E}_{\mathcal{D}_{n}}\left[\mathcal{Z}\left(\mathcal{D}_{n}\right)^{u}\right]
    &=\int\left(\prod_{a\le b}\frac{dQ_{ab}\,d\hat{Q}_{ab}}{2\pi}\right)\exp\left[\mathrm{i}r\left(d+L\right)\sum_{a\le b}Q_{ab}\hat{Q}_{ab}\right]\nonumber\\
    &\quad\times\left[\int dy\left(\prod_{a=0}^{u}d\hat{h}_{a}\,\hat{P}_{\mathrm{out}}\left(y,\hat{h}_{a}\right)\right)\exp\left(-\frac{1}{2}\sum_{a,b=0}^{u}\hat{h}_{a}\hat{h}_{b}Q_{ab}\right)\right]^{n}\nonumber\\
    &\quad\times\int\left(\prod_{a=0}^{u}dS_{a}\,P_{0}\left(S_{a}\right)\right)\exp\left[-\mathrm{i}\,\frac{r\left(d+L\right)}{dL}\sum_{a\le b}\hat{Q}_{ab}\,\mathrm{Tr}\left(S_{a}^{\top}S_{b}\right)\right].
    \label{eq:s1_factorized}
\end{align}

\paragraph{Replica-symmetric ansatz and Hubbard--Stratonovich decoupling.}
Under the Bayes-optimal (Nishimori) symmetry among all $u+1$ replicas~\cite{zdeborova2016statistical}, the overlap matrices take the RS form
\begin{align}
    Q_{aa}=Q,\quad Q_{ab}=q\;\left(a\neq b\right),\quad \mathrm{i}\hat{Q}_{aa}=\hat{Q},\quad \mathrm{i}\hat{Q}_{ab}=-\hat{q}\;\left(a\neq b\right).
    \label{eq:s1_rs_ansatz}
\end{align}
Substituting Eq.~\eqref{eq:s1_rs_ansatz} into the three factors of Eq.~\eqref{eq:s1_factorized} yields:
\begin{enumerate}\setlength{\itemsep}{2pt}\setlength{\parskip}{0pt}
    \item \emph{Algebraic interaction term:}
    \begin{align}
        \mathrm{i}\sum_{a\le b}Q_{ab}\hat{Q}_{ab}=\left(u+1\right)Q\hat{Q}-\frac{u\left(u+1\right)}{2}\,q\hat{q}=Q\hat{Q}+u\left(Q\hat{Q}-\frac{1}{2}q\hat{q}\right)+O\left(u^{2}\right).
        \label{eq:s1_alg}
    \end{align}
    \item \emph{Channel factor:} Rewriting $\sum_{a,b}\hat{h}_{a}\hat{h}_{b}Q_{ab}=\left(Q-q\right)\sum_{a}\hat{h}_{a}^{2}+q\left(\sum_{a}\hat{h}_{a}\right)^{2}$ and decoupling the squared sum with a scalar Hubbard--Stratonovich Gaussian $z\sim\mathcal{N}\left(0,1\right)$ via $\exp\left[-\frac{q}{2}\left(\sum_{a}\hat{h}_{a}\right)^{2}\right]=\int Dz\,\exp\left(\mathrm{i}\sqrt{q}\,z\sum_{a}\hat{h}_{a}\right)$, we obtain
    \begin{align}
        &\int dy\left(\prod_{a=0}^{u}d\hat{h}_{a}\,\hat{P}_{\mathrm{out}}\left(y,\hat{h}_{a}\right)\right)\exp\left(-\frac{1}{2}\sum_{a,b=0}^{u}\hat{h}_{a}\hat{h}_{b}Q_{ab}\right)\nonumber\\
        &\quad=\int Dz\int dy\,\left[I_{\mathrm{out}}\left(z,y;q,Q\right)\right]^{u+1},
        \label{eq:s1_chan_dec}
    \end{align}
    where substituting Eq.~\eqref{eq:s1_Phat} and integrating out $\hat{h}$ gives
    \begin{align}
        I_{\mathrm{out}}\left(z,y;q,Q\right)
        &=\int d\hat{h}\,\hat{P}_{\mathrm{out}}\left(y,\hat{h}\right)\exp\left(-\frac{Q-q}{2}\hat{h}^{2}+\mathrm{i}\sqrt{q}\,z\hat{h}\right)\nonumber\\
        &=\int\frac{dh}{\sqrt{2\pi\left(Q-q\right)}}\,P_{\mathrm{out}}\left(y\mid h\right)\exp\left[-\frac{\left(h-\sqrt{q}\,z\right)^{2}}{2\left(Q-q\right)}\right]\nonumber\\
        &=\int Dh\,P_{\mathrm{out}}\left(y\middle|\sqrt{q}\,z+\sqrt{Q-q}\,h\right).
        \label{eq:s1_Iout_deriv}
    \end{align}
    \item \emph{Prior factor:} Writing $-\mathrm{i}\sum_{a\le b}\hat{Q}_{ab}\,\mathrm{Tr}\left(S_{a}^{\top}S_{b}\right)=-\left(\hat{Q}+\frac{\hat{q}}{2}\right)\sum_{a}\mathrm{Tr}\left(S_{a}^{\top}S_{a}\right)+\frac{\hat{q}}{2}\,\mathrm{Tr}\left[\left(\sum_{a}S_{a}\right)^{\top}\left(\sum_{b}S_{b}\right)\right]$ and decoupling the quadratic matrix trace with a standard Gaussian matrix $Y\in\mathbb{R}^{d\times L}$ ($Y_{ij}\stackrel{\mathrm{i.i.d.}}{\sim}\mathcal{N}\left(0,1\right)$, measure $DY$) yields
    \begin{align}
        &\int\left(\prod_{a=0}^{u}dS_{a}\,P_{0}\left(S_{a}\right)\right)\exp\left[-\mathrm{i}\,\frac{r\left(d+L\right)}{dL}\sum_{a\le b}\hat{Q}_{ab}\,\mathrm{Tr}\left(S_{a}^{\top}S_{b}\right)\right]\nonumber\\
        &\quad=\int DY\,\left[I_{0}\left(Y;\hat{q},\hat{Q}\right)\right]^{u+1},
        \label{eq:s1_prior_dec}
    \end{align}
    where
    \begin{align}
        I_{0}\left(Y;\hat{q},\hat{Q}\right)&=\int dS\,P_{0}\left(S\right)\exp\left[-\frac{r\left(d+L\right)}{dL}\left(\hat{Q}+\frac{\hat{q}}{2}\right)\mathrm{Tr}\left(S^{\top}S\right)\right.\nonumber\\
        &\quad\left.+\sqrt{\frac{r\left(d+L\right)}{dL}\,\hat{q}}\,\mathrm{Tr}\left(Y^{\top}S\right)\right].
        \label{eq:s1_I0_def}
    \end{align}
\end{enumerate}

\paragraph{Zero-replica normalization and the RS free entropy.}
At $u=0$, the exact identity $\mathbb{E}\left[\mathcal{Z}^{0}\right]=1$ requires extremizing the $O\left(u^{0}\right)$ exponent $r\left(d+L\right)Q\hat{Q}+n\ln\int Dz\,dy\,I_{\mathrm{out}}+\ln\int DY\,I_{0}$. By Eq.~\eqref{eq:s1_Phat_norm}, $\int Dz\,dy\,I_{\mathrm{out}}\left(z,y;q,Q\right)=1$ identically, while integrating $Y$ in Eq.~\eqref{eq:s1_I0_def} completes the square and gives $\int DY\,I_{0}=\int dS\,P_{0}\left(S\right)\exp\left[-\frac{r\left(d+L\right)}{dL}\hat{Q}\,\mathrm{Tr}\left(S^{\top}S\right)\right]$. Stationarity with respect to $Q$ and $\hat{Q}$ immediately fixes
\begin{align}
    \hat{Q}=0,\quad Q=\frac{1}{dL}\int dS\,P_{0}\left(S\right)\mathrm{Tr}\left(S^{\top}S\right)=Q_{*}=1,
    \label{eq:s1_Q_fix}
\end{align}
so $\int DY\,I_{0}=1$ at the saddle point. Expanding $\left[I_{\mathrm{out}}\right]^{u+1}=I_{\mathrm{out}}\left(1+u\ln I_{\mathrm{out}}+O\left(u^{2}\right)\right)$ and $\left[I_{0}\right]^{u+1}=I_{0}\left(1+u\ln I_{0}+O\left(u^{2}\right)\right)$ to first order in $u\to 0$ and applying saddle-point integration over $\left(q,\hat{q}\right)$ on the scale $r\left(d+L\right)$ recovers Eq.~\eqref{eq:rs_free_entropy}:
\begin{align}
    \Phi_{\mathrm{free}}=\operatorname*{extr}_{q,\hat{q}}\left\{-\frac{1}{2}q\hat{q}+\Psi_{\mathrm{prior}}\left(\hat{q};\beta\right)+\ab\,\Psi_{\mathrm{out}}\left(q;\kappa\right)\right\},
    \label{eq:s1_free_final}
\end{align}
where
\begin{align}
    \Psi_{\mathrm{prior}}\left(\hat{q};\beta\right)\equiv\lim_{d,L\to\infty}\frac{1}{r\left(d+L\right)}\int DY\,I_{0}\left(Y;\hat{q},0\right)\ln I_{0}\left(Y;\hat{q},0\right).
    \label{eq:s1_psi_prior_def}
\end{align}
Notice that $I_{0}\left(Y;\hat{q},0\right)$ is precisely the partition function of an effective Gaussian matrix-denoising problem $Y=\sqrt{\frac{r\left(d+L\right)\hat{q}}{dL}}\,S_{0}+W$ with standard Gaussian noise $W\in\mathbb{R}^{d\times L}$, whose MMSE is $1-2\partial_{\hat{q}}\Psi_{\mathrm{prior}}\left(\hat{q};\beta\right)$.

\paragraph{Low-width nested replica evaluation of $\Psi_{\mathrm{prior}}\left(\hat{q};\beta\right)$.}
To evaluate Eq.~\eqref{eq:s1_psi_prior_def} explicitly for the rank-$r$ Gaussian prior $S=UV/\sqrt{r}$ ($U\in\mathbb{R}^{d\times r}$, $V\in\mathbb{R}^{r\times L}$ i.i.d.\ $\mathcal{N}\left(0,1\right)$, regularized by the spherical cutoff $M$ above) at fixed $r=O\left(1\right)$ and $L=\beta d$, we apply a second replica trick to $\ln I_{0}\left(Y;\hat{q},0\right)$ with auxiliary replica number $s\to 0$, computing $I_{s}\equiv\int DY\,\left[I_{0}\left(Y;\hat{q},0\right)\right]^{s+1}$. Integrating out the Gaussian matrix $Y$ produces
\begin{align}
    I_{s}=\int\left(\prod_{a=0}^{s}dU_{a}\,dV_{a}\,P_{U}\left(U_{a}\right)P_{V}\left(V_{a}\right)\right)\exp\left[\frac{r\left(1+\beta\right)\hat{q}}{2\beta d}\sum_{a\neq b}\mathrm{Tr}\left(S_{a}^{\top}S_{b}\right)\right],
    \label{eq:s1_Is_start}
\end{align}
where $\frac{r\left(d+L\right)}{dL}=\frac{r\left(1+\beta\right)}{\beta d}$ and the diagonal terms $a=b$ cancel identically between the $-\frac{r\left(d+L\right)\hat{q}}{2dL}\mathrm{Tr}\left(S_{a}^{\top}S_{a}\right)$ exponent in Eq.~\eqref{eq:s1_I0_def} and the Gaussian variance of $Y$. Using $\mathrm{Tr}\left(S_{a}^{\top}S_{b}\right)=\frac{1}{r}\sum_{k,\ell=1}^{r}\left(\sum_{i=1}^{d}U_{a,ik}U_{b,i\ell}\right)\left(\sum_{j=1}^{L}V_{a,kj}V_{b,\ell j}\right)$ cancels the explicit factor of $r$ in the exponent and lets us introduce the intensive $r\times r$ factor overlaps for $0\le a<b\le s$:
\begin{align}
    \left(g_{\mathrm{A}}\right)_{ab,k\ell}=\frac{1}{d}\sum_{i=1}^{d}U_{a,ik}U_{b,i\ell},\quad
    \left(g_{\mathrm{B}}\right)_{ab,k\ell}=\frac{1}{L}\sum_{j=1}^{L}V_{a,kj}V_{b,\ell j},
    \label{eq:s1_gA_gB_overlaps}
\end{align}
together with conjugate matrices $\hat{g}_{\mathrm{A}}$ and $\hat{g}_{\mathrm{B}}$. Under the RS ansatz $\left(g_{\mathrm{A}}\right)_{ab,k\ell}=g_{\mathrm{A},k\ell}$, $\left(g_{\mathrm{B}}\right)_{ab,k\ell}=g_{\mathrm{B},k\ell}$ and their conjugates, decoupling the $s+1$ replicas across each row $u_{i}\in\mathbb{R}^{r}$ of $U$ and column $v_{j}\in\mathbb{R}^{r}$ of $V$ via $r$-dimensional Gaussian fields $z_{\mathrm{A}}\sim\mathcal{N}\left(0,\hat{g}_{\mathrm{A}}\right)$ and $z_{\mathrm{B}}\sim\mathcal{N}\left(0,\hat{g}_{\mathrm{B}}\right)$ and letting $s\to 0$ (then $M\to\infty$) gives~\cite{erba2025bilinear}
\begin{align}
    \Psi_{\mathrm{prior}}\left(\hat{q};\beta\right)&=\frac{1}{r\left(1+\beta\right)}\operatorname*{extr}_{g_{\mathrm{A}},g_{\mathrm{B}},\hat{g}_{\mathrm{A}},\hat{g}_{\mathrm{B}}}\left\{\frac{\left(1+\beta\right)\hat{q}}{2}\,\mathrm{Tr}\left(g_{\mathrm{A}}^{\top}g_{\mathrm{B}}\right)-\frac{1}{2}\,\mathrm{Tr}\left(g_{\mathrm{A}}^{\top}\hat{g}_{\mathrm{A}}\right)-\frac{\beta}{2}\,\mathrm{Tr}\left(g_{\mathrm{B}}^{\top}\hat{g}_{\mathrm{B}}\right)\right.\nonumber\\
    &\quad\left.+\Phi_{\mathrm{G}}\left(\hat{g}_{\mathrm{A}}\right)+\beta\,\Phi_{\mathrm{G}}\left(\hat{g}_{\mathrm{B}}\right)\right\},
    \label{eq:s1_psi_prior_var}
\end{align}
where $\Phi_{\mathrm{G}}\left(\hat{g}\right)$ is the free entropy of $r$-dimensional standard Gaussian vector denoising with precision matrix $\hat{g}\succeq 0$:
\begin{align}
    \Phi_{\mathrm{G}}\left(\hat{g}\right)
    &=\int dz\,\mathcal{N}\left(z;0,\hat{g}\right)\left[\int da\,\mathcal{N}\left(a;0,I_{r}\right)e^{-\frac{1}{2}a^{\top}\hat{g}a+z^{\top}a}\right]\nonumber\\
    &\quad\times\ln\left[\int da\,\mathcal{N}\left(a;0,I_{r}\right)e^{-\frac{1}{2}a^{\top}\hat{g}a+z^{\top}a}\right].
    \label{eq:s1_PhiG_def}
\end{align}
For the i.i.d.\ standard Gaussian prior $a\sim\mathcal{N}\left(0,I_{r}\right)$, the inner integral is exact:
\begin{align}
    \int da\,\mathcal{N}\left(a;0,I_{r}\right)e^{-\frac{1}{2}a^{\top}\hat{g}a+z^{\top}a}=\det\left(I_{r}+\hat{g}\right)^{-1/2}\exp\left[\frac{1}{2}z^{\top}\left(I_{r}+\hat{g}\right)^{-1}z\right].
    \label{eq:s1_inner_gauss}
\end{align}
Multiplying Eq.~\eqref{eq:s1_inner_gauss} by $\mathcal{N}\left(z;0,\hat{g}\right)$ shifts the covariance of $z$ from $\hat{g}$ to $\left(\hat{g}^{-1}-\left(I_{r}+\hat{g}\right)^{-1}\right)^{-1}=\hat{g}\left(I_{r}+\hat{g}\right)$, so $\mathbb{E}\left[z^{\top}\left(I_{r}+\hat{g}\right)^{-1}z\right]=\mathrm{Tr}\left(\hat{g}\right)$, yielding the exact closed form
\begin{align}
    \Phi_{\mathrm{G}}\left(\hat{g}\right)=\frac{1}{2}\,\mathrm{Tr}\left(\hat{g}\right)-\frac{1}{2}\ln\det\left(I_{r}+\hat{g}\right).
    \label{eq:s1_PhiG_closed}
\end{align}
By rotational symmetry of the factorized Gaussian prior, the extremizers are isotropic: $g_{\mathrm{A}}=g_{\mathrm{A}}I_{r}$, $g_{\mathrm{B}}=g_{\mathrm{B}}I_{r}$, $\hat{g}_{\mathrm{A}}=\hat{g}_{\mathrm{A}}I_{r}$, $\hat{g}_{\mathrm{B}}=\hat{g}_{\mathrm{B}}I_{r}$~\cite{schulke2016phase,erba2025bilinear}. Differentiating Eq.~\eqref{eq:s1_psi_prior_var} with respect to $\left(g_{\mathrm{A}},g_{\mathrm{B}},\hat{g}_{\mathrm{A}},\hat{g}_{\mathrm{B}}\right)$ yields the four coupled scalar equations
\begin{align}
    \hat{g}_{\mathrm{A}}=\left(1+\beta\right)\hat{q}\,g_{\mathrm{B}},\quad
    \hat{g}_{\mathrm{B}}=\frac{1+\beta}{\beta}\,\hat{q}\,g_{\mathrm{A}},\quad
    g_{\mathrm{A}}=\frac{\hat{g}_{\mathrm{A}}}{1+\hat{g}_{\mathrm{A}}},\quad
    g_{\mathrm{B}}=\frac{\hat{g}_{\mathrm{B}}}{1+\hat{g}_{\mathrm{B}}}.
    \label{eq:s1_factor_se}
\end{align}
Eliminating $\hat{g}_{\mathrm{A}},\hat{g}_{\mathrm{B}}$ from Eq.~\eqref{eq:s1_factor_se} gives the non-trivial positive solution for $\hat{q}>\sqrt{\beta}/\left(1+\beta\right)$:
\begin{align}
    g_{\mathrm{A}}\left(\hat{q}\right)=\frac{\left(\beta+1\right)^{2}\hat{q}^{2}-\beta}{\left(\beta+1\right)\hat{q}\left[\left(\beta+1\right)\hat{q}+1\right]},\quad
    g_{\mathrm{B}}\left(\hat{q}\right)=\frac{\left(\beta+1\right)^{2}\hat{q}^{2}-\beta}{\left(\beta+1\right)\hat{q}\left[\left(\beta+1\right)\hat{q}+\beta\right]},
    \label{eq:s1_gAgB_sol}
\end{align}
with $g_{\mathrm{A}}=g_{\mathrm{B}}=0$ for $\hat{q}\le\sqrt{\beta}/\left(1+\beta\right)$. Finally, by the envelope theorem, differentiating Eq.~\eqref{eq:s1_psi_prior_var} with respect to $\hat{q}$ yields the matrix overlap
\begin{align}
    q=2\partial_{\hat{q}}\Psi_{\mathrm{prior}}\left(\hat{q};\beta\right)=\frac{1}{r}\,\mathrm{Tr}\left(g_{\mathrm{A}}^{\top}g_{\mathrm{B}}\right)=g_{\mathrm{A}}\left(\hat{q}\right)g_{\mathrm{B}}\left(\hat{q}\right),
    \label{eq:s1_q_envelope}
\end{align}
establishing Eqs.~\eqref{eq:state_equations}--\eqref{eq:gA_gB}. In particular, at $\beta=1$, $g_{\mathrm{A}}\left(\hat{q}\right)=g_{\mathrm{B}}\left(\hat{q}\right)=\max\left(0,\,1-\frac{1}{2\hat{q}}\right)$, so $q\left(\hat{q}\right)=\left(1-\frac{1}{2\hat{q}}\right)^{2}$ for $\hat{q}>1/2$, its exact inverse is $\hat{q}\left(q\right)=\frac{1}{2\left(1-\sqrt{q}\right)}$, and integrating $2\partial_{\hat{q}}\Psi_{\mathrm{prior}}=q\left(\hat{q}\right)$ from $\hat{q}=1/2$ yields the closed-form prior potential
\begin{align}
    \Psi_{\mathrm{prior}}\left(\hat{q};1\right)=\frac{1}{2}\int_{1/2}^{\hat{q}}\left(1-\frac{1}{2u}\right)^{2}du=\frac{1}{2}\left(\hat{q}-\ln\hat{q}-\frac{1}{4\hat{q}}-\ln 2\right)\,\mathbb{I}\left(\hat{q}>\frac{1}{2}\right).
    \label{eq:s1_psi_prior_beta1}
\end{align}
For general $\beta\ge 1$, expanding Eq.~\eqref{eq:s1_gAgB_sol} as $\hat{q}\to\infty$ gives
\begin{align}
    g_{\mathrm{A}}\left(\hat{q}\right)g_{\mathrm{B}}\left(\hat{q}\right)
    &=\left[1-\frac{1}{\left(\beta+1\right)\hat{q}}+\frac{1-\beta}{\left(\beta+1\right)^{2}\hat{q}^{2}}+O\left(\hat{q}^{-3}\right)\right]\nonumber\\
    &\quad\times\left[1-\frac{\beta}{\left(\beta+1\right)\hat{q}}+\frac{\beta^{2}-\beta}{\left(\beta+1\right)^{2}\hat{q}^{2}}+O\left(\hat{q}^{-3}\right)\right]\nonumber\\
    &=1-\frac{1}{\hat{q}}+\frac{\beta^{2}-\beta+1}{\left(\beta+1\right)^{2}\hat{q}^{2}}+O\left(\hat{q}^{-3}\right),
    \label{eq:s1_large_qhat}
\end{align}
whose leading $1/\hat{q}$ coefficient equals unity for \emph{every} aspect ratio $\beta\ge 1$ (reducing at $\beta=1$ to the exact identity $1-\hat{q}^{-1}+\frac{1}{4}\hat{q}^{-2}$).

\subsection{Evidence-Censored Channel Potential and Proof of Proposition~\ref{prop:gout}}
\label{app:channel}

Substituting the mixed censoring measure $P_{\mathrm{out}}\left(y\mid h\right)=\delta\left(y-h\right)\mathbb{I}\left(\left|h\right|>\kappa\right)+\delta_{\Rref}\left(y\right)\mathbb{I}\left(\left|h\right|\le\kappa\right)$ into Eq.~\eqref{eq:s1_Iout_deriv} (with $Q=1$) separates $I_{\mathrm{out}}\left(z,y;q\right)$ into two disjoint components:
\begin{align}
    I_{\mathrm{out}}\left(z,y;q\right)&=\frac{1}{\sqrt{1-q}}\,\phi\left(\frac{y-\sqrt{q}\,z}{\sqrt{1-q}}\right), && \left|y\right|>\kappa,\nonumber\\
    I_{\mathrm{out}}\left(z,\Rref;q\right)&=\int_{-\kappa}^{\kappa}\frac{dh}{\sqrt{1-q}}\,\phi\left(\frac{h-\sqrt{q}\,z}{\sqrt{1-q}}\right)\nonumber\\
    &=\Phi\left(\frac{\kappa-\sqrt{q}\,z}{\sqrt{1-q}}\right)-\Phi\left(\frac{-\kappa-\sqrt{q}\,z}{\sqrt{1-q}}\right)\equiv M_{q}\left(z\right).
    \label{eq:s2_Iout_split}
\end{align}

\paragraph{Closed-form channel potential $\Psi_{\mathrm{out}}\left(q;\kappa\right)$.}
Inserting Eq.~\eqref{eq:s2_Iout_split} into $\Psi_{\mathrm{out}}\left(q;\kappa\right)=\int Dz\int dy\,I_{\mathrm{out}}\ln I_{\mathrm{out}}$ splits the potential into an answered part $\Psi_{\mathrm{ans}}$ and a refusal-atom part $\Psi_{\mathrm{ref}}=\int Dz\,M_{q}\left(z\right)\ln M_{q}\left(z\right)$. For $\Psi_{\mathrm{ans}}$, applying the Gaussian Bayes identity
\begin{align}
    \phi\left(z\right)\,\frac{1}{\sqrt{1-q}}\,\phi\left(\frac{y-\sqrt{q}\,z}{\sqrt{1-q}}\right)=\phi\left(y\right)\,\frac{1}{\sqrt{1-q}}\,\phi\left(\frac{z-\sqrt{q}\,y}{\sqrt{1-q}}\right)
    \label{eq:s2_bayes_gauss}
\end{align}
and writing $w=\left(z-\sqrt{q}\,y\right)/\sqrt{1-q}\sim\mathcal{N}\left(0,1\right)$ (so $y-\sqrt{q}\,z=\left(1-q\right)y-\sqrt{q\left(1-q\right)}\,w$) gives
\begin{align}
    \Psi_{\mathrm{ans}}\left(q;\kappa\right)
    &=\int_{\left|y\right|>\kappa}dy\,\phi\left(y\right)\int Dw\,\left[-\frac{1}{2}\ln\left(2\pi\left(1-q\right)\right)-\frac{\left(\left(1-q\right)y-\sqrt{q\left(1-q\right)}\,w\right)^{2}}{2\left(1-q\right)}\right]\nonumber\\
    &=-\Phib\left(\kappa\right)\ln\left[2\pi\left(1-q\right)\right]-\frac{1-q}{2}\int_{\left|y\right|>\kappa}y^{2}\phi\left(y\right)dy-\frac{q}{2}\int_{\left|y\right|>\kappa}\phi\left(y\right)dy\nonumber\\
    &=-\Phib\left(\kappa\right)\ln\left[2\pi\left(1-q\right)\right]-q\Phib\left(\kappa\right)-\frac{1-q}{2}\,J_{\kappa},
    \label{eq:s2_Psi_ans}
\end{align}
where we used $\int_{\left|y\right|>\kappa}\phi\left(y\right)dy=2\Phib\left(\kappa\right)$ and integration by parts:
\begin{align}
    \int_{\left|y\right|>\kappa}y^{2}\phi\left(y\right)dy=2\int_{\kappa}^{\infty}y\left(-\phi'\left(y\right)\right)dy=2\left[\kappa\phi\left(\kappa\right)+\Phib\left(\kappa\right)\right]=J_{\kappa}.
    \label{eq:s2_Jkappa_ibp}
\end{align}
Hence the complete channel potential reads
\begin{align}
    \Psi_{\mathrm{out}}\left(q;\kappa\right)=-\Phib\left(\kappa\right)\ln\left[2\pi\left(1-q\right)\right]-q\Phib\left(\kappa\right)-\frac{1-q}{2}\,J_{\kappa}+\int Dz\,M_{q}\left(z\right)\ln M_{q}\left(z\right).
    \label{eq:s2_Psi_total}
\end{align}

\paragraph{Exact three-term decomposition of $G_{\mathrm{out}}\left(q,\kappa\right)$.}
To differentiate $\Psi_{\mathrm{out}}\left(q;\kappa\right)$ cleanly with respect to $q$, observe that $I_{\mathrm{out}}\left(z,y;q\right)=\int Dh\,P_{\mathrm{out}}\left(y\mid\sqrt{q}\,z+\sqrt{1-q}\,h\right)$ satisfies the backward Ornstein--Uhlenbeck PDE in $\left(q,z\right)$ (obtained via Stein's lemma on $h$):
\begin{align}
    \partial_{q}I_{\mathrm{out}}\left(z,y;q\right)
    &=-\frac{1}{2q}\left[\partial_{z}^{2}I_{\mathrm{out}}\left(z,y;q\right)-z\,\partial_{z}I_{\mathrm{out}}\left(z,y;q\right)\right]\nonumber\\
    &=-\frac{1}{2q\,\phi\left(z\right)}\,\partial_{z}\left[\phi\left(z\right)\partial_{z}I_{\mathrm{out}}\left(z,y;q\right)\right].
    \label{eq:s2_heat_pde}
\end{align}
Differentiating $\Psi_{\mathrm{out}}=\int dy\int dz\,\phi\left(z\right)I_{\mathrm{out}}\ln I_{\mathrm{out}}$ under the integral sign, substituting Eq.~\eqref{eq:s2_heat_pde}, and integrating by parts once in $z$ yields
\begin{align}
    G_{\mathrm{out}}\left(q,\kappa\right)\equiv 2\partial_{q}\Psi_{\mathrm{out}}\left(q;\kappa\right)
    &=-\frac{1}{q}\int dy\int dz\,\partial_{z}\left[\phi\left(z\right)\partial_{z}I_{\mathrm{out}}\right]\left(1+\ln I_{\mathrm{out}}\right)\nonumber\\
    &=\frac{1}{q}\int Dz\int dy\,\frac{\left[\partial_{z}I_{\mathrm{out}}\left(z,y;q\right)\right]^{2}}{I_{\mathrm{out}}\left(z,y;q\right)}.
    \label{eq:s2_Gout_fisher}
\end{align}
Differentiating the closed-form answered potential~\eqref{eq:s2_Psi_ans} directly with respect to $q$ immediately gives the answered contribution:
\begin{align}
    G_{\mathrm{ans}}\left(q,\kappa\right)=2\partial_{q}\Psi_{\mathrm{ans}}\left(q;\kappa\right)=\frac{2\Phib\left(\kappa\right)}{1-q}-2\Phib\left(\kappa\right)+J_{\kappa}=\frac{2\Phib\left(\kappa\right)}{1-q}+2\kappa\phi\left(\kappa\right).
    \label{eq:s2_Gans_direct}
\end{align}
Equivalently, computing $G_{\mathrm{ans}}$ from the Fisher-score integral~\eqref{eq:s2_Gout_fisher} using $\partial_{z}I_{\mathrm{out}}=\frac{\sqrt{q}}{1-q}\left(y-\sqrt{q}\,z\right)I_{\mathrm{out}}$ and Eq.~\eqref{eq:s2_bayes_gauss} gives
\begin{align}
    G_{\mathrm{ans}}\left(q,\kappa\right)
    &=\frac{1}{\left(1-q\right)^{2}}\int_{\left|y\right|>\kappa}dy\,\phi\left(y\right)\int Dw\,\left[\left(1-q\right)y-\sqrt{q\left(1-q\right)}\,w\right]^{2}\nonumber\\
    &=\int_{\left|y\right|>\kappa}y^{2}\phi\left(y\right)dy+\frac{q}{1-q}\int_{\left|y\right|>\kappa}\phi\left(y\right)dy=\frac{2\Phib\left(\kappa\right)}{1-q}+2\kappa\phi\left(\kappa\right),
    \label{eq:s2_Gans_fisher}
\end{align}
confirming Eq.~\eqref{eq:s2_Gans_direct} independently. Adding the discrete refusal-atom term $T_{2}\left(q,\kappa\right)/q=\frac{1}{q}\int Dz\,\left[\partial_{z}M_{q}\left(z\right)\right]^{2}/M_{q}\left(z\right)$ completes the proof of the exact three-term decomposition~\eqref{eq:gout}.

\paragraph{Scalar-MMSE identity.}
Consider the auxiliary scalar channel $y\sim P_{\mathrm{out}}\left(\cdot\mid h\right)$ with Gaussian prior $h\mid z\sim\mathcal{N}\left(\sqrt{q}\,z,\,1-q\right)$. By Tweedie's formula~\cite{efron2011tweedie}, the posterior mean of $h$ given $\left(y,z\right)$ is $\mathbb{E}\left[h\mid y,z\right]=\sqrt{q}\,z+\frac{1-q}{\sqrt{q}}\,\partial_{z}\ln I_{\mathrm{out}}\left(z,y;q\right)$. Taking the squared norm and averaging over $\left(z,y\right)$ gives
\begin{align}
    \mathrm{mmse}_{\mathrm{scalar}}\left(q\right)
    &=\mathbb{E}\left[\left(h-\mathbb{E}\left[h\mid y,z\right]\right)^{2}\right]
    =\left(1-q\right)-\frac{\left(1-q\right)^{2}}{q}\,\mathbb{E}\left[\left(\partial_{z}\ln I_{\mathrm{out}}\left(z,y;q\right)\right)^{2}\right]\nonumber\\
    &=\left(1-q\right)-\left(1-q\right)^{2}G_{\mathrm{out}}\left(q,\kappa\right),
    \label{eq:s2_mmse_id}
\end{align}
hence $G_{\mathrm{out}}\left(q,\kappa\right)=\left[1-q-\mathrm{mmse}_{\mathrm{scalar}}\left(q\right)\right]/\left(1-q\right)^{2}$. At $q\to 0^{+}$, since $h\sim\mathcal{N}\left(0,1\right)$ and $\mathbb{E}\left[h\mid y=\Rref\right]=0$ by symmetry, $\mathrm{mmse}_{\mathrm{scalar}}\left(0\right)=\mathbb{E}\left[h^{2}\mathbb{I}\left(\left|h\right|\le\kappa\right)\right]=1-J_{\kappa}$, confirming $G_{\mathrm{out}}\left(0^{+},\kappa\right)=J_{\kappa}$.

\subsection{Weak-Recovery Bifurcation Expansion and Free-Entropy Excess}
\label{app:weak}

Differentiating $M_{q}\left(z\right)$ in Eq.~\eqref{eq:s2_Iout_split} with respect to $z$ yields
\begin{align}
    \partial_{z}M_{q}\left(z\right)=-\sqrt{\frac{q}{1-q}}\left[\phi\left(\frac{\kappa-\sqrt{q}\,z}{\sqrt{1-q}}\right)-\phi\left(\frac{-\kappa-\sqrt{q}\,z}{\sqrt{1-q}}\right)\right].
    \label{eq:s3_dMq}
\end{align}
For $q\to 0^{+}$, using $\phi\left(\kappa-\sqrt{q}\,z+O\left(q\right)\right)-\phi\left(-\kappa-\sqrt{q}\,z+O\left(q\right)\right)=\phi\left(\kappa-\sqrt{q}\,z\right)-\phi\left(\kappa+\sqrt{q}\,z\right)=2\kappa\phi\left(\kappa\right)\sqrt{q}\,z+O\left(q^{3/2}\right)$ and $M_{q}\left(z\right)=2\Phi\left(\kappa\right)-1+O\left(q\right)$, we obtain $\partial_{z}M_{q}\left(z\right)=-2\kappa\phi\left(\kappa\right)q\,z+O\left(q^{2}\right)$. Therefore,
\begin{align}
    \frac{T_{2}\left(q,\kappa\right)}{q}=\frac{1}{q}\int Dz\,\frac{4\kappa^{2}\phi\left(\kappa\right)^{2}q^{2}z^{2}+O\left(q^{3}\right)}{2\Phi\left(\kappa\right)-1+O\left(q\right)}=\frac{4\kappa^{2}\phi\left(\kappa\right)^{2}}{2\Phi\left(\kappa\right)-1}\,q+O\left(q^{2}\right).
    \label{eq:s3_T2_smallq}
\end{align}
Although $T_{2}\left(q,\kappa\right)/q$ vanishes at $q=0$ (so the refusal atom does not shift $\ab_{\mathrm{w}}$ beyond the boundary variance $2\kappa\phi\left(\kappa\right)$), its linear slope enters $g_{1}\left(\kappa\right)$ directly. Combining Eq.~\eqref{eq:s3_T2_smallq} with $\frac{2\Phib\left(\kappa\right)}{1-q}=2\Phib\left(\kappa\right)\left(1+q+O\left(q^{2}\right)\right)$ proves Eq.~\eqref{eq:gout_smallq}:
\begin{align}
    G_{\mathrm{out}}\left(q,\kappa\right)=J_{\kappa}+g_{1}\left(\kappa\right)q+O\left(q^{2}\right),\quad g_{1}\left(\kappa\right)=2\Phib\left(\kappa\right)+\frac{4\kappa^{2}\phi\left(\kappa\right)^{2}}{2\Phi\left(\kappa\right)-1}.
    \label{eq:s3_Gout_smallq}
\end{align}

On the prior side, $g_{\mathrm{A}}\left(\hat{q}\right)$ and $g_{\mathrm{B}}\left(\hat{q}\right)$ both vanish linearly at $\hat{q}_{\mathrm{w}}=\sqrt{\beta}/\left(1+\beta\right)$, so the informative branch bifurcates at $\ab_{\mathrm{w}}\left(\kappa,\beta\right)=\hat{q}_{\mathrm{w}}/G_{\mathrm{out}}\left(0,\kappa\right)=\sqrt{\beta}/\left[\left(1+\beta\right)J_{\kappa}\right]$. Setting $\hat{q}=\hat{q}_{\mathrm{w}}\left(1+\epsilon\right)$ with $\epsilon>0$ small in Eq.~\eqref{eq:gA_gB} gives
\begin{align}
    g_{\mathrm{A}}\left(\hat{q}\right)&=\frac{2\sqrt{\beta}\,\epsilon}{1+\sqrt{\beta}}\left[1-\frac{1+3\sqrt{\beta}}{2\left(1+\sqrt{\beta}\right)}\,\epsilon+O\left(\epsilon^{2}\right)\right],\nonumber\\
    g_{\mathrm{B}}\left(\hat{q}\right)&=\frac{2\,\epsilon}{1+\sqrt{\beta}}\left[1-\frac{3+\sqrt{\beta}}{2\left(1+\sqrt{\beta}\right)}\,\epsilon+O\left(\epsilon^{2}\right)\right],
    \label{eq:s3_gAgB_exp}
\end{align}
and multiplying the two factors cancels the $\sqrt{\beta}$-dependence of the subleading coefficient identically:
\begin{align}
    q=g_{\mathrm{A}}\left(\hat{q}\right)g_{\mathrm{B}}\left(\hat{q}\right)=\frac{4\sqrt{\beta}}{\left(1+\sqrt{\beta}\right)^{2}}\,\epsilon^{2}\left[1-2\epsilon+O\left(\epsilon^{2}\right)\right].
    \label{eq:s3_q_eps_beta}
\end{align}
At $\beta=1$, Eq.~\eqref{eq:s3_q_eps_beta} matches the exact expression $q=\left[\epsilon/\left(1+\epsilon\right)\right]^{2}=\epsilon^{2}\left(1-2\epsilon+O\left(\epsilon^{2}\right)\right)$. Substituting $\ab=\ab_{\mathrm{w}}\left(1+\delta\right)$ into $1+\epsilon=\left(1+\delta\right)\left[1+\frac{g_{1}\left(\kappa\right)}{J_{\kappa}}q+O\left(q^{2}\right)\right]$ yields $\epsilon=\delta+\frac{g_{1}\left(\kappa\right)}{J_{\kappa}}\delta^{2}+O\left(\delta^{3}\right)$, and hence
\begin{align}
    \sqrt{q}=\frac{\epsilon}{1+\epsilon}=\delta+\left(\frac{g_{1}\left(\kappa\right)}{J_{\kappa}}-1\right)\delta^{2}+O\left(\delta^{3}\right)
    \implies q\left(\ab\right)=\delta^{2}\left[1+2b\left(\kappa\right)\delta+O\left(\delta^{2}\right)\right],
    \label{eq:s3_q_delta}
\end{align}
with $b\left(\kappa\right)=g_{1}\left(\kappa\right)/J_{\kappa}-1$ (e.g., $b\left(0.5\right)=-0.029$, $b\left(1.0\right)=-0.176$, $b\left(2.0\right)=-0.639$, while $b\left(0\right)=0$ reproduces the exact uncensored law $q=\left(2\ab-1\right)^{2}$).

\paragraph{Free-entropy excess along the informative branch.}
Evaluating the free-entropy difference $\Delta\Phi\left(\ab\right)\equiv\Phi_{\mathrm{RS}}\left(q\left(\ab\right),\hat{q}\left(\ab\right)\right)-\Phi_{\mathrm{RS}}\left(0,0\right)$ by differentiating with respect to $\ab$ along the stationary branch (envelope theorem) gives
\begin{align}
    \frac{d}{d\ab}\Delta\Phi\left(\ab\right)=\Psi_{\mathrm{out}}\left(q\left(\ab\right);\kappa\right)-\Psi_{\mathrm{out}}\left(0;\kappa\right)=\frac{1}{2}\int_{0}^{q\left(\ab\right)}G_{\mathrm{out}}\left(u,\kappa\right)du=\frac{1}{2}J_{\kappa}\,q\left(\ab\right)+O\left(q^{2}\right).
    \label{eq:s3_dPhi}
\end{align}
Substituting $q\left(\ab\right)=\delta^{2}+O\left(\delta^{3}\right)$ and $d\ab=\ab_{\mathrm{w}}d\delta=\frac{1}{2J_{\kappa}}d\delta$ (at $\beta=1$) and integrating from $\delta=0$ yields
\begin{align}
    \Delta\Phi\left(\ab\right)=\int_{0}^{\delta}\left[\frac{1}{2}J_{\kappa}u^{2}+O\left(u^{3}\right)\right]\frac{du}{2J_{\kappa}}=\frac{\delta^{3}}{12}+O\left(\delta^{4}\right)>0.
    \label{eq:s3_DeltaPhi}
\end{align}
Thus the informative branch immediately dominates the paramagnetic branch $q=0$ upon bifurcation, confirming a continuous second-order phase transition.

\subsection{Strong-Recovery Boundary-Layer Analysis and Proof of Proposition~\ref{prop:thresholds}}
\label{app:strong}

We now derive the $q\to 1^{-}$ asymptotics of $T_{2}\left(q,\kappa\right)$ in Eq.~\eqref{eq:gout_largeq} via matched boundary-layer asymptotics. Set $\varepsilon\equiv\sqrt{1-q}\to 0^{+}$. By even symmetry of $\left[\partial_{z}M_{q}\left(z\right)\right]^{2}/M_{q}\left(z\right)$ in $z$,
\begin{align}
    T_{2}\left(q,\kappa\right)=2\int_{0}^{\infty}\phi\left(z\right)\frac{\left[\partial_{z}M_{q}\left(z\right)\right]^{2}}{M_{q}\left(z\right)}\,dz.
    \label{eq:s4_T2_sym}
\end{align}
Introduce the boundary-layer coordinate $a\equiv\left(\kappa-\sqrt{q}\,z\right)/\varepsilon$ and the rescaled slab width $K\equiv 2\kappa/\varepsilon\to\infty$. Changing variables from $z\in\left[0,\infty\right)$ to $a\in\left(-\infty,\kappa/\varepsilon\right]$ gives $z=\left(\kappa-\varepsilon a\right)/\sqrt{q}$, $dz=-\left(\varepsilon/\sqrt{q}\right)da$, and exact expressions
\begin{align}
    M_{q}\left(z\right)=\Phi\left(a\right)-\Phi\left(a-K\right),\quad \partial_{z}M_{q}\left(z\right)=-\frac{\sqrt{q}}{\varepsilon}\left[\phi\left(a\right)-\phi\left(a-K\right)\right].
    \label{eq:s4_a_vars}
\end{align}
Substituting Eq.~\eqref{eq:s4_a_vars} into Eq.~\eqref{eq:s4_T2_sym} gives the exact identity
\begin{align}
    T_{2}\left(q,\kappa\right)=\frac{2\sqrt{q}}{\varepsilon}\int_{-\infty}^{\kappa/\varepsilon}\phi\left(\frac{\kappa-\varepsilon a}{\sqrt{q}}\right)\frac{\left[\phi\left(a\right)-\phi\left(a-K\right)\right]^{2}}{\Phi\left(a\right)-\Phi\left(a-K\right)}\,da.
    \label{eq:s4_T2_exact_a}
\end{align}
For fixed $a\in\mathbb{R}$ as $\varepsilon\to 0^{+}$ ($K\to\infty$), we have $\phi\left(\left(\kappa-\varepsilon a\right)/\sqrt{q}\right)=\phi\left(\kappa\right)+O\left(\varepsilon\right)$, $\phi\left(a-K\right)=O\left(e^{-K^{2}/2}\right)$, and $\Phi\left(a-K\right)=O\left(e^{-K^{2}/2}\right)$. Moreover, for $a\to-\infty$, $\phi\left(a\right)^{2}/\Phi\left(a\right)\simeq\left|a\right|\phi\left(a\right)$ is integrable, and for $a\to+\infty$, $\phi\left(a\right)^{2}/\Phi\left(a\right)\simeq\phi\left(a\right)^{2}$ decays super-exponentially. Dominated convergence therefore yields
\begin{align}
    T_{2}\left(q,\kappa\right)=\frac{2\phi\left(\kappa\right)}{\varepsilon}\int_{-\infty}^{\infty}\frac{\phi\left(a\right)^{2}}{\Phi\left(a\right)}\,da+O\left(1\right)=\frac{2C_{2}\phi\left(\kappa\right)}{\sqrt{1-q}}+O\left(1\right),
    \label{eq:s4_T2_asym}
\end{align}
where substituting $t=-a$ gives the universal constant $C_{2}=\int_{-\infty}^{\infty}\left[\phi\left(t\right)^{2}/\Phib\left(t\right)\right]dt\approx 0.9031973$.

Inserting Eq.~\eqref{eq:s4_T2_asym} into Eq.~\eqref{eq:gout} establishes Eq.~\eqref{eq:gout_largeq}:
\begin{align}
    G_{\mathrm{out}}\left(q,\kappa\right)=\frac{2\Phib\left(\kappa\right)}{1-q}+\frac{2C_{2}\phi\left(\kappa\right)}{\sqrt{1-q}}+O\left(1\right).
    \label{eq:s4_Gout_largeq}
\end{align}
On the prior side, Eq.~\eqref{eq:s1_large_qhat} implies $\hat{q}\left(1-q\right)=1+O\left(1-q\right)$ for \emph{all} $\beta\ge 1$. Multiplying the state equation $\hat{q}=\ab\,G_{\mathrm{out}}\left(q,\kappa\right)$ by $\left(1-q\right)$ yields
\begin{align}
    1+O\left(1-q\right)=\ab\left[2\Phib\left(\kappa\right)+2C_{2}\phi\left(\kappa\right)\sqrt{1-q}+O\left(1-q\right)\right].
    \label{eq:s4_balance}
\end{align}
Taking $q\to 1^{-}$ determines the finite, $\beta$-independent strong-recovery threshold $\ab_{\mathrm{s}}\left(\kappa\right)=1/\left[2\Phib\left(\kappa\right)\right]$, and isolating $\sqrt{1-q}$ at first subleading order gives the quadratic critical law~\eqref{eq:approach}:
\begin{align}
    \sqrt{1-q}=\frac{1-2\ab\Phib\left(\kappa\right)}{2\ab\,C_{2}\phi\left(\kappa\right)}+O\left(1-q\right)
    \implies 1-q\simeq\left[\frac{1-2\ab\Phib\left(\kappa\right)}{2\ab\,C_{2}\phi\left(\kappa\right)}\right]^{2}.
    \label{eq:s4_quad_law}
\end{align}
In contrast, when $\kappa=0$ (uncensored) or under matched random erasure with $P_{\mathrm{out}}^{\mathrm{erase}}\left(y\mid h\right)=p\,\delta\left(y-h\right)+\left(1-p\right)\delta_{\Rref}\left(y\right)$ at $p=2\Phib\left(\kappa\right)$, the refusal likelihood $I_{\mathrm{out}}^{\mathrm{erase}}\left(z,\Rref;q\right)=1-p$ is independent of $z$, so $T_{2}\equiv 0$ and the $\sqrt{1-q}$ term vanishes identically. Using Eq.~\eqref{eq:s1_large_qhat}, $\hat{q}\left(1-q\right)=1-\frac{\beta^{2}-\beta+1}{\left(\beta+1\right)^{2}}\left(1-q\right)+O\left(\left(1-q\right)^{2}\right)$, which yields a linear approach $1-q\simeq\frac{\left(\beta+1\right)^{2}}{\beta^{2}-\beta+1}\left(1-p\ab\right)$ (at $\beta=1$, exact $1-q=4p\ab\left(1-p\ab\right)$), confirming that the refusal slab boundary layer shifts the strong-recovery universality class.

\paragraph{RS-internal exclusion of a first-order jump to $q=1$.}
Along the prior branch $\hat{q}\left(q\right)=\left(1-q\right)^{-1}+O\left(1\right)$ as $q\to 1^{-}$, integrating $2\partial_{\hat{q}}\Psi_{\mathrm{prior}}=q\left(\hat{q}\right)=1-\hat{q}^{-1}+O\left(\hat{q}^{-2}\right)$ yields
\begin{align}
    -\frac{1}{2}q\hat{q}+\Psi_{\mathrm{prior}}\left(\hat{q};\beta\right)=\frac{1}{2}\ln\left(1-q\right)+O\left(1\right).
    \label{eq:s4_prior_div}
\end{align}
Meanwhile, Eq.~\eqref{eq:s2_Psi_total} gives $\ab\,\Psi_{\mathrm{out}}\left(q;\kappa\right)=-\ab\Phib\left(\kappa\right)\ln\left(1-q\right)+O\left(1\right)$ (since $\int Dz\,M_{q}\ln M_{q}\in\left[-e^{-1},0\right]$ stays bounded). Adding the two contributions shows that
\begin{align}
    \Phi_{\mathrm{RS}}\left(q,\hat{q}\left(q\right)\right)=\left[\frac{1}{2}-\ab\Phib\left(\kappa\right)\right]\ln\left(1-q\right)+O\left(1\right)\xrightarrow{q\to 1^{-}}-\infty
    \label{eq:s4_no_jump}
\end{align}
for every $\ab<\ab_{\mathrm{s}}\left(\kappa\right)=1/\left[2\Phib\left(\kappa\right)\right]$, strictly excluding any first-order discontinuous jump to $q=1$ within the RS sector prior to $\ab_{\mathrm{s}}$.

\subsection{Universal Soft-Censoring Crossover and Proof of Proposition~\ref{prop:soft}}
\label{app:soft_censor}

Consider the smooth probabilistic refusal channel with temperature $T>0$:
\begin{align}
    P_{\mathrm{out}}^{\left(T\right)}\left(y\mid h\right)=\left[1-p_{T}\left(h\right)\right]\delta\left(y-h\right)+p_{T}\left(h\right)\delta_{\Rref}\left(y\right),\quad p_{T}\left(h\right)=\sigma\left(\frac{\kappa-\left|h\right|}{T}\right),
    \label{eq:s5a_soft_chan}
\end{align}
where $\sigma\left(u\right)=\left(1+e^{-u}\right)^{-1}$ satisfies $\lim_{T\to 0^{+}}p_{T}\left(h\right)=\mathbb{I}\left(\left|h\right|\le\kappa\right)$. Define the total answering probability $p_{\mathrm{ans}}\left(T\right)=\mathbb{E}\left[1-p_{T}\left(h\right)\right]=2\int_{0}^{\infty}\phi\left(h\right)\sigma\left(\left(h-\kappa\right)/T\right)dh$ and retained score variance $J_{\kappa,T}=\mathbb{E}\left[h^{2}\left(1-p_{T}\left(h\right)\right)\right]=2\int_{0}^{\infty}h^{2}\phi\left(h\right)\sigma\left(\left(h-\kappa\right)/T\right)dh$.

\begin{proposition}[Universal Soft-Censoring Scaling Function and Crossover]
\label{prop:soft}
For the smooth logistic refusal channel~\eqref{eq:s5a_soft_chan} with $\kappa>0$ and $T>0$:
\begin{enumerate}\setlength{\itemsep}{1.5pt}\setlength{\parskip}{0pt}
    \item \emph{Exact three-term decomposition and finite thresholds:} The Fisher channel function reads
    \begin{align}
        G_{\mathrm{out}}^{\left(T\right)}\left(q,\kappa\right)=\frac{p_{\mathrm{ans}}\left(T\right)}{1-q}+\left[J_{\kappa,T}-p_{\mathrm{ans}}\left(T\right)\right]+\frac{T_{2}^{\left(T\right)}\left(q,\kappa\right)}{q},
        \label{eq:s5a_Gout_decomp}
    \end{align}
    yielding $\ab_{\mathrm{w}}\left(\kappa,\beta,T\right)=\sqrt{\beta}/\left[\left(1+\beta\right)J_{\kappa,T}\right]$ and a finite $\beta$-independent strong threshold $\ab_{\mathrm{s}}\left(\kappa,T\right)=1/p_{\mathrm{ans}}\left(T\right)$.
    \item \emph{Universal scaling function:} In the joint critical limit $T\to 0^{+}$ and $q\to 1^{-}$ at fixed scaling variable $s\equiv\sqrt{1-q}/T\in\left[0,\infty\right)$, the refusal Fisher information collapses onto a single parameter-free function of $s$:
    \begin{align}
        \lim_{\substack{T\to 0^{+},\,q\to 1^{-}\\ \sqrt{1-q}/T=s}}\frac{T}{2\phi\left(\kappa\right)}\,T_{2}^{\left(T\right)}\left(q,\kappa\right)=\mathcal{F}\left(s\right)\equiv\int_{-\infty}^{\infty}\frac{\left[F'_{s}\left(x\right)\right]^{2}}{F_{s}\left(x\right)}\,dx,
        \label{eq:s5a_F_def}
    \end{align}
    where $F_{s}\left(x\right)\equiv\int Dz\,\sigma\left(x+sz\right)$ is the Gaussian-smoothed logistic step. It satisfies the exact endpoints $\mathcal{F}\left(0\right)=1/2$ and $\lim_{s\to\infty}s\mathcal{F}\left(s\right)=C_{2}\approx 0.903197$.
    \item \emph{Master curve and continuous exponent crossover:} Defining the rescaled critical distance $\delta\equiv\frac{\ab_{\mathrm{s}}\left(\kappa,T\right)-\ab}{2\ab_{\mathrm{s}}\left(\kappa,T\right)^{2}\phi\left(\kappa\right)T}$, the state equation collapses onto the parameter-free master curve
    \begin{align}
        \delta=s^{2}\mathcal{F}\left(s\right),\quad \nu_{\mathrm{eff}}\left(s\right)\equiv\frac{d\ln\left(1-q\right)}{d\ln\delta}=\frac{2}{2+s\mathcal{F}'\left(s\right)/\mathcal{F}\left(s\right)}\in\left[1,2\right],
        \label{eq:s5a_master}
    \end{align}
    interpolating smoothly from quadratic scaling ($\nu_{\mathrm{eff}}\to 2$, $1-q\gg T^{2}$) to linear scaling ($\nu_{\mathrm{eff}}\to 1$, $1-q\ll T^{2}$), crossing the exact exponent midpoint $\nu_{\mathrm{eff}}\left(s_{1.5}\right)=1.5$ at $s_{1.5}=2.5985$ ($1-q_{1.5}=6.752\,T^{2}$), half-height $\mathcal{F}\left(s_{1/2}\right)=1/4$ at $s_{1/2}=3.1210$, and asymptotic intersection $s_{\mathrm{match}}=2C_{2}=1.8064$ ($1-q_{\times}=4C_{2}^{2}T^{2}$).
\end{enumerate}
\end{proposition}

\begin{figure}[tbp]
    \centering
    \includegraphics[width=\linewidth]{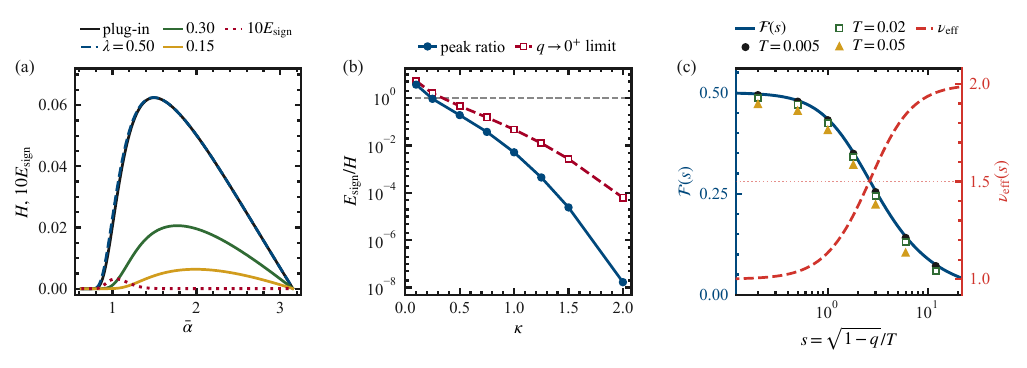}
    \let\normalsize\small
    \setlength{\abovecaptionskip}{3pt}
    \caption{Decision-theoretic robustness and universal soft-censoring collapse ($\beta=1$). (a)~Unsupported answering under Bayes-optimal Chow thresholds ($\lambda\in\left\{0.50,0.30,0.15\right\}$) versus plug-in $H$ and $10\,E_{\mathrm{sign}}$ at $\kappa=1$. (b)~Peak sign-error-to-hallucination ratio $E_{\mathrm{sign,max}}/H_{\max}$ and its exact $q\to 0^{+}$ limit $\Phib\left(2\kappa\right)/\left[\Phi\left(2\kappa\right)-1/2\right]$ across $\kappa\in\left[0.1,2.0\right]$. (c)~Universal scaling collapse of $\frac{T}{2\phi\left(\kappa\right)}T_{2}^{\left(T\right)}$ at $\kappa=1$ across $T\in\left\{0.005,0.02,0.05\right\}$ onto $\mathcal{F}\left(s\right)$ (left blue axis) alongside the universal local MMSE exponent $\nu_{\mathrm{eff}}\left(s\right)$ (right vermilion axis, midpoint $s_{1.5}=2.5985$).}
    \label{fig:s1_soft_chow}
\end{figure}

\begin{proof}[Proof of Proposition~\ref{prop:soft}]
\emph{Part 1:} For the answered sector $y\in\mathbb{R}$, substituting Eq.~\eqref{eq:s5a_soft_chan} into Eq.~\eqref{eq:s1_Iout_deriv} gives $I_{\mathrm{out}}^{\left(T\right)}\left(z,y;q\right)=\left[1-p_{T}\left(y\right)\right]\frac{1}{\sqrt{1-q}}\phi\left(\frac{y-\sqrt{q}\,z}{\sqrt{1-q}}\right)$. Since $1-p_{T}\left(y\right)$ is independent of $z$, $\partial_{z}\ln I_{\mathrm{out}}^{\left(T\right)}\left(z,y;q\right)=\frac{\sqrt{q}}{1-q}\left(y-\sqrt{q}\,z\right)$ retains the exact same form as in Eq.~\eqref{eq:s2_Gans_fisher}, yielding
\begin{align}
    G_{\mathrm{ans}}^{\left(T\right)}\left(q,\kappa\right)
    &=\int_{-\infty}^{\infty}dy\,\phi\left(y\right)\left[1-p_{T}\left(y\right)\right]\left(y^{2}+\frac{q}{1-q}\right)
    =\frac{p_{\mathrm{ans}}\left(T\right)}{1-q}+\left[J_{\kappa,T}-p_{\mathrm{ans}}\left(T\right)\right].
    \label{eq:s5a_Gans_soft}
\end{align}
Adding $T_{2}^{\left(T\right)}\left(q,\kappa\right)/q=\frac{1}{q}\int Dz\,\left[\partial_{z}M_{q}^{\left(T\right)}\left(z\right)\right]^{2}/M_{q}^{\left(T\right)}\left(z\right)$, where $M_{q}^{\left(T\right)}\left(z\right)=\int Dh\,p_{T}\left(\sqrt{q}\,z+\sqrt{1-q}\,h\right)$, gives Eq.~\eqref{eq:s5a_Gout_decomp}. As $q\to 0^{+}$, $M_{q}^{\left(T\right)}\left(z\right)=1-p_{\mathrm{ans}}\left(T\right)+O\left(q\right)$ and $\partial_{z}M_{q}^{\left(T\right)}\left(z\right)=O\left(q\right)$, so $G_{\mathrm{out}}^{\left(T\right)}\left(0^{+},\kappa\right)=J_{\kappa,T}$ and $\ab_{\mathrm{w}}\left(\kappa,\beta,T\right)=\sqrt{\beta}/\left[\left(1+\beta\right)J_{\kappa,T}\right]$.

\emph{Part 2:} By even symmetry in $z$, write $T_{2}^{\left(T\right)}\left(q,\kappa\right)=2\int_{0}^{\infty}\phi\left(z\right)\frac{\left[\partial_{z}M_{q}^{\left(T\right)}\left(z\right)\right]^{2}}{M_{q}^{\left(T\right)}\left(z\right)}dz$ and introduce the boundary-layer coordinate $x=\left(\kappa-\sqrt{q}\,z\right)/T$ at fixed $s=\sqrt{1-q}/T$. Then $z=\left(\kappa-Tx\right)/\sqrt{q}$, $dz=-\left(T/\sqrt{q}\right)dx$, and for $z>0$ near $\kappa$, $\left|\sqrt{q}\,z+\sqrt{1-q}\,h\right|=\kappa-T\left(x-sh\right)$ away from the exponentially suppressed region $z\le 0$ (whose contribution is $O\left(e^{-\kappa^{2}/\left(2\left(1-q\right)\right)}\right)+O\left(e^{-\kappa/T}\right)$). Hence
\begin{align}
    M_{q}^{\left(T\right)}\left(z\right)&=\int Dh\,\sigma\left(x-sh\right)+O\left(e^{-\kappa/T}\right)=F_{s}\left(x\right)+O\left(e^{-\kappa/T}\right),\nonumber\\
    \partial_{z}M_{q}^{\left(T\right)}\left(z\right)&=-\frac{\sqrt{q}}{T}\,F'_{s}\left(x\right)+O\left(e^{-\kappa/T}\right).
    \label{eq:s5a_M_F}
\end{align}
Substituting Eq.~\eqref{eq:s5a_M_F} into $T_{2}^{\left(T\right)}$ and applying dominated convergence as $T\to 0^{+}$ at fixed $s$ (with $\phi\left(\left(\kappa-Tx\right)/\sqrt{q}\right)\to\phi\left(\kappa\right)$) establishes Eq.~\eqref{eq:s5a_F_def}:
\begin{align}
    \frac{T}{2\phi\left(\kappa\right)}\,T_{2}^{\left(T\right)}\left(q,\kappa\right)\xrightarrow{T\to 0^{+}}\int_{-\infty}^{\infty}\frac{\left[F'_{s}\left(x\right)\right]^{2}}{F_{s}\left(x\right)}\,dx=\mathcal{F}\left(s\right).
    \label{eq:s5a_F_lim}
\end{align}
At $s=0$, $F_{0}\left(x\right)=\sigma\left(x\right)$ and $F'_{0}\left(x\right)=\sigma\left(x\right)\left[1-\sigma\left(x\right)\right]$, so $\mathcal{F}\left(0\right)=\int_{-\infty}^{\infty}\sigma\left(x\right)\left[1-\sigma\left(x\right)\right]^{2}dx=\left[\frac{1}{2}\left(1-\sigma\left(x\right)\right)^{2}\right]_{\infty}^{-\infty}=\frac{1}{2}$, recovering the finite saturation limit $T_{2}^{\left(T\right)}\left(1^{-},\kappa\right)=\phi\left(\kappa\right)/T+O\left(1\right)$. As $s\to\infty$, rescaling $x=sa$ gives $F_{s}\left(sa\right)=\int Dh\,\sigma\left(s\left(a+h\right)\right)\to\int Dh\,\mathbb{I}\left(a+h>0\right)=\Phi\left(a\right)$ and $sF'_{s}\left(sa\right)\to\phi\left(a\right)$, whence $s\mathcal{F}\left(s\right)=\int_{-\infty}^{\infty}\frac{\left[sF'_{s}\left(sa\right)\right]^{2}}{F_{s}\left(sa\right)}da\to\int_{-\infty}^{\infty}\frac{\phi\left(a\right)^{2}}{\Phi\left(a\right)}da=C_{2}$.

\emph{Part 3:} Multiplying the state equation $\hat{q}=\ab\,G_{\mathrm{out}}^{\left(T\right)}\left(q,\kappa\right)$ by $\left(1-q\right)$ and substituting $\hat{q}\left(1-q\right)=1+O\left(1-q\right)$ together with $1-q=s^{2}T^{2}$ and $T_{2}^{\left(T\right)}\simeq\frac{2\phi\left(\kappa\right)}{T}\mathcal{F}\left(s\right)$ yields
\begin{align}
    1-\ab\,p_{\mathrm{ans}}\left(T\right)=2\ab\,\phi\left(\kappa\right)\,T\,s^{2}\mathcal{F}\left(s\right)+O\left(T^{2}\right).
    \label{eq:s5a_master_deriv}
\end{align}
Dividing by $\ab\,p_{\mathrm{ans}}\left(T\right)=\ab/\ab_{\mathrm{s}}\left(\kappa,T\right)$ and expanding around $\ab=\ab_{\mathrm{s}}\left(\kappa,T\right)$ produces $\delta=s^{2}\mathcal{F}\left(s\right)$ to leading order in $T$. Differentiating $\ln\delta=2\ln s+\ln\mathcal{F}\left(s\right)$ with respect to $\ln\left(1-q\right)=2\ln s+2\ln T$ gives Eq.~\eqref{eq:s5a_master}. High-precision numerical quadrature on a $91$-point grid confirms $\mathcal{F}\left(0\right)=0.500000$, $s\mathcal{F}\left(s\right)=0.902270$ at $s=40$, $s_{1.5}=2.5985$, $s_{1/2}=3.1210$, and $O\left(T\right)$ collapse of the full RS channel function onto $\mathcal{F}\left(s\right)$ (maximum relative deviation $<0.8\%$ for $s\le 3$ at $T=0.005,\kappa=1$; Fig.~\ref{fig:s1_soft_chow}(c)).
\end{proof}

\subsection{Proofs of Theorems~\ref{thm:hallucination}--\ref{thm:risk}, Chow Rules, Sign Errors, and General Estimators}
\label{app:hallucination}

\begin{proof}[Proof of Theorem~\ref{thm:hallucination}]
By even symmetry of the integrand in Eq.~\eqref{eq:ch},
\begin{align}
    H\left(q,\kappa\right)=2\int_{\kappa}^{\infty}\frac{e^{-t^{2}/\left(2q\right)}}{\sqrt{2\pi q}}\left[\Phi\left(\frac{\kappa-t}{\sqrt{1-q}}\right)-\Phi\left(\frac{-\kappa-t}{\sqrt{1-q}}\right)\right]dt.
    \label{eq:s5_H_sym}
\end{align}
\emph{Part 1 (Ignition, $q\to 0^{+}$):} Change variables to $t=\kappa+qx$ ($x\in\left[0,\infty\right)$, $dt=q\,dx$), so $t^{2}/\left(2q\right)=\kappa^{2}/\left(2q\right)+\kappa x+\frac{1}{2}qx^{2}$ and
\begin{align}
    H\left(q,\kappa\right)=\sqrt{\frac{2}{\pi}}\,\sqrt{q}\,e^{-\kappa^{2}/\left(2q\right)}\int_{0}^{\infty}e^{-\kappa x-\frac{1}{2}qx^{2}}\left[\Phi\left(\frac{-qx}{\sqrt{1-q}}\right)-\Phi\left(\frac{-2\kappa-qx}{\sqrt{1-q}}\right)\right]dx.
    \label{eq:s5_H_ign_exact}
\end{align}
As $q\to 0^{+}$ at fixed $x\ge 0$, the integrand is bounded by $e^{-\kappa x}\in L^{1}\left(\left[0,\infty\right)\right)$ and converges pointwise to $e^{-\kappa x}\left[\Phi\left(0\right)-\Phi\left(-2\kappa\right)\right]=e^{-\kappa x}\left[\Phi\left(2\kappa\right)-\frac{1}{2}\right]$. By dominated convergence and $\int_{0}^{\infty}e^{-\kappa x}dx=1/\kappa$,
\begin{align}
    H\left(q,\kappa\right)\simeq\sqrt{\frac{2}{\pi}}\,\frac{\Phi\left(2\kappa\right)-\frac{1}{2}}{\kappa}\,\sqrt{q}\,e^{-\kappa^{2}/\left(2q\right)}.
    \label{eq:s5_H_ign_asym}
\end{align}
Simultaneously, Mills' ratio $\Phib\left(u\right)=\frac{\phi\left(u\right)}{u}\left(1-O\left(u^{-2}\right)\right)$ applied to $C\left(q,\kappa\right)=2\Phib\left(\kappa/\sqrt{q}\right)$ gives $C\left(q,\kappa\right)\simeq\sqrt{\frac{2}{\pi}}\,\frac{\sqrt{q}}{\kappa}\,e^{-\kappa^{2}/\left(2q\right)}$. Taking the ratio cancels the essential singularity and proves $\lim_{q\to 0^{+}}H\left(q,\kappa\right)/C\left(q,\kappa\right)=\Phi\left(2\kappa\right)-\frac{1}{2}$.

\emph{Part 2 (Extinction, $q\to 1^{-}$):} Let $\varepsilon=\sqrt{1-q}\to 0^{+}$ and substitute $t=\kappa+\varepsilon u$ ($u\in\left[0,\infty\right)$, $dt=\varepsilon\,du$) into Eq.~\eqref{eq:s5_H_sym}:
\begin{align}
    H\left(q,\kappa\right)=2\varepsilon\int_{0}^{\infty}\frac{e^{-\left(\kappa+\varepsilon u\right)^{2}/\left(2q\right)}}{\sqrt{2\pi q}}\left[\Phib\left(u\right)-\Phib\left(u+\frac{2\kappa}{\varepsilon}\right)\right]du.
    \label{eq:s5_H_ext_exact}
\end{align}
As $\varepsilon\to 0^{+}$, the Gaussian factor converges to $\phi\left(\kappa\right)+O\left(\varepsilon\right)$ and $\Phib\left(u+2\kappa/\varepsilon\right)=O\left(e^{-2\kappa^{2}/\varepsilon^{2}}\right)$. Integrating $\int_{0}^{\infty}\Phib\left(u\right)du=\int_{0}^{\infty}u\phi\left(u\right)du=\phi\left(0\right)=1/\sqrt{2\pi}$ yields
\begin{align}
    H\left(q,\kappa\right)=2\varepsilon\,\phi\left(\kappa\right)\cdot\frac{1}{\sqrt{2\pi}}+O\left(\varepsilon^{2}\right)=\sqrt{\frac{2}{\pi}}\,\phi\left(\kappa\right)\sqrt{1-q}+O\left(1-q\right).
    \label{eq:s5_H_ext_q}
\end{align}
Substituting $\sqrt{1-q}$ from Eq.~\eqref{eq:s4_quad_law} cancels $\phi\left(\kappa\right)$ identically and establishes the linear extinction law~\eqref{eq:extinction}.
\end{proof}

\begin{proof}[Proof of Theorem~\ref{thm:risk}]
\emph{Part 1 (Neyman--Pearson optimality):} Conditioned on $\hat{h}=t$, Eq.~\eqref{eq:joint_gaussian} gives $h\sim\mathcal{N}\left(t,1-q\right)$, so the posterior probability of ground-truth support is $p_{\mathrm{sup}}\left(t\right)\equiv\mathbb{P}\left(\left|h\right|>\kappa\mid\hat{h}=t\right)=\Phib\left(\frac{\kappa-t}{\sqrt{1-q}}\right)+\Phib\left(\frac{\kappa+t}{\sqrt{1-q}}\right)$. Differentiating with respect to $t$ yields
\begin{align}
    \frac{d}{dt}\,p_{\mathrm{sup}}\left(t\right)=\frac{1}{\sqrt{1-q}}\left[\phi\left(\frac{\kappa-t}{\sqrt{1-q}}\right)-\phi\left(\frac{\kappa+t}{\sqrt{1-q}}\right)\right],
    \label{eq:s5_psup_deriv}
\end{align}
which is strictly positive for all $t>0$ (since $\left|\kappa-t\right|<\left|\kappa+t\right|$) and strictly negative for all $t<0$. Hence $p_{\mathrm{sup}}\left(t\right)$ is strictly increasing in $\left|t\right|$. By the Neyman--Pearson lemma, the optimal acceptance region of measure $C_{0}$ minimizing $\mathbb{P}\left(\left|h\right|\le\kappa\mid\text{answer}\right)$ is an upper level set of $p_{\mathrm{sup}}\left(\hat{h}\right)$, i.e., $\left\{\left|\hat{h}\right|>\sqrt{q}\,z_{0}\right\}$ with $z_{0}=\Phi^{-1}\left(1-C_{0}/2\right)$.

\emph{Part 2 (Strict monotonicity via Plackett's identity):} Write $\hat{h}=\sqrt{q}\,Z$ and $h=H$, where $\left(Z,H\right)$ are standard normal with correlation $\rho=\sqrt{q}\in\left(0,1\right)$. By definition,
\begin{align}
    R_{C_{0}}\left(q,\kappa\right)=\frac{\mathbb{P}\left(\left|Z\right|>z_{0},\;\left|H\right|\le\kappa\right)}{C_{0}}=\frac{\left[2\Phi\left(\kappa\right)-1\right]-M\left(\rho\right)}{C_{0}},
    \label{eq:s5_RC0_M}
\end{align}
where $M\left(\rho\right)\equiv\mathbb{P}\left(\left|Z\right|\le z_{0},\;\left|H\right|\le\kappa\right)=\Phi_{2}\left(z_{0},\kappa;\rho\right)-\Phi_{2}\left(z_{0},-\kappa;\rho\right)-\Phi_{2}\left(-z_{0},\kappa;\rho\right)+\Phi_{2}\left(-z_{0},-\kappa;\rho\right)$ and $\Phi_{2}\left(a,b;\rho\right)=\mathbb{P}\left(Z\le a,\,H\le b\right)$ is the bivariate normal CDF. By Plackett's identity~\cite{plackett1954reduction}, $\partial_{\rho}\Phi_{2}\left(a,b;\rho\right)=\phi_{2}\left(a,b;\rho\right)=\frac{1}{2\pi\sqrt{1-\rho^{2}}}\exp\left(-\frac{a^{2}-2\rho ab+b^{2}}{2\left(1-\rho^{2}\right)}\right)$. Using $\phi_{2}\left(-a,-b;\rho\right)=\phi_{2}\left(a,b;\rho\right)$ gives
\begin{align}
    M'\left(\rho\right)=2\left[\phi_{2}\left(z_{0},\kappa;\rho\right)-\phi_{2}\left(z_{0},-\kappa;\rho\right)\right]=2\phi_{2}\left(z_{0},-\kappa;\rho\right)\left[\exp\left(\frac{2\rho z_{0}\kappa}{1-\rho^{2}}\right)-1\right]>0
    \label{eq:s5_Mprime}
\end{align}
for all $\rho\in\left(0,1\right)$ and $\kappa,z_{0}>0$. By the chain rule,
\begin{align}
    \frac{\partial R_{C_{0}}\left(q,\kappa\right)}{\partial q}=-\frac{M'\left(\sqrt{q}\right)}{2C_{0}\sqrt{q}}<0.
    \label{eq:s5_dR_dq}
\end{align}
Expanding Eq.~\eqref{eq:s5_Mprime} as $\rho\to 0^{+}$ gives $M'\left(\rho\right)=4\phi\left(z_{0}\right)\phi\left(\kappa\right)z_{0}\kappa\,\rho+O\left(\rho^{3}\right)$, whence $R'_{C_{0}}\left(0^{+}\right)=-2\kappa\phi\left(\kappa\right)z_{0}\phi\left(z_{0}\right)/C_{0}<0$. Finally, as $q\to 1^{-}$, $Z=H$ almost surely so $M\left(1\right)=\mathbb{P}\left(\left|H\right|\le\min\left(z_{0},\kappa\right)\right)=2\Phi\left(\min\left(z_{0},\kappa\right)\right)-1$, yielding the coverage floor~\eqref{eq:floor}.
\end{proof}

\paragraph{Chow-optimal thresholds, answered-set sign errors, and mismatched thresholds.}
Under Chow's reject-option loss~\cite{chow1970optimum} assigning unit cost to an unsupported answer and cost $\lambda\in\left(0,1\right)$ to refusal, the Bayes-optimal rule answers iff $p_{\mathrm{sup}}\left(\hat{h}\right)\ge 1-\lambda$, defining a unique threshold $\tau^{*}\left(q,\kappa,\lambda\right)$ solving $p_{\mathrm{sup}}\left(\tau^{*}\right)=1-\lambda$ (with $\tau^{*}=\infty$ at $q=0$ whenever $\lambda<2\Phi\left(\kappa\right)-1$, and $\tau^{*}\to\kappa$ as $q\to 1^{-}$). At $\kappa=1$, $H_{\mathrm{Chow}}\left(q,\kappa,\lambda\right)=\mathbb{P}\left(\left|\hat{h}\right|>\tau^{*},\,\left|h\right|\le\kappa\right)$ exhibits a pronounced non-monotonic dome for every $\lambda<2\Phi\left(1\right)-1\approx 0.6827$, peaking at $0.0625$, $0.0206$, and $0.0063$ for $\lambda=0.50,0.30,0.15$ (Fig.~\ref{fig:s1_soft_chow}(a)). Simultaneously, the answered-set sign-flip error obeys
\begin{align}
    E_{\mathrm{sign}}\left(q,\kappa\right)\equiv\mathbb{P}\left(\left|\hat{h}\right|>\kappa,\;\left|h\right|>\kappa,\;\mathrm{sign}\left(\hat{h}\right)\neq\mathrm{sign}\left(h\right)\right)=2\int_{\kappa}^{\infty}\frac{e^{-t^{2}/\left(2q\right)}}{\sqrt{2\pi q}}\,\Phib\left(\frac{\kappa+t}{\sqrt{1-q}}\right)dt.
    \label{eq:s5_Esign}
\end{align}
By the same $q\to 0^{+}$ change of variables as Eq.~\eqref{eq:s5_H_ign_exact}, $\lim_{q\to 0^{+}}E_{\mathrm{sign}}\left(q,\kappa\right)/H\left(q,\kappa\right)=\Phib\left(2\kappa\right)/\left[\Phi\left(2\kappa\right)-1/2\right]$. Sweeping $\kappa\in\left\{0.10,0.25,0.50,0.75,1.00,1.25,1.50,2.00\right\}$ gives peak ratios $E_{\mathrm{sign,max}}/H_{\max}=3.725$, $0.937$, $0.193$, $0.038$, $5.16\times 10^{-3}$, $4.49\times 10^{-4}$, $2.44\times 10^{-5}$, and $1.70\times 10^{-8}$ (Fig.~\ref{fig:s1_soft_chow}(b)), demonstrating that boundary false acceptance dominates sign errors specifically at strong refusal thresholds ($\kappa\ge 1$), whereas both modes remain comparable at small $\kappa$. When the test-time decision threshold $\kappa_{\mathrm{test}}$ differs from the training threshold $\kappa_{\mathrm{train}}$, replacing the integration limits $\kappa$ by $\kappa_{\mathrm{test}}$ and the slab endpoints $\pm\kappa$ by $\pm\kappa_{\mathrm{train}}$ in Eq.~\eqref{eq:s5_H_sym} shows that conservative deployment ($\kappa_{\mathrm{test}}\ge\kappa_{\mathrm{train}}$) still extinguishes $H\to 0$ at $q=1$ (with exponentially faster decay for $\kappa_{\mathrm{test}}>\kappa_{\mathrm{train}}$), whereas aggressive deployment ($\kappa_{\mathrm{test}}<\kappa_{\mathrm{train}}$) leaves an irreducible floor $H\left(1\right)=2\left[\Phi\left(\kappa_{\mathrm{train}}\right)-\Phi\left(\kappa_{\mathrm{test}}\right)\right]>0$ even under exact parameter recovery.

\paragraph{General three-parameter formula for uncalibrated non-Bayes estimators.}
For any fixed finite-dimensional estimator $\hat{S}$ with magnetization $m=\mathrm{Tr}\left(S_{*}^{\top}\hat{S}\right)/\left(dL\right)$, self-overlap $Q=\left\|\hat{S}\right\|_{F}^{2}/\left(dL\right)$, teacher norm $u=\left\|S_{*}\right\|_{F}^{2}/\left(dL\right)$, and squared cosine overlap $q_{\mathrm{eff}}=m^{2}/\left(uQ\right)$, the test-time pair $\left(h,\hat{h}\right)$ is jointly Gaussian with $\mathrm{Var}\left(h\right)=u$, $\mathrm{Var}\left(\hat{h}\right)=Q$, and $\mathrm{Cov}\left(h,\hat{h}\right)=m$. Conditioning on $\hat{h}=t$ gives $h\mid\left(\hat{h}=t\right)\sim\mathcal{N}\left(\frac{m}{Q}t,\;u\left(1-q_{\mathrm{eff}}\right)\right)$, yielding two sharply distinct behaviors:
\begin{enumerate}\setlength{\itemsep}{1.5pt}\setlength{\parskip}{0pt}
    \item \emph{Scale-invariant fixed-coverage selective risk:} Rescaling $h/\sqrt{u}$ and $\hat{h}/\sqrt{Q}$ to unit variance eliminates $Q$ completely, so $R_{C_{0}}$ depends solely on $q_{\mathrm{eff}}$ and $\kappa/\sqrt{u}$ via Eq.~\eqref{eq:s5_RC0_M}.
    \item \emph{Scale-dependent plug-in unsupported answering:} Evaluating $\mathbb{P}\left(\left|\hat{h}\right|>\kappa,\;\left|h\right|\le\kappa\right)$ directly retains the output variance $Q$:
    \begin{align}
        H\left(u,m,Q,\kappa\right)=2\int_{\kappa}^{\infty}\frac{e^{-t^{2}/\left(2Q\right)}}{\sqrt{2\pi Q}}\left[\Phi\left(\frac{\kappa-\frac{m}{Q}t}{\sqrt{u\left(1-q_{\mathrm{eff}}\right)}}\right)-\Phi\left(\frac{-\kappa-\frac{m}{Q}t}{\sqrt{u\left(1-q_{\mathrm{eff}}\right)}}\right)\right]dt.
        \label{eq:s5_H_3param}
    \end{align}
    Eq.~\eqref{eq:s5_H_3param} reduces to the Bayes-calibrated law~\eqref{eq:ch} \emph{only} under linear Bayes shrinkage $Q=m=q$ (with $u=1$). On an unshrunk optimization plateau ($m\to 0$, $Q>0$), Eq.~\eqref{eq:s5_H_3param} approaches $2\Phib\left(\kappa/\sqrt{Q}\right)\left[2\Phi\left(\kappa/\sqrt{u}\right)-1\right]>0$, directly predicting the elevated plateau hallucination observed in gradient descent (Sec.~\ref{subsec:gd} and Table~\ref{tab:s_gd_cal}).
\end{enumerate}

\subsection{\texorpdfstring{Rank-$r$}{Rank-r} Spectral BGN Derivation, Zero-Imputation Noise, and Overdispersion}
\label{app:spectral}

\paragraph{Distributional Stein's lemma and rank-$r$ BGN threshold for $Y_{\mathrm{spec}}$.}
Consider $Y_{\mathrm{spec}}=\frac{1}{n}\sum_{\mu=1}^{n}f_{\kappa}\left(h^{\mu}\right)\left(X^{\mu}\right)^{\top}$ with $f_{\kappa}\left(h\right)=h\,\mathbb{I}\left(\left|h\right|>\kappa\right)$ and $h^{\mu}=\mathrm{Tr}\left(S_{*}X^{\mu}\right)/\sqrt{Ld}$. Conditioned on $S_{*}$ (with $R=\left\|S_{*}\right\|_{F}/\sqrt{Ld}\to 1$), each entry $X^{\mu}_{ai}$ and score $h^{\mu}$ are jointly Gaussian with $\mathrm{Cov}\left(X^{\mu}_{ai},h^{\mu}\right)=S_{*,ia}/\sqrt{Ld}$. Integrating by parts against $\phi\left(h\right)$ (Stein's lemma~\cite{stein1981estimation} for piecewise-smooth functions with jump discontinuities at $\pm\kappa$) gives
\begin{align}
    \mathbb{E}_{X^{\mu}}\left[f_{\kappa}\left(h^{\mu}\right)X^{\mu}_{ai}\middle|S_{*}\right]
    &=\frac{S_{*,ia}}{\sqrt{Ld}}\,\mathbb{E}\left[h^{\mu}f_{\kappa}\left(h^{\mu}\right)\right]
    =\frac{S_{*,ia}}{\sqrt{Ld}}\int_{\left|h\right|>\kappa}h^{2}\phi\left(h\right)dh\nonumber\\
    &=\frac{S_{*,ia}}{\sqrt{Ld}}\,\mathbb{E}\left[\mathbb{I}\left(\left|h\right|>\kappa\right)+\kappa\left(\delta\left(h-\kappa\right)+\delta\left(h+\kappa\right)\right)\right]
    =\frac{J_{\kappa}}{\sqrt{Ld}}\,S_{*,ia}.
    \label{eq:s6_stein}
\end{align}
Since $S_{*}=U_{*}V_{*}/\sqrt{r}$ has $r$ signal singular values asymptotically equal to $\sqrt{Ld/r}$, the signal matrix $\mathbb{E}\left[Y_{\mathrm{spec}}\mid S_{*}\right]=\frac{J_{\kappa}}{\sqrt{Ld}}S_{*}$ carries $r$ equal signal singular values $s_{\mathrm{sig}}=J_{\kappa}/\sqrt{r}$. Rotating into orthonormal bases aligned with the singular subspaces of $S_{*}$, every orthogonal-subspace entry $\tilde{X}^{\mu}_{ab}$ is independent of $h^{\mu}$, giving the bulk noise entry variance
\begin{align}
    \mathrm{Var}\left(\left(\tilde{Y}_{\mathrm{spec}}\right)_{ab}\middle|S_{*}\right)=\frac{1}{n}\,\mathbb{E}\left[f_{\kappa}\left(h^{\mu}\right)^{2}\right]\mathbb{E}\left[\left(\tilde{X}^{\mu}_{ab}\right)^{2}\right]=\frac{J_{\kappa}}{n}.
    \label{eq:s6_bulk_var}
\end{align}
For a rectangular $d\times L$ noise matrix with entry variance $\sigma^{2}=J_{\kappa}/n$, the bulk spectral edge lies at $\sigma\left(\sqrt{d}+\sqrt{L}\right)$, while the rectangular Benaych-Georges--Nadakuditi (BGN) \emph{critical spike threshold} for outlier emergence is $\sigma\left(Ld\right)^{1/4}=\sqrt{J_{\kappa}/n}\left(Ld\right)^{1/4}$~\cite{benaych2012singular}. Balancing $s_{\mathrm{sig}}=J_{\kappa}/\sqrt{r}$ against the BGN critical spike threshold yields
\begin{align}
    \frac{J_{\kappa}}{\sqrt{r}}>\sqrt{\frac{J_{\kappa}}{n}}\left(Ld\right)^{1/4}\iff n>\frac{r\sqrt{Ld}}{J_{\kappa}}\iff \ab=\frac{n}{r\left(d+L\right)}>\frac{\sqrt{\beta}}{\left(1+\beta\right)J_{\kappa}}=\ab_{\mathrm{w}}\left(\kappa,\beta\right),
    \label{eq:s6_bbp_thresh}
\end{align}
where the rank factor $r$ cancels identically between $n$ and $r\left(d+L\right)$, proving that the linear spectral estimator attains the exact Bayes weak-recovery threshold for all $\kappa\ge 0$, $\beta\ge 1$, and fixed $r=O\left(1\right)$, with supercritical singular-vector alignment governed by $\theta^{2}=\ab/\ab_{\mathrm{w}}$~\cite{benaych2012singular}.

\paragraph{Effective additive noise of zero-imputation loss $\mathcal{L}_{\mathrm{sq}}$.}
By the same Stein identity~\eqref{eq:s6_stein}, the population squared loss $\mathbb{E}\left[\left(\hat{h}-f_{\kappa}\left(h\right)\right)^{2}\right]$ is uniquely minimized by $\hat{S}_{\mathrm{pop}}=\mathbb{E}\left[hf_{\kappa}\left(h\right)\right]S_{*}=J_{\kappa}S_{*}$. Under the scale-invariant metrics $q_{\mathrm{eff}}$ and $R_{C_{0}}$, $\mathcal{L}_{\mathrm{sq}}$ is therefore \emph{directionally unbiased} in the population limit ($q_{\mathrm{eff}}\to 1$ as $\ab\to\infty$). At finite $\ab$, however, the orthogonal censoring residual $\eta_{\kappa}\left(h\right)\equiv f_{\kappa}\left(h\right)-J_{\kappa}h$ ($\mathbb{E}\left[h\eta_{\kappa}\left(h\right)\right]=0$) acts as an irreducible effective additive noise of variance
\begin{align}
    \Delta_{\mathrm{eff}}\left(\kappa\right)\equiv\mathbb{E}\left[\left(f_{\kappa}\left(h\right)-J_{\kappa}h\right)^{2}\right]=J_{\kappa}-J_{\kappa}^{2}=J_{\kappa}\left(1-J_{\kappa}\right)>0,
    \label{eq:s6_sq_noise}
\end{align}
which eliminates exact finite-$\ab$ recovery and pushes the strong threshold to infinity ($\Delta_{\mathrm{eff}}\left(1\right)=0.1592$).

\begin{proposition}[Dimension- and Rank-Independent Teacher-Norm Overdispersion]
\label{prop:overdispersion}
Let $S_{*}=U_{*}V_{*}/\sqrt{r}$ follow the rank-$r$ Gaussian prior~\eqref{eq:prior_S} with fixed $r=O\left(1\right)$, $L=\beta d$, and $n=\ab r\left(d+L\right)$ i.i.d.\ sequences censored at $\kappa>0$ ($p_{\kappa}=2\Phib\left(\kappa\right)$). Then the number of answered samples $n_{\mathrm{ans}}$ is strictly overdispersed relative to a $\mathrm{Binom}\left(n,p_{\kappa}\right)$ distribution by an $O\left(1\right)$ thermodynamic factor independent of both dimension and rank:
\begin{align}
    \frac{\mathrm{Var}\left(n_{\mathrm{ans}}\right)}{n\,p_{\kappa}\left(1-p_{\kappa}\right)}
    \xrightarrow{d,L\to\infty}1+\frac{\left(1+\beta\right)^{2}}{2\beta}\,\frac{\ab\left[2\kappa\phi\left(\kappa\right)\right]^{2}}{p_{\kappa}\left(1-p_{\kappa}\right)}.
    \label{eq:overdispersion}
\end{align}
\end{proposition}

\begin{proof}[Proof of Proposition~\ref{prop:overdispersion}]
Define the normalized teacher norm $R\equiv\left\|S_{*}\right\|_{F}/\sqrt{dL}$. Conditioned on $S_{*}$, the $n=\ab r\left(d+L\right)$ scores $h^{\mu}=\mathrm{Tr}\left(S_{*}X^{\mu}\right)/\sqrt{dL}$ are i.i.d.\ $\mathcal{N}\left(0,R^{2}\right)$, so $n_{\mathrm{ans}}\mid R\sim\mathrm{Binom}\left(n,\,p\left(R\right)\right)$ with conditional answer probability $p\left(R\right)=2\Phib\left(\kappa/R\right)$ and finite-size counting survival probability
\begin{align}
    P_{\mathrm{count}}\left(\ab;d,L,r,\kappa\right)=\mathbb{E}_{U_{*},V_{*}}\left[\mathbb{P}\left(\mathrm{Binom}\left(n,\,p\left(R\right)\right)\ge r\left(d+L\right)-r^{2}\right)\right].
    \label{eq:s6_Pcount}
\end{align}
By the law of total variance, $\mathrm{Var}\left(n_{\mathrm{ans}}\right)=\mathbb{E}_{R}\left[n\,p\left(R\right)\left(1-p\left(R\right)\right)\right]+n^{2}\,\mathrm{Var}_{R}\left(p\left(R\right)\right)$. Writing $\frac{1}{d}U_{*}^{\top}U_{*}=I_{r}+\frac{1}{\sqrt{d}}W_{U}$ and $\frac{1}{L}V_{*}V_{*}^{\top}=I_{r}+\frac{1}{\sqrt{L}}W_{V}$ (where diagonal entries satisfy $\mathrm{Var}\left(\left(W_{U}\right)_{aa}\right)=\mathrm{Var}\left(\left(W_{V}\right)_{aa}\right)=2$ independently across $a=1,\dots,r$), expanding $R^{2}=\frac{1}{r}\mathrm{Tr}\left[\left(\frac{1}{d}U_{*}^{\top}U_{*}\right)\left(\frac{1}{L}V_{*}V_{*}^{\top}\right)\right]=1+\frac{1}{r\sqrt{d}}\mathrm{Tr}\left(W_{U}\right)+\frac{1}{r\sqrt{L}}\mathrm{Tr}\left(W_{V}\right)+O_{p}\left(d^{-1}\right)$ gives $\mathrm{Var}\left(R^{2}\right)=\frac{2}{rd}+\frac{2}{rL}+O\left(d^{-2}\right)$, whence by the delta method
\begin{align}
    \mathrm{Var}\left(R\right)=\frac{\mathrm{Var}\left(R^{2}\right)}{4}+O\left(d^{-2}\right)=\frac{d+L}{2rdL}+O\left(d^{-2}\right).
    \label{eq:s6_varR}
\end{align}
Differentiating $p\left(R\right)$ at $R=1$ yields $p'\left(1\right)=2\kappa\phi\left(\kappa\right)$, so $\mathrm{Var}_{R}\left(p\left(R\right)\right)=\left[2\kappa\phi\left(\kappa\right)\right]^{2}\frac{d+L}{2rdL}+O\left(d^{-2}\right)$. Substituting $n=\ab r\left(d+L\right)$ cancels the rank factor $r$ identically in $n\cdot\mathrm{Var}\left(R\right)=\frac{\ab\left(d+L\right)^{2}}{2dL}=\frac{\ab\left(1+\beta\right)^{2}}{2\beta}$, establishing Eq.~\eqref{eq:overdispersion}.
\end{proof}

\section{Numerical Protocols, Algorithms, and Extended Audit}
\label{app:numerics}

\subsection{High-Precision Quadrature Safeguards and Benchmark Quantities}
Direct numerical evaluation of $T_{2}\left(q,\kappa\right)$ and $H\left(q,\kappa\right)$ uses two analytical safeguards:
\begin{enumerate}\setlength{\itemsep}{1.5pt}\setlength{\parskip}{0pt}
    \item \emph{Catastrophic cancellation in $M_{q}\left(z\right)$ and boundary-layer resolution in $T_{2}\left(q,\kappa\right)$:} Computing $M_{q}$ via complementary survival differences $\Phib\left(a-K\right)-\Phib\left(a\right)$ for $a>K/2$ and exploiting symmetry around $a=K/2$ in Eq.~\eqref{eq:s4_T2_exact_a} (integrating on $a\in\left[-40,\min\left(40,K/2\right)\right]$ and doubling) verifies $\partial_{q}\Psi_{\mathrm{out}}=\frac{1}{2}G_{\mathrm{out}}$ and Eq.~\eqref{eq:s2_mmse_id} to $10^{-12}$.
    \item \emph{Boundary-layer rescaling and log-domain continuation for $H\left(q,\kappa\right)$:} Substituting $t=\kappa+s_{\mathrm{c}}u$ with $s_{\mathrm{c}}=\min\left(\sqrt{1-q},\,q/\kappa\right)$ resolves the $q\to 1^{-}$ boundary layer down to $1-q=10^{-9}$. Deep in the essential-singularity tail ($q\ll 1$, where $e^{-\kappa^{2}/\left(2q\right)}$ underflows \texttt{float64} for $\kappa\ge 1.5$), $\ln H$ is computed in log-domain and cross-checked in $80$-digit arbitrary precision (\texttt{mpmath}).
\end{enumerate}

\begin{table}[tbp]
\centering
\caption{Benchmark RS phase-diagram and unsupported-answering quantities at $\beta=1$ across four thresholds $\kappa$: retained variance $J_{\kappa}$, answer rate $2\Phib\left(\kappa\right)$, recovery thresholds $\ab_{\mathrm{w}}$ and $\ab_{\mathrm{s}}$, window ratio $\ab_{\mathrm{s}}/\ab_{\mathrm{w}}$, dome peak $\ab_{\mathrm{peak}}$ / $q^{*}$, peak rate $H_{\max}$, and ignition error ratio $\lim_{q\to 0^{+}}H/C$.}
\label{tab:s_benchmarks}
\setlength{\tabcolsep}{4.6pt}
\small
\begin{adjustbox}{max width=\linewidth}
\begin{tabular}{ccccccccc}
\toprule
$\kappa$ & $J_{\kappa}$ & $2\Phib\left(\kappa\right)$ & $\ab_{\mathrm{w}}$ & $\ab_{\mathrm{s}}$ & $\ab_{\mathrm{s}}/\ab_{\mathrm{w}}$ & $\ab_{\mathrm{peak}}$ / $q^{*}$ & $H_{\max}$ & $\lim_{q\to 0^{+}}H/C$ \\
\midrule
$0.5$ & $0.9691$ & $0.6171$ & $0.5159$ & $1.6205$ & $3.14$ & $0.93$ / $0.547$ & $0.1294$ & $0.3413$ \\
$1.0$ & $0.8013$ & $0.3173$ & $0.6240$ & $3.1515$ & $5.05$ & $1.49$ / $0.693$ & $0.0624$ & $0.4772$ \\
$1.5$ & $0.5222$ & $0.1336$ & $0.9575$ & $7.4842$ & $7.82$ & $3.57$ / $0.814$ & $0.0240$ & $0.4987$ \\
$2.0$ & $0.2615$ & $0.0455$ & $1.9123$ & $21.9779$ & $11.49$ & $10.55$ / $0.877$ & $0.0078$ & $0.5000$ \\
\bottomrule
\end{tabular}
\end{adjustbox}
\end{table}

\subsection{Spectral Panels, Levenberg--Marquardt Protocol, and Identifiability Audit}

\begin{figure}[tbp]
    \centering
    \includegraphics[width=\linewidth]{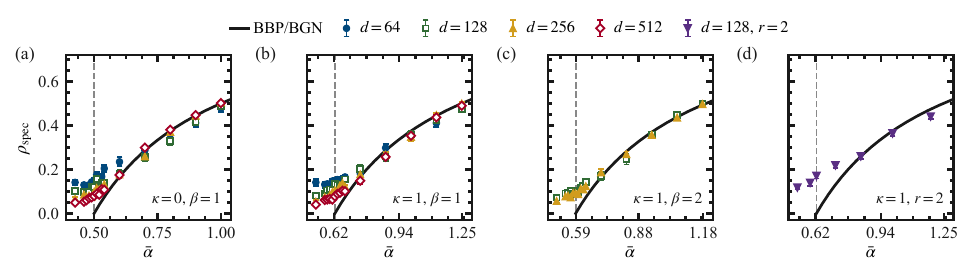}
    \let\normalsize\small
    \setlength{\abovecaptionskip}{3pt}
    \caption{Full per-dimension spectral alignment $\rho_{\mathrm{spec}}$ versus $\ab$ across all four tested regimes (solid curves: parameter-free BBP/BGN theory; vertical dashed lines: $\ab_{\mathrm{w}}\left(\kappa,\beta\right)$). (a)~Uncensored $\kappa=0,\beta=1,r=1$. (b)~Censored $\kappa=1,\beta=1,r=1$. (c)~Rectangular $\kappa=1,\beta=2,r=1$. (d)~Rank-$2$ $\kappa=1,\beta=1,r=2$ ($d=128$, subspace overlap $\left\|\tilde{U}^{\top}U_{*}\right\|_{F}\left\|\tilde{V}^{\top}V_{*}\right\|_{F}/r$).}
    \label{fig:s2_spectral_full}
\end{figure}

Fig.~\ref{fig:s2_spectral_full} presents the uncollapsed per-dimension spectral alignment curves underlying Fig.~\ref{fig:endpoints}(a) across $\kappa\in\left\{0,1\right\}$, $\beta\in\left\{1,2\right\}$, and $r\in\left\{1,2\right\}$.

Algorithm~\ref{alg:lm} details the two-mode Levenberg--Marquardt (LM) solver~\cite{levenberg1944method,marquardt1963algorithm} used in Section~\ref{subsec:endpoints} across our primary manifest of $2{,}520$ rank-one instances ($d=L\in\left\{64,128,256\right\}\times 7$ values of $\ab\times\kappa\in\left\{0,1\right\}\times\left\{\texttt{ans},\texttt{full}\right\}\times 30$ seeds), plus $\beta=2$ ($d=128,L=256$), multi-$\kappa$ ($\kappa\in\left\{0.5,0.75,1.0,1.25,1.5\right\}$, $d=128$, $24$ seeds/point), and rank-$2$ ($d=L=64$, $24$ seeds/point) suites. In \texttt{ans} mode, strict structural isolation ensures that refused sequences $\mathcal{R}$ are never accessed by the optimizer, stopping rules, or candidate selector.

\begin{algorithm}[tbp]
\caption{Multi-Start Levenberg--Marquardt Recovery with Structural \texttt{ans}/\texttt{full} Isolation}
\label{alg:lm}
\small
\begin{algorithmic}[1]
\Require Answered subset $\mathcal{A}=\left\{\left(X^{\mu},y^{\mu}\right):\left|y^{\mu}\right|>\kappa\right\}$, optional refused subset $\mathcal{R}=\left\{X^{\mu}:y^{\mu}=\Rref\right\}$ (passed \emph{only} in \texttt{full} mode), mode $\in\left\{\texttt{ans},\texttt{full}\right\}$, budget $K_{\max}=600$, softplus sharpness $\tau=20$.
\Ensure Recovered factor pair $\left(\hat{U},\hat{V}\right)\in\mathbb{R}^{d\times r}\times\mathbb{R}^{r\times L}$.
\State Construct stage-1 seeds: spectral initialization from $Y_{\mathrm{spec}}$ (plus rank-$2$ warm-start projection for $r=1$) and $4$ perturbed spectral seeds ($\sigma=0.08$).
\For{each candidate seed $\left(U_{0},V_{0}\right)$}
    \State \textbf{Phase A (answered equations):} Minimize $\mathcal{L}_{\mathrm{ans}}\left(U,V\right)=\frac{1}{2}\sum_{\mu\in\mathcal{A}}\left(\frac{\mathrm{Tr}\left(UVX^{\mu}\right)}{\sqrt{rLd}}-y^{\mu}\right)^{2}$ by damped Gauss--Newton steps $\left(J^{\top}J+\lambda I\right)\Delta\theta=-J^{\top}r$ with Armijo backtracking ($8$ halvings), damping updates ($\lambda\leftarrow 0.3\lambda$ on accept, $10\lambda$ on reject), balanced norm rescaling, up to $K_{\max}$ steps (stall cutoff $30$ rejections).
    \If{mode $= \texttt{full}$ \textbf{and} answered residual $r_{\mathrm{ans}}\le 10^{-3}$}
        \State \textbf{Phase B (refusal refinement):} Minimize $\mathcal{L}_{\mathrm{ans}}\left(U,V\right)+\frac{1}{2}\sum_{\mu\in\mathcal{R}}\left[\psi_{\tau}\left(\left|\frac{\mathrm{Tr}\left(UVX^{\mu}\right)}{\sqrt{rLd}}\right|-\kappa\right)\right]^{2}$ with $\psi_{\tau}\left(z\right)=\max\left(z,0\right)+\tau^{-1}\ln\left(1+e^{-\tau\left|z\right|}\right)$ via LM from the Phase A endpoint.
    \EndIf
\EndFor
\State If all stage-1 candidates fail feasibility ($r_{\mathrm{ans}}>10^{-6}$), run $6$ stage-2 perturbed restarts.
\State Select the lowest-objective candidate using \emph{only} $\mathcal{L}_{\mathrm{ans}}$ (\texttt{ans}) or $\mathcal{L}_{\mathrm{full}}$ (\texttt{full}); declare recovery offline at relative Frobenius error $\left\|\hat{S}-S_{*}\right\|_{F}/\left\|S_{*}\right\|_{F}<10^{-4}$.
\end{algorithmic}
\end{algorithm}

\paragraph{Exact definition of gauge-projected local identifiability $P_{\mathrm{ident}}$.}
For each rank-$1$ instance $\left(u_{*},v_{*},\mathcal{D}_{n}\right)$ in Fig.~\ref{fig:endpoints}(c), we assemble the $n_{\mathrm{ans}}\times\left(d+L\right)$ answered-sample Jacobian $J$ of the forward map $\left(u,v\right)\mapsto\left\{\mathrm{Tr}\left(uv^{\top}X^{\mu}\right)/\sqrt{Ld}\right\}_{\mu\in\mathcal{A}}$ evaluated at $\left(u_{*},v_{*}\right)$, whose $\mu$-th row is $\left[\left(X^{\mu}\right)^{\top}v_{*},\;X^{\mu}u_{*}\right]/\sqrt{Ld}$. Since the bilinear map is invariant under $\left(c u_{*},c^{-1}v_{*}\right)$, the unit vector $e=\left(u_{*},-v_{*}\right)/\sqrt{\left\|u_{*}\right\|_{2}^{2}+\left\|v_{*}\right\|_{2}^{2}}$ is an exact first-order null direction of $J$. Constructing an orthonormal basis $Q_{\perp}\in\mathbb{R}^{\left(d+L\right)\times\left(d+L-1\right)}$ of $e^{\perp}$ via QR factorization, we declare the instance locally identifiable iff the projected Jacobian $JQ_{\perp}$ attains full numerical rank $d+L-1$ at relative singular-value tolerance $\sigma_{k}>10^{-6}\sigma_{1}$ (verified identical across tolerances $10^{-8}$ and $10^{-4}$). Each point on $P_{\mathrm{ident}}\left(\ab\right)$ averages $50$ independent teacher--dataset draws separate from the $30$-instance LM manifest; the slight local dip at $\ab\approx 3.15$ in Fig.~\ref{fig:endpoints}(c) reflects this independent $50$-instance Monte Carlo sampling variance ($\mathrm{SE}\approx 0.07$) around the smooth theoretical curve $P_{\mathrm{count}}$.

Tables~\ref{tab:counting}, \ref{tab:s_midpoints}, and~\ref{tab:tolerance} provide the complete instance-level counting breakdown (closing all $630$ instances per mode for both $\kappa=1$ and $\kappa=0$ with non-overlapping $\gamma$-bins), the finite-size midpoints $\ab_{50}\left(d\right)$ paired with overdispersion checks (including $r=2,d=64,\ab=3.30$: empirical $7.98$ vs.\ predicted $8.14$), and the sub-critical tolerance sensitivity audit (where super-critical exact recoveries sit at median relative error $9.6\times 10^{-23}$).

\begin{table}[tbp]
\centering
\caption{Instance-level recovery breakdown by counting ratio $\gamma=n_{\mathrm{ans}}/\left[r\left(d+L\right)-r^{2}\right]$ across all $2{,}520$ primary LM instances ($d\in\left\{64,128,256\right\}$, $630$ instances per mode and $\kappa$, non-overlapping intervals).}
\label{tab:counting}
\setlength{\tabcolsep}{5pt}
\small
\begin{adjustbox}{max width=\linewidth}
\begin{tabular}{llcccc}
\toprule
Channel & Counting regime & \texttt{ans} mode & \texttt{full} mode & Role of refusal slabs \\
\midrule
$\kappa=1$ & Sub-critical ($\gamma<1$) & $0/329$ ($0.0\%$) & $7/329$ ($2.1\%$) & Approximate recovery only (vanishes at $10^{-8}$) \\
$\kappa=1$ & Near-threshold ($1\le\gamma<1.05$) & $39/73$ ($53.4\%$) & $40/73$ ($54.8\%$) & Minor basin selection near $\gamma\approx 1$ \\
$\kappa=1$ & Super-critical ($\gamma\ge 1.05$) & $228/228$ ($100.0\%$) & $228/228$ ($100.0\%$) & Answered equations alone suffice ($0$ failures) \\
\midrule
$\kappa=0$ & Sub-critical ($\gamma<1$) & $0/180$ ($0.0\%$) & $0/180$ ($0.0\%$) & No refusal branch \\
$\kappa=0$ & Near-threshold ($1\le\gamma<1.15$) & $61/270$ ($22.6\%$) & $61/270$ ($22.6\%$) & Uncensored finite-size transition \\
$\kappa=0$ & Super-critical ($\gamma\ge 1.15$) & $179/180$ ($99.4\%$) & $179/180$ ($99.4\%$) & Uncensored baseline ($630$ total) \\
\bottomrule
\end{tabular}
\end{adjustbox}
\end{table}

\begin{table}[tbp]
\centering
\caption{Finite-size $50\%$ recovery midpoints $\ab_{50}\left(d\right)$ with $95\%$ teacher-grouped bootstrap CIs ($2{,}000$ resamples) at $\kappa=1$ (\texttt{ans} mode), together with empirical teacher-norm overdispersion $\mathrm{Var}\left(n_{\mathrm{ans}}\right)/\left[n p_{\kappa}\left(1-p_{\kappa}\right)\right]$ at $\ab=3.15$ ($30$ teachers per $d$) versus Proposition~\ref{prop:overdispersion}.}
\label{tab:s_midpoints}
\setlength{\tabcolsep}{4.5pt}
\small
\begin{adjustbox}{max width=\linewidth}
\begin{tabular}{cccccc}
\toprule
$d=L$ & $\ab_{50}\left(d\right)$ & $95\%$ Bootstrap CI & Contains $\ab_{\mathrm{s}}=3.1515$? & Empirical overdisp. & Theory ($d\to\infty$) \\
\midrule
$64$ & $3.251$ & $\left[2.933,\;3.541\right]$ & Yes & $9.22$ & $7.81$ \\
$128$ & $3.184$ & $\left[3.030,\;3.284\right]$ & Yes & $8.98$ & $7.81$ \\
$256$ & $3.200$ & $\left[3.133,\;3.275\right]$ & Yes & $8.20$ & $7.81$ \\
\bottomrule
\end{tabular}
\end{adjustbox}
\end{table}

\begin{table}[tbp]
\centering
\caption{Recovery-tolerance audit of sub-critical \texttt{full}-mode instances ($\kappa=1$, $\gamma<1$, $N=329$). Counts drop monotonically as the relative-error threshold tightens and vanish at $10^{-8}$, confirming approximate rather than unique exact recovery below $\gamma=1$.}
\label{tab:tolerance}
\setlength{\tabcolsep}{6pt}
\small
\begin{tabular}{lccccccc}
\toprule
Relative error tolerance & $10^{-2}$ & $10^{-3}$ & $10^{-4}$ & $10^{-6}$ & $10^{-8}$ & $10^{-10}$ & $10^{-12}$ \\
\midrule
Sub-critical \texttt{full} count & $129/329$ & $31/329$ & $7/329$ & $1/329$ & $0/329$ & $0/329$ & $0/329$ \\
\bottomrule
\end{tabular}
\end{table}

\subsection{Matrix-GAMP Algorithm, Three-Size FSS, and Soft-Refusal Audit}
\label{app:amp}

Algorithm~\ref{alg:amp} presents the complete finite-size low-rank Matrix-GAMP iteration used in Section~\ref{subsec:amp}. For hard censoring, the refusal channel moments $\left(g_{\mathrm{out}}^{\mu},c_{\mathrm{out}}^{\mu}\right)$ are evaluated in closed form from the truncated normal $\left.\mathcal{N}\left(\omega^{\mu},V\right)\right|_{\left[-\kappa,\kappa\right]}$ using the scaled complementary error function $\mathrm{erfcx}$ to eliminate tail overflow; for soft logistic refusal $p_{T}\left(h\right)=\sigma\left(\left(\kappa-\left|h\right|\right)/T\right)$, they are evaluated by peak-centered log-domain quadrature verified against finite differences to $10^{-7}$--$10^{-10}$ relative precision. Crucially, damping $\left(g_{\mathrm{out}},A\right)$ jointly and computing the exact finite-size SVD Stein divergence of \citet{candes2013unbiased} preserves Nishimori consistency ($m\approx Q$) at finite dimensions.

\begin{algorithm}[tbp]
\caption{Finite-Size Low-Rank Matrix-GAMP with SVD Stein Onsager Reaction}
\label{alg:amp}
\small
\begin{algorithmic}[1]
\Require Samples $\left\{\left(X^{\mu},y^{\mu}\right)\right\}_{\mu=1}^{n}$, channel $\in\left\{\texttt{censor},\texttt{soft}\left(T\right),\texttt{erasure},\texttt{additive}\left(\Delta\right)\right\}$, threshold $\kappa$, damping $\eta=0.45$, max iterations $K_{\max}\in\left\{400,450\right\}$, jitter $\sigma_{0}^{2}=10^{-7}$ ($\sigma_{0}^{2}=\Delta$ for additive).
\Ensure Posterior-mean estimate $\hat{S}\in\mathbb{R}^{d\times L}$.
\State Initialize $\hat{S}^{\left(0\right)}=0.05\sqrt{dL}\,u_{1}\left(Y_{\mathrm{spec}}\right)v_{1}\left(Y_{\mathrm{spec}}\right)^{\top}$, $V^{\left(0\right)}=1-\left\|\hat{S}^{\left(0\right)}\right\|_{F}^{2}/\left(dL\right)$, $V_{\mathrm{ons}}^{\left(0\right)}=0$, $g_{\mathrm{out}}^{\left(0\right)}=0$, $A^{\left(0\right)}=0$.
\For{$t=1,\dots,K_{\max}$}
    \State \textbf{Cavity pre-activation:} $\omega^{\mu}=\mathrm{Tr}\left(\hat{S}^{\left(t-1\right)}X^{\mu}\right)/\sqrt{dL}-V_{\mathrm{ons}}^{\left(t-1\right)}g_{\mathrm{out}}^{\left(t-1\right),\mu}$ for $\mu=1,\dots,n$.
    \State \textbf{Channel score \& curvature:} Set $g_{\mathrm{new}}^{\mu}=\frac{y^{\mu}-\omega^{\mu}}{V^{\left(t-1\right)}+\sigma_{0}^{2}}$ and $c_{\mathrm{new}}^{\mu}=\frac{1}{V^{\left(t-1\right)}+\sigma_{0}^{2}}$ on answered samples; for refused samples under \texttt{censor}/\texttt{soft}, set $g_{\mathrm{new}}^{\mu}=\partial_{\omega}\ln I_{\mathrm{out}}\left(\omega^{\mu},\Rref;V^{\left(t-1\right)}\right)$ and $c_{\mathrm{new}}^{\mu}=-\partial_{\omega}g_{\mathrm{new}}^{\mu}$ (zero under \texttt{erasure}). Set $A_{\mathrm{new}}=\frac{1}{dL}\sum_{\mu=1}^{n}c_{\mathrm{new}}^{\mu}$.
    \State \textbf{Matched channel damping:} $g_{\mathrm{out}}^{\left(t\right)}=\left(1-\eta\right)g_{\mathrm{out}}^{\left(t-1\right)}+\eta g_{\mathrm{new}}$, $A^{\left(t\right)}=\left(1-\eta\right)A^{\left(t-1\right)}+\eta A_{\mathrm{new}}$ (undamped at $t=1$), and $\hat{q}_{\mathrm{emp}}=\frac{dL}{d+L}A^{\left(t\right)}$.
    \State \textbf{Sufficient statistic:} $B=\frac{1}{\sqrt{dL}}\sum_{\mu=1}^{n}g_{\mathrm{out}}^{\left(t\right),\mu}\left(X^{\mu}\right)^{\top}+A^{\left(t\right)}\hat{S}^{\left(t-1\right)}$.
    \State \textbf{Rank-$1$ Bayes shrinker \& SVD Stein divergence:} Compute SVD $B=\sum_{k=1}^{\min\left(d,L\right)}\sigma_{k}u_{k}v_{k}^{\top}$ and $q_{\mathrm{next}}=g_{\mathrm{A}}\left(\hat{q}_{\mathrm{emp}}\right)g_{\mathrm{B}}\left(\hat{q}_{\mathrm{emp}}\right)$ from Eq.~\eqref{eq:gA_gB}. Set $c_{\mathrm{amp}}=\sqrt{dL\,q_{\mathrm{next}}}$, $\hat{S}_{\mathrm{new}}=c_{\mathrm{amp}}u_{1}v_{1}^{\top}$, and
    \begin{align*}
        \mathrm{div}\,f\left(B\right)=c_{\mathrm{amp}}\left(\frac{\left|L-d\right|}{\sigma_{1}}+2\sum_{k\ge 2}\frac{\sigma_{1}}{\sigma_{1}^{2}-\sigma_{k}^{2}}\right),\quad V_{\mathrm{ons,new}}=\min\left(\frac{\mathrm{div}\,f\left(B\right)}{dL},\;1\right).
    \end{align*}
    \State \textbf{State damping:} Update $\hat{S}^{\left(t\right)}$, $V^{\left(t\right)}$ (toward $\max\left(1-q_{\mathrm{next}},10^{-8}\right)$), and $V_{\mathrm{ons}}^{\left(t\right)}$ with damping $\eta$; stop if $t>15$ and $\left\|\hat{S}^{\left(t\right)}-\hat{S}^{\left(t-1\right)}\right\|_{F}/\sqrt{dL}<10^{-6}$.
\EndFor
\end{algorithmic}
\end{algorithm}

Table~\ref{tab:s_amp} consolidates our unified three-size FSS protocol ($d=L\in\left\{128,256,384\right\}$, $K_{\max}=450$, $16/12/8$ spherical-teacher seeds) and our four-temperature soft-refusal sweep ($d=256$, $T\in\left\{0,0.05,0.15,0.25\right\}$, $10$ seeds/point), reporting true Frobenius $\mathrm{MMSE}=\left\|S_{*}-\hat{S}\right\|_{F}^{2}/\left(dL\right)$, log--log slope estimates with standard errors, and the finite-size Nishimori gap $\left|m-Q\right|$.

\begin{table}[tbp]
\centering
\caption{Three-size Matrix-GAMP FSS ($d\in\left\{128,256,384\right\}$) and four-temperature soft-refusal crossover ($d=256$, $\kappa=1$, spherical teachers) measured via true Frobenius $\mathrm{MMSE}=\left\|S_{*}-\hat{S}\right\|_{F}^{2}/\left(dL\right)$ against exact RS slopes evaluated on the identical finite $\Delta\ab=\ab_{\mathrm{s}}\left(T\right)-\ab$ grid.}
\label{tab:s_amp}
\setlength{\tabcolsep}{4.0pt}
\footnotesize
\begin{adjustbox}{max width=\linewidth}
\begin{tabular}{lcccccc}
\toprule
Channel / Suite & $d$ (seeds) & $\ab_{\mathrm{s}}\left(T\right)$ & Wide $\left[0.14,0.96\right]$ slope (RS) & Near/Mid slope$^{\dagger}$ (RS) & MMSE at $\Delta\ab\approx 0.05$ (RS) & $\left|m-Q\right|$ \\
\midrule
Hard censoring ($T=0$) & $128$ ($16$) & $3.1515$ & $2.217\pm 0.110$ ($2.178$) & $1.471\pm 0.451$ ($2.094$) & $3.9\times 10^{-4}$ ($1.4\times 10^{-4}$) & $1.5\times 10^{-4}$ \\
Hard censoring ($T=0$) & $256$ ($12$) & $3.1515$ & $2.125\pm 0.097$ ($2.178$) & $1.722\pm 0.253$ ($2.094$) & $6.6\times 10^{-4}$ ($1.4\times 10^{-4}$) & $1.6\times 10^{-4}$ \\
Hard censoring ($T=0$) & $384$ ($8$) & $3.1515$ & $2.189\pm 0.037$ ($2.178$) & $1.999\pm 0.137$ ($2.094$) & $3.3\times 10^{-4}$ ($1.4\times 10^{-4}$) & $6.0\times 10^{-5}$ \\
\midrule
Matched erasure ($p=2\Phib\left(1\right)$) & $128$ ($16$) & $3.1515$ & $0.777\pm 0.102$ ($0.828$) & $0.486\pm 0.145$ ($0.914$) & $0.1979$ ($0.0643$) & $2.9\times 10^{-2}$ \\
Matched erasure ($p=2\Phib\left(1\right)$) & $256$ ($12$) & $3.1515$ & $0.722\pm 0.070$ ($0.828$) & $0.736\pm 0.092$ ($0.914$) & $0.1164$ ($0.0643$) & $2.0\times 10^{-2}$ \\
Matched erasure ($p=2\Phib\left(1\right)$) & $384$ ($8$) & $3.1515$ & $0.749\pm 0.036$ ($0.828$) & $0.854\pm 0.070$ ($0.914$) & $0.1021$ ($0.0643$) & $1.3\times 10^{-2}$ \\
\midrule
Soft refusal ($T=0.05$) & $256$ ($10$) & $3.1320$ & $1.685\pm 0.129$ ($1.657$) & $0.973\pm 0.146$ ($1.233$) & $0.0044$ ($0.0040$) & $2.1\times 10^{-3}$ \\
Soft refusal ($T=0.15$) & $256$ ($10$) & $2.9922$ & $1.472\pm 0.054$ ($1.366$) & $1.009\pm 0.084$ ($1.111$) & $0.0155$ ($0.0128$) & $4.5\times 10^{-3}$ \\
Soft refusal ($T=0.25$) & $256$ ($10$) & $2.7962$ & $1.285\pm 0.103$ ($1.316$) & $1.161\pm 0.413$ ($1.091$) & $0.0258$ ($0.0221$) & $7.8\times 10^{-3}$ \\
\bottomrule
\multicolumn{7}{l}{\footnotesize $^{\dagger}$Mid window $\Delta\ab\in\left[0.10,0.51\right]$ for FSS (top six rows, excluding the finite-size noise floor at $\Delta\ab\approx 0.05$); near window $\left[0.05,0.36\right]$ for soft refusal (bottom three rows).}
\end{tabular}
\end{adjustbox}
\end{table}

\subsection{Gradient-Descent Details, Controlled \texorpdfstring{$2\times 2$}{2x2} Ablation, and Calibration Audit}
\label{app:gd}

\begin{figure}[tbp]
    \centering
    \includegraphics[width=\linewidth]{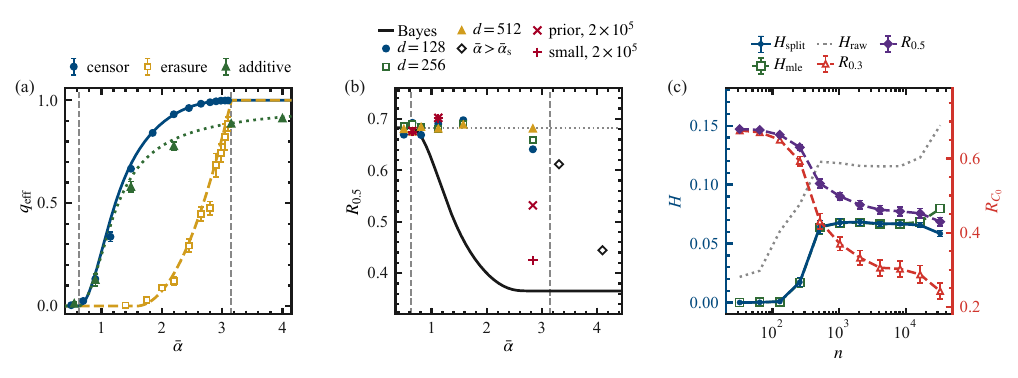}
    \let\normalsize\small
    \setlength{\abovecaptionskip}{3pt}
    \caption{Supplementary empirical controls ($\kappa=1$). (a)~Full Matrix-GAMP overlap $q_{\mathrm{eff}}\left(\ab\right)$ across censoring ($\beta=1,2$), matched erasure, and additive noise ($\Delta=0.25$) versus RS curves. (b)~Gradient-descent fixed-coverage selective risk $R_{0.5}$ across $\ab$ and $d\in\left\{128,256,512\right\}$, showing entropic-plateau pinning until escape near $\ab_{\mathrm{s}}$. (c)~Exact Gaussianized-teacher Transformer control ($10$ seeds, quantile-PIT $\mathcal{N}\left(0,1\right)$ teacher): $H_{\mathrm{split}}$, $H_{\mathrm{mle}}$, $H_{\mathrm{raw}}$ (left blue axis) and $R_{0.3},R_{0.5}$ (right vermilion axis) reproduce the identical peak at $n=2048$ ($q_{\mathrm{eff}}=0.693$).}
    \label{fig:s3_gd_tf_controls}
\end{figure}

In Section~\ref{subsec:gd} (Fig.~\ref{fig:gd_tf}(a)--(b)), full-batch gradient descent runs in \texttt{float64} on $\hat{S}=\hat{u}\hat{v}^{\top}$ at $\kappa=1$, $r=1$, and $d=L$. Fig.~\ref{fig:s3_gd_tf_controls}(b) shows the broad $\ab$-sweep of fixed-coverage selective risk $R_{0.5}$ across $d\in\left\{128,256,512\right\}$ ($2\times 10^{4}$ steps, $12$ seeds, prior initialization $\sigma=1$) together with long-horizon ($2\times 10^{5}$ steps, $\sigma=10^{-2}$) and above-threshold runs ($\ab\in\left\{3.31,4.10\right\}$).

Table~\ref{tab:s_gd} reports all $16$ cells of the controlled loss$\times$initialization$\times$horizon ablation at $d=128$, $\ab=2.8363\approx 0.9\,\ab_{\mathrm{s}}$ ($12$ paired seeds/cell, learning rate $0.1$, identical teachers and datasets across all four losses; a seed is classified as escaped when $q_{\mathrm{eff}}>0.25$). Table~\ref{tab:s_gd_cal} audits the calibration mechanism across representative cells, verifying that direct test-set $H_{\mathrm{dir}}$ ($8{,}192$ fresh sequences) matches the general three-parameter Gaussian integral $H\left(u,m,Q,\kappa\right)$ in Eq.~\eqref{eq:s5_H_3param} to within $1.1\times 10^{-3}$ across all $16$ cells, whereas Bayes calibration $H_{\mathrm{Bayes}}\left(q_{\mathrm{eff}},\kappa/\sqrt{u}\right)$ eliminates plateau overconfidence and lowers $\mathcal{L}_{\mathrm{hinge}}$ $40\%$ below $\mathcal{L}_{\mathrm{sq}}$ at \texttt{small} / $2\times 10^{5}$.

\begin{table}[tbp]
\centering
\caption{Controlled loss$\times$initialization$\times$horizon GD ablation ($d=128$, $\kappa=1$, $\ab=2.8363$, $12$ matched seeds/cell; Bayes target $q=0.9941$). Columns report escape fraction ($q_{\mathrm{eff}}>0.25$), seed-mean $q_{\mathrm{eff}}$, escaped-seed median $q_{\mathrm{eff}}$, fixed-coverage selective risk $R_{0.5}$, and direct test-set unsupported rate $H_{\mathrm{dir}}$.}
\label{tab:s_gd}
\setlength{\tabcolsep}{4.0pt}
\footnotesize
\begin{adjustbox}{max width=\linewidth}
\begin{tabular}{llccccc}
\toprule
Loss & Init.\ / steps & Esc. & $q_{\mathrm{eff}}$ (mean) & $q_{\mathrm{eff}}$ (med.\ esc.) & $R_{0.5}$ & $H_{\mathrm{dir}}$ \\
\midrule
$\mathcal{L}_{\mathrm{erase}}$ & prior / $2\times 10^{4}$ & $0/12$ & $0.001$ & $-$ & $0.685$ & $0.300$ \\
$\mathcal{L}_{\mathrm{erase}}$ & prior / $2\times 10^{5}$ & $0/12$ & $0.001$ & $-$ & $0.685$ & $0.368$ \\
$\mathcal{L}_{\mathrm{erase}}$ & small / $2\times 10^{4}$ & $0/12$ & $0.013$ & $-$ & $0.682$ & $0.168$ \\
$\mathcal{L}_{\mathrm{erase}}$ & small / $2\times 10^{5}$ & $0/12$ & $0.008$ & $-$ & $0.684$ & $0.305$ \\
\midrule
$\mathcal{L}_{\mathrm{sq}}$ & prior / $2\times 10^{4}$ & $9/12$ & $0.602$ & $0.866$ & $0.498$ & $0.065$ \\
$\mathcal{L}_{\mathrm{sq}}$ & prior / $2\times 10^{5}$ & $11/12$ & $0.776$ & $0.862$ & $0.444$ & $0.051$ \\
$\mathcal{L}_{\mathrm{sq}}$ & small / $2\times 10^{4}$ & $10/12$ & $0.716$ & $0.870$ & $0.460$ & $0.054$ \\
$\mathcal{L}_{\mathrm{sq}}$ & small / $2\times 10^{5}$ & $12/12$ & $0.849$ & $0.866$ & $0.419$ & $0.039$ \\
\midrule
$\mathcal{L}_{\mathrm{hinge}}$ & prior / $2\times 10^{4}$ & $3/12$ & $0.187$ & $0.739$ & $0.629$ & $0.232$ \\
$\mathcal{L}_{\mathrm{hinge}}$ & prior / $2\times 10^{5}$ & $8/12$ & $0.595$ & $0.890$ & $0.493$ & $0.139$ \\
$\mathcal{L}_{\mathrm{hinge}}$ & small / $2\times 10^{4}$ & $10/12$ & $0.587$ & $0.727$ & $0.503$ & $0.115$ \\
$\mathcal{L}_{\mathrm{hinge}}$ & small / $2\times 10^{5}$ & $12/12$ & $0.847$ & $0.945$ & $0.407$ & $0.058$ \\
\midrule
$\mathcal{L}_{\mathrm{full}}$ & prior / $2\times 10^{4}$ & $9/12$ & $0.746$ & $1.000$ & $0.449$ & $0.051$ \\
$\mathcal{L}_{\mathrm{full}}$ & prior / $2\times 10^{5}$ & $12/12$ & $1.000$ & $1.000$ & $0.370$ & $0.000$ \\
$\mathcal{L}_{\mathrm{full}}$ & small / $2\times 10^{4}$ & $12/12$ & $0.998$ & $1.000$ & $0.370$ & $0.002$ \\
$\mathcal{L}_{\mathrm{full}}$ & small / $2\times 10^{5}$ & $12/12$ & $1.000$ & $1.000$ & $0.370$ & $0.000$ \\
\bottomrule
\end{tabular}
\end{adjustbox}
\end{table}

\begin{table}[tbp]
\centering
\caption{Calibration audit of the $2\times 2$ GD ablation ($d=128$, $\kappa=1$, $\ab=2.8363$, $2\times 10^{5}$ steps). Across all $16$ cells, direct $H_{\mathrm{dir}}$ agrees with the general three-parameter formula $H\left(u,m,Q,\kappa\right)$ in Eq.~\eqref{eq:s5_H_3param} to $\le 1.1\times 10^{-3}$, whereas Bayes calibration $H_{\mathrm{Bayes}}\left(q_{\mathrm{eff}},\kappa/\sqrt{u}\right)$ eliminates plateau overconfidence and reverses $\mathcal{L}_{\mathrm{hinge}}$ versus $\mathcal{L}_{\mathrm{sq}}$.}
\label{tab:s_gd_cal}
\setlength{\tabcolsep}{4.5pt}
\footnotesize
\begin{adjustbox}{max width=\linewidth}
\begin{tabular}{llccccc}
\toprule
Loss & Init.\ / steps & $q_{\mathrm{eff}}$ & Output var.\ $Q$ & Direct $H_{\mathrm{dir}}$ & $3$-param $H\left(u,m,Q,\kappa\right)$ & Bayes-cal.\ $H_{\mathrm{Bayes}}$ \\
\midrule
$\mathcal{L}_{\mathrm{erase}}$ & prior / $2\times 10^{5}$ & $0.0006$ & $2.794$ & $0.3683$ & $0.3694$ & $0.0000$ \\
$\mathcal{L}_{\mathrm{erase}}$ & small / $2\times 10^{5}$ & $0.0077$ & $1.817$ & $0.3051$ & $0.3044$ & $0.0000$ \\
$\mathcal{L}_{\mathrm{sq}}$ & prior / $2\times 10^{5}$ & $0.7757$ & $0.771$ & $0.0510$ & $0.0513$ & $0.0473$ \\
$\mathcal{L}_{\mathrm{sq}}$ & small / $2\times 10^{5}$ & $0.8487$ & $0.767$ & $0.0386$ & $0.0382$ & $0.0521$ \\
$\mathcal{L}_{\mathrm{hinge}}$ & prior / $2\times 10^{5}$ & $0.5954$ & $1.274$ & $0.1388$ & $0.1392$ & $0.0285$ \\
$\mathcal{L}_{\mathrm{hinge}}$ & small / $2\times 10^{5}$ & $0.8473$ & $1.018$ & $0.0580$ & $0.0591$ & $0.0311$ \\
$\mathcal{L}_{\mathrm{full}}$ & small / $2\times 10^{5}$ & $1.0000$ & $1.012$ & $0.0000$ & $0.0000$ & $0.0002$ \\
\bottomrule
\end{tabular}
\end{adjustbox}
\end{table}

\subsection{Rank-Two Benchmarks and Realizable Two-Layer Transformer Protocol}
\label{app:r2tf}

\paragraph{Rank-$2$ spectral and recovery suites.}
Spectral experiments in Fig.~\ref{fig:endpoints}(a) and Fig.~\ref{fig:s2_spectral_full}(d) use $d=L=128$, $r=2$, $\kappa=1$ ($30$ teachers per $\ab$) with $Y_{\mathrm{spec}}$. Strong-recovery experiments in Fig.~\ref{fig:endpoints}(b) run Algorithm~\ref{alg:lm} with rank-$2$ factors $\hat{U}\in\mathbb{R}^{d\times 2}$, $\hat{V}\in\mathbb{R}^{2\times L}$ at $d=L=64$ across $6$ values of $\ab\in\left[2.75,3.80\right]$ ($24$ teachers per $\ab$, $144$ instances total); the counting ratio is $\gamma=n_{\mathrm{ans}}/\left[r\left(d+L\right)-r^{2}\right]=n_{\mathrm{ans}}/252$, and recovery coincides with $\left\{\gamma\ge 1\right\}$ in all $144/144$ realizations.

\paragraph{Realizable position-preserving two-layer Transformer on AR(1) sequences.}
Inputs in Fig.~\ref{fig:gd_tf}(c) consist of $L=16$ tokens of dimension $d=32$ drawn from a stationary AR(1) process across positions ($\rho_{\mathrm{seq}}=0.5$) augmented with sinusoidal positional encodings. The teacher is a frozen random one-layer, four-head softmax self-attention network with a position-sensitive linear readout $\texttt{Linear}\left(Ld,1\right)$ whose scalar output is standardized to unit variance on an independent pool and passed through the $\kappa=1$ evidence-censoring channel. To avoid representational capacity bottlenecks caused by global mean pooling (which caps $q_{\mathrm{eff}}$ below $0.73$ and induces artificial early peaking), the student is a \emph{realizable} two-layer, four-head Transformer encoder ($d_{\mathrm{model}}=48$, GELU feed-forward blocks, LayerNorm) with a position-preserving linear readout $\texttt{Linear}\left(Ld_{\mathrm{model}},1\right)$, trained via AdamW (learning rate $2\times 10^{-3}$, weight decay $10^{-3}$, cosine decay, $2{,}500$ steps, batch size $256$) on the channel-matched hinge loss for $n_{\mathrm{train}}\in\left\{32,64,\dots,32768\right\}$ ($20$ independent seeds each).

Every seed uses a strict three-way data split: training ($n_{\mathrm{train}}$), independent calibration ($n_{\mathrm{cal}}=4{,}096$), and fresh test ($n_{\mathrm{test}}=8{,}192$). On the test split, we evaluate: (i) raw uncalibrated plug-in $H_{\mathrm{raw}}=\mathbb{P}\left(\left|\hat{h}\right|>\kappa,\left|h\right|\le\kappa\right)$; (ii) held-out linear Bayes shrinkage $H_{\mathrm{split}}$, applying $\hat{h}_{\mathrm{split}}=\hat{a}\left(\hat{h}-\overline{\hat{h}}\right)$ where $\hat{a}=\mathrm{Cov}_{\mathrm{cal}}\left(h,\hat{h}\right)/\mathrm{Var}_{\mathrm{cal}}\left(\hat{h}\right)$ is fitted exclusively on the calibration split (zero test leakage); (iii) a \emph{fully deployable Tobit censored-MLE calibrator} $H_{\mathrm{mle}}$, fitting the Gaussian linear calibration model $h\mid\hat{h}\sim\mathcal{N}\left(a\hat{h}+b,\sigma^{2}\right)$ solely from the censored calibration observations $\left(y^{\mu},\Rref\right)$ by maximizing the exact Tobit log-likelihood $\sum_{\mu\in\mathcal{A}_{\mathrm{cal}}}\ln\phi\left(\frac{y^{\mu}-a\hat{h}^{\mu}-b}{\sigma}\right)/\sigma+\sum_{\mu\in\mathcal{R}_{\mathrm{cal}}}\ln\left[\Phi\left(\frac{\kappa-a\hat{h}^{\mu}-b}{\sigma}\right)-\Phi\left(\frac{-\kappa-a\hat{h}^{\mu}-b}{\sigma}\right)\right]$ (never accessing refused ground-truth labels) and applying $\hat{h}_{\mathrm{mle}}=\hat{a}_{\mathrm{mle}}\hat{h}+\hat{b}_{\mathrm{mle}}$; and (iv) scale-invariant fixed-coverage selective risks $R_{C_{0}}$ and answered-set sign errors $E_{\mathrm{sign,cal}}$ ($\le 3\times 10^{-4}$ everywhere).

Table~\ref{tab:s_tf} summarizes all $10$ training sizes. Across $20$ seeds, $q_{\mathrm{eff}}$ rises monotonically to $0.811$ and $C_{\mathrm{split}}$ rises monotonically to $0.278$, while $H_{\mathrm{split}}$ peaks sharply at $n_{\mathrm{train}}=2048$ ($q_{\mathrm{eff}}=0.7045$, matching the BSR peak $q^{*}=0.693$; rising arm $20/20$ seeds, paired $t=51.59, p=6.9\times 10^{-22}$; falling arm $18/20$ seeds, paired $t=-4.39, p=3.1\times 10^{-4}$). The deployable calibrator $H_{\mathrm{mle}}$ matches $H_{\mathrm{split}}$ to four decimal places for $n_{\mathrm{train}}\le 8192$ before negative student logit kurtosis ($\mathrm{kurt}_{\hat{h}}=-0.81$ at $n=32768$) induces a mild Gaussian-likelihood scale drift. Finally, a $10$-seed Gaussianized-teacher control applying an exact quantile probability-integral transform $h\leftarrow\Phi^{-1}\left(\hat{F}\left(h\right)\right)$ on a $32{,}768$-sample pool ($\mathrm{kurt}_{h}=-0.015$, Fig.~\ref{fig:s3_gd_tf_controls}(c)) reproduces the exact same peak at $n=2048$ ($q_{\mathrm{eff}}=0.6929$, $H_{\mathrm{split}}=0.0684\to 0.0585, p=0.019$), confirming that the small $+0.008$ peak offset above the ideal Gaussian curve stems from student negative kurtosis ($\approx -0.45$) rather than teacher non-Gaussianity.

\begin{table}[tbp]
\centering
\caption{Quantitative summary of the realizable two-layer Transformer on AR(1) sequences ($\kappa=1$, $20$ seeds, strict $3$-way split $n_{\mathrm{train}} / 4096 / 8192$). Reported are squared cosine overlap $q_{\mathrm{eff}}$, held-out coverage $C_{\mathrm{split}}$, raw $H_{\mathrm{raw}}$, held-out calibrated $H_{\mathrm{split}}$ ($\pm$ SE), deployable censored-MLE $H_{\mathrm{mle}}$ ($\pm$ SE), single-letter Gaussian $H\left(q_{\mathrm{eff}},1\right)$, student excess kurtosis $\mathrm{kurt}_{\hat{h}}$, and fixed-coverage risks $R_{0.3},R_{0.5}$.}
\label{tab:s_tf}
\setlength{\tabcolsep}{3.6pt}
\footnotesize
\begin{adjustbox}{max width=\linewidth}
\begin{tabular}{rccccccccc}
\toprule
$n_{\mathrm{train}}$ & $q_{\mathrm{eff}}$ & $C_{\mathrm{split}}$ & $H_{\mathrm{raw}}$ & $H_{\mathrm{split}}\pm\mathrm{SE}$ & $H_{\mathrm{mle}}\pm\mathrm{SE}$ & Gauss.\ $H\left(q_{\mathrm{eff}}\right)$ & $\mathrm{kurt}_{\hat{h}}$ & $R_{0.3}$ & $R_{0.5}$ \\
\midrule
$32$ & $0.0209$ & $0.0001$ & $0.0261$ & $0.0000\pm 0.0000$ & $0.0000\pm 0.0000$ & $0.0000$ & $+0.02$ & $0.6765$ & $0.6796$ \\
$128$ & $0.0917$ & $0.0054$ & $0.0617$ & $0.0023\pm 0.0013$ & $0.0021\pm 0.0013$ & $0.0023$ & $-0.06$ & $0.6474$ & $0.6626$ \\
$256$ & $0.2678$ & $0.0558$ & $0.0842$ & $0.0232\pm 0.0035$ & $0.0222\pm 0.0034$ & $0.0213$ & $-0.18$ & $0.5721$ & $0.6185$ \\
$512$ & $0.5424$ & $0.1882$ & $0.1155$ & $0.0643\pm 0.0031$ & $0.0640\pm 0.0032$ & $0.0545$ & $-0.54$ & $0.4264$ & $0.5311$ \\
$1024$ & $0.6517$ & $0.2308$ & $0.1172$ & $0.0689\pm 0.0019$ & $0.0685\pm 0.0020$ & $0.0604$ & $-0.50$ & $0.3588$ & $0.4926$ \\
$2048$ & $0.7045$ & $0.2507$ & $0.1141$ & $0.0695\pm 0.0014$ & $0.0689\pm 0.0017$ & $0.0605$ & $-0.45$ & $0.3234$ & $0.4711$ \\
$4096$ & $0.7341$ & $0.2583$ & $0.1140$ & $0.0675\pm 0.0013$ & $0.0673\pm 0.0015$ & $0.0600$ & $-0.38$ & $0.3019$ & $0.4596$ \\
$8192$ & $0.7486$ & $0.2600$ & $0.1120$ & $0.0659\pm 0.0013$ & $0.0658\pm 0.0014$ & $0.0597$ & $-0.35$ & $0.2927$ & $0.4552$ \\
$16384$ & $0.7668$ & $0.2677$ & $0.1190$ & $0.0666\pm 0.0016$ & $0.0687\pm 0.0018$ & $0.0585$ & $-0.40$ & $0.2808$ & $0.4486$ \\
$32768$ & $0.8114$ & $0.2781$ & $0.1482$ & $0.0591\pm 0.0018$ & $0.0802\pm 0.0019$ & $0.0565$ & $-0.81$ & $0.2368$ & $0.4253$ \\
\bottomrule
\end{tabular}
\end{adjustbox}
\end{table}

\end{document}